\documentclass[11pt,a4paper]{article}
\usepackage[T1]{fontenc}
\usepackage[margin=20mm]{geometry}
\usepackage{amsmath,amssymb,amsfonts,mathtools}
\numberwithin{equation}{section}
\usepackage{graphicx}
\usepackage{booktabs,tabularx,array,pdflscape}
\usepackage{float}
\usepackage[section]{placeins}
\usepackage[font=small,labelfont=bf,labelsep=period]{caption}
\usepackage{xcolor}
\usepackage{cite}
\usepackage{fancyhdr}
\usepackage{microtype}
\usepackage[colorlinks=true,linkcolor=blue!60!black,citecolor=teal!70!black,urlcolor=blue!70!black]{hyperref}

\title{\textbf{Multiscale Binary Collision Approximation Simulators for Radiation Damage and Surface Evolution: Transferable Coupling Paradigms, Dense-Voxel-Free Microstructures, Spectral Topography, and Conservation-Driven Verification}}
\author{\textbf{Yang Zhang}\\[0.4em]
\small\textit{Independent Researcher}\\
\small Address: Bristow, Virginia, USA\\
\small Email: \href{mailto:zhangyang8902@gmail.com}{\texttt{zhangyang8902@gmail.com}}}
\date{}

\begin{document}
\maketitle

\begin{abstract}
\noindent
Modeling radiation damage and plasma-surface interactions requires multiscale binary collision approximation (BCA) frameworks that bridge femtosecond atomic collision cascades ($10^{-15}$ s) to continuum microstructure, dislocation-network, surface-topography, amorphization, and inert-gas bubble evolution ($10^{2}$ s) while maintaining runtime conservation checks and modular extensibility. Rather than cataloging isolated empirical fixes, this tutorial review pairs a systematic synthesis of established physical models with five transferable, language-agnostic architectural paradigms implemented in a unified reference framework: (1) orthogonal decoupling of crystal geometry, interatomic bonding, and transport; (2) zero-double-counting responsibility contracts across coupled timescales; (3) dense-voxel-free analytical Laguerre geometry and spectral partial differential equation reduction; (4) bidirectional Eulerian--Lagrangian conservation closure; and (5) physics-anchored intrinsic scaling coupled with closed-loop verification. Within the benchmark suite presented here, each paradigm is evaluated across metals and covalent semiconductors through controlled ablation studies, automated molecular dynamics (MD) parameter calibration, published MD cascade databases, and representative experimental datasets.
\end{abstract}

\vspace{1.0em}
\begin{center}
\small
\textbf{Code Repository:} \url{https://github.com/Babooninboots/MultiscaleBCA}\\[0.25em]
\textbf{Archived Release \& Data:} \href{https://doi.org/10.5281/zenodo.25303712}{doi: 10.5281/zenodo.25303712}
\end{center}

\clearpage
\tableofcontents
\clearpage
\section*{Scope and Methodological Contributions}
\addcontentsline{toc}{section}{Scope and Methodological Contributions}
This tutorial review serves both as a critical methodological synthesis of multiscale binary collision approximation (BCA) radiation-damage physics and as an architectural reference guide for practitioners constructing coupled irradiation--evolution engines. Specifically, the presentation explicitly separates established domain foundations from the original closed-loop engineering contributions demonstrated through the reference architecture:

\begin{itemize}
\item \textbf{Systematic Synthesis of Domain Foundations:} We unify classical Ziegler--Biersack--Littmark (ZBL) and Gauss--Mehler scattering, Lindhard--Scharff (LS) / Oen--Robinson electronic stopping, thermal-spike quenching and arc-dpa survival curves, Laguerre--Voronoi polycrystalline tessellation, Debye--Arrhenius reaction--diffusion and dislocation-loop clustering kinetics, Bradley--Harper (BH) / Carter--Vishnyakov (CV) / Mullins / Ehrlich--Schwoebel (ES) / Orchard surface evolution partial differential equations (PDEs), Morehead--Crowder / Olson--Roth covalent silicon amorphization, and Carnahan--Starling (CS) / Greenwood--Foreman--Rimmer / Trinkaus--Singh inert-gas bubble theory into a single coherent mathematical taxonomy.
\item \textbf{Original Closed-Loop Reference Contributions:} We contribute five transferable, language-agnostic architectural contracts designed to mitigate recurring cross-scale numerical failures: (1) orthogonal decoupling of crystal/bond geometry from transport so covalent and hexagonal extensions preserve calibrated cubic-metal baselines across the tested verification suite; and (2) five zero-double-counting responsibility boundaries across ballistic, thermal-spike, kinetic, amorphous, and pressurized-bubble scales. In addition, the framework introduces (3) grain-size-invariant ($O(1)$ in domain length $L$ at fixed grain count $N_g$) dense-voxel-free Laguerre--Voronoi half-space geometry coupled to an $O(1)$ triangle-inequality hint grid alongside linear-operator ETD1 spectral surface integration; (4) five orthogonal runtime conservation invariants audited after every cascade and boundary rebake; and (5) an automated single-Frenkel-pair molecular dynamics (MD) replacement-collision-sequence (RCS) calibration loop paired with a four-tier verification pyramid and matrix-free four-layer 3D visualization.
\end{itemize}
\clearpage
\section*{Nomenclature and Core Physical Constants}
\addcontentsline{toc}{section}{Nomenclature and Core Physical Constants}
\begin{table}[H]
\centering
\footnotesize
\setlength{\tabcolsep}{4.5pt}
\renewcommand{\arraystretch}{1.12}
\begin{tabularx}{\linewidth}{>{\raggedright\arraybackslash}p{3.4cm} >{\raggedright\arraybackslash}X >{\raggedright\arraybackslash}p{3.5cm}}
\toprule
Symbol / Term & Physical Definition \& Typical Context & Standard Units \\
\midrule
$E_0$, $E_{\text{CM}}$, $\varepsilon$ & Incident projectile energy, center-of-mass kinetic energy, ZBL reduced energy & $\text{eV}$ or $\text{keV}$; dimensionless ($\varepsilon$) \\
$a_0$, $d_{\text{NN}}$, $\Omega_a$ & Cubic lattice constant ($2.866\text{ \text{\AA}}$ Fe, $3.165\text{ \text{\AA}}$ W, $5.431\text{ \text{\AA}}$ Si), nearest-neighbor bond distance, atomic volume & $\text{\text{\AA}}$, $\text{\text{\AA}}$, $\text{\text{\AA}}^3$ \\
$E_d(\hat{\mathbf{d}})$, $E_{d,\min}$, $E_{d,\text{avg}}$ & Directional, minimum, and angularly averaged displacement threshold energies & $\text{eV}$ \\
$E_{\text{coh}}$, $U_s$, $\gamma_s$, $\gamma_{\text{GB}}$, $\gamma_{\text{SFE}}$ & Cohesive energy, planar surface binding energy, surface free energy, grain-boundary energy, stacking-fault energy & $\text{eV}$ ($E_{\text{coh}}, U_s$); $\text{J m}^{-2}$ or $\text{mJ m}^{-2}$ \\
$S_e(E)$, $w_{\text{loc}}$, $\zeta_{Z_1, Z_2}$ & Electronic stopping cross-section, local Oen--Robinson partition weight, tiered $Z_1$ oscillation multiplier & $\text{eV \text{\AA}}^{2}$ ($S_e$); dimensionless ($w_{\text{loc}}, \zeta$) \\
$\Theta_D$, $\nu_0$, $T_m$, $u_1(T)$ & Debye temperature, Debye attempt frequency ($k_B\Theta_D/h$), melting point, 1D RMS thermal displacement & $\text{K}$ ($\Theta_D, T_m$); $\text{s}^{-1}$ ($\nu_0$); $\text{\text{\AA}}$ ($u_1$) \\
$L_{\text{sep}}^{\text{WS}}$, $\Delta R_{\text{glide}}$, $k_i^{\text{1D}}$ & Wigner--Seitz Frenkel-pair separation, calibrated 1D crowdion/RCS glide offset, dimensionless RCS glide parameter & $\text{\text{\AA}}$, $\text{\text{\AA}}$, dimensionless \\
$\mu$, $N_{\text{blast}}$, $r_{\text{srv}}$ & Acoustic subcascade fragmentation threshold ($N_{\text{blast}} E_{d,\text{avg}}$), blast-core atom count, spontaneous recombination radius & $\text{eV}$, atoms, $\text{\text{\AA}}$ \\
$S_{\text{GB}}(\Delta\theta)$, $\rho_{\text{excess}}$, $\lambda_{\text{scr},j}$ & Areal GB defect-storage capacity, signed GB excess areal density, competing-sink climb screening length & $\text{nm}^{-2}$ ($\text{ \text{\AA}}^{-2}$), $\text{atoms \text{\AA}}^{-2}$, $\text{nm}$ \\
$Z_I$, $Z_V$, $d_L$, $\rho_d$ & Dislocation capture biases ($Z_I=1.20 > Z_V=1.00$), mean dislocation loop diameter, total line density & dimensionless, $\text{nm}$, $\text{m}^{-2}$ \\
$h(v,w)$, $R_q$, $R_z$, $m_0$ & Periodic 2D height field ($h>0$ crater, $h<0$ swelling), RMS roughness, peak-to-valley roughness, ES saturation slope & $\text{\text{\AA}}$, $\text{\text{\AA}}$, $\text{\text{\AA}}$, dimensionless \\
$f_a$, $T_c(\dot{\Phi})$, $v_{\text{SPER}}$ & Local 3D amorphous volume fraction, flux-dependent critical amorphization temperature, solid-phase epitaxial regrowth speed & dimensionless, $\text{K}$, $\text{\text{\AA} s}^{-1}$ \\
$y$, $P_{\text{He}}$, $\mu_{\text{ex}}^{\text{CS}}$ & He hard-sphere packing fraction ($\frac{\pi}{6}\rho_{\text{He}}d_{\text{He}}^3$), Carnahan--Starling bubble pressure ($y_P\le 0.62$), excess chemical potential ($y_\mu\le 0.50$) & dimensionless, $\text{GPa}$, $\text{eV}$ \\
BCC / FCC / HCP & Body-centered cubic / face-centered cubic / hexagonal close-packed crystal lattices & --- \\
SIA / FP / SRV / EDT & Self-interstitial atom / Frenkel pair / spontaneous recombination volume / Euclidean distance transform & --- \\
HAGB / LAGB / CSL / RVE & High-angle GB / low-angle GB / coincidence-site lattice / representative volume element & --- \\
FFT / ETD1 / SPER / EOR / TDS & Fast Fourier transform / 1st-order exponential time differencing / solid-phase epitaxial regrowth / end-of-range / thermal desorption spectroscopy & --- \\
MPEA / SRO / RIS / TTM / MLIP & Multi-principal-element alloy / short-range order / radiation-induced segregation / two-temperature model / machine-learning interatomic potential & --- \\
\bottomrule
\end{tabularx}
\end{table}
\clearpage
\section{Introduction: Five Transferable Design Paradigms for Multiscale BCA Simulators}\label{sec:1}
Bridging femtosecond atomic collision cascades with macroscopic irradiation-driven microstructural and surface evolution poses architectural challenges that go beyond improving individual physical sub-models. This opening section first traces the lineage of established BCA code families and diagnoses four recurring coupling bottlenecks (Sec.~\ref{sec:1.1}), before organizing the tutorial around five transferable design paradigms and their overarching software blueprint (Sec.~\ref{sec:1.2}).

\subsection{Lineage of Binary Collision Approximation Codes and Four Structural Bottlenecks in Multiscale Coupling}\label{sec:1.1}
Energetic ion irradiation of crystalline and amorphous solids spans fourteen orders of magnitude in physical time and six orders of magnitude in length. An individual ballistic collision cascade and its ensuing localized thermal spike quench within $\tau_{\text{cascade}} \sim 10^{-13}\text{--}10^{-11}\text{ s}$ across nanometers of crystal lattice, whereas under realistic laboratory ion-beam or reactor fluxes ($\dot{\Phi} \sim 10^{11}\text{--}10^{16}\text{ ions cm}^{-2}\text{ s}^{-1}$) acting on a representative simulation cross-section $A$, the mean waiting interval between consecutive ion impacts, $\Delta t_{\text{event}} = (\dot{\Phi} A)^{-1}$, typically falls in the range $10^{-3}\text{--}10^{2}\text{ s}$. Over this inter-cascade interval, thermally activated point-defect migration, one-dimensional (1D) dislocation-loop glide, grain-boundary absorption and migration, solid-phase epitaxial regrowth, inert-gas bubble pressurization, and capillary or viscous surface relaxation continuously reshape the target before the next projectile arrives.

Over the past five decades, the BCA community has developed a broad suite of specialized codes tailored to distinct slices of this multiscale hierarchy \cite{Ref-01,Ref-02,Ref-03,Ref-04,Ref-05,Ref-06,Ref-07,Ref-08,Ref-09,Ref-10,Ref-11}. The foundational paradigm was established by MARLOWE \cite{Ref-01}, which introduced explicit three-dimensional crystalline lattices, channeling trajectories, and simultaneous near-neighbor collisions, alongside TRIM and its widely adopted successor SRIM \cite{Ref-02,Ref-03,Ref-12}, which popularized rapid one-dimensional (1D) amorphous transport, universal ZBL screening, and scalar displacement-per-atom (dpa) damage estimation via the Norgett--Robinson--Torrens (NRT) model \cite{Ref-13}. Subsequent generations systematically broadened the physical reach of BCA. Crystal-TRIM \cite{Ref-07} refined computational efficiency for ion implantation and channeling in single-crystal semiconductors; TRIDYN \cite{Ref-04} and SDTrimSP \cite{Ref-05,Ref-06} introduced dynamic composition updates, stoichiometry relaxation, and 1D/2D sputter-induced surface recession for plasma-facing and thin-film applications; IRADINA \cite{Ref-08} and IM3D \cite{Ref-09} extended primary displacement transport into arbitrary three-dimensional (3D) voxelized or finite-element method (FEM) nanostructures with multi-core parallelism; and RustBCA \cite{Ref-10} modernized the core multi-component ballistic kernel with memory-safe, high-throughput numerical quadrature. In parallel, long-time microstructural evolution has traditionally been delegated to offline, one-way multiscale pipelines in which primary cascade databases from BCA or MD are fed into separate object kinetic Monte Carlo (OKMC) or cluster-dynamics (CD) rate-theory solvers \cite{Ref-11,Ref-14,Ref-15}.

Each of these code families excels within its design envelope---for example, SRIM for rapid 1D amorphous range tables, SDTrimSP for multi-species dynamic sputtering and mixing, IM3D for 3D primary damage geometry, and OKMC/CD for extended bulk annealing under fixed boundary conditions. However, a structural coupling discontinuity arises whenever the scientific objective shifts from \textit{static ballistic observables} (projected range, reflection, or instantaneous sputtering yield) to \textit{bidirectional high-fluence co-evolution}, in which evolving polycrystalline grain boundaries, dense dislocation-loop networks, covalent amorphization fronts, overpressurized inert-gas bubbles, and two-dimensional (2D) corrugated surfaces dynamically feed back onto incoming projectile trajectories, dechanneling probabilities, local sputtering barriers, and defect sink strengths. Table~\ref{tab:1} summarizes this architectural comparison across eight functional dimensions, contrasting established BCA lineages against the tightly coupled reference architecture analyzed throughout this tutorial review.

\begin{landscape}
\begin{table}[p]
\centering
\fontsize{6.2}{7.2}\selectfont
\setlength{\tabcolsep}{2.4pt}
\renewcommand{\arraystretch}{1.03}
\caption{Architectural comparison of representative BCA code families, offline multiscale pipelines, and the tightly coupled multiscale reference architecture examined in this tutorial review.}
\label{tab:1}
\begin{tabularx}{\linewidth}{>{\raggedright\arraybackslash}p{2.1cm} >{\raggedright\arraybackslash}X >{\raggedright\arraybackslash}X >{\raggedright\arraybackslash}X >{\raggedright\arraybackslash}X >{\raggedright\arraybackslash}X >{\raggedright\arraybackslash}X >{\raggedright\arraybackslash}X >{\raggedright\arraybackslash}p{5.2cm}}
\toprule
Code Family / Paradigm & Target Geometry \& Microstructure & Scattering \& Electronic Stopping & Primary Damage \& Thermal Spike & Long-Time Defect Kinetics \& Dislocation Networks & Polycrystal \& Grain Boundary (GB) Evolution & Dynamic Surface Morphology & Covalent Amorphization \& Gas Bubbles & Dominant Strength / Structural Coupling Gap \\
\midrule
\textbf{SRIM / TRIM} \cite{Ref-02,Ref-03,Ref-12} & 1D layered amorphous slab & Biersack's analytic "MAGIC" scattering formula; tabulated ZBL $S_e(E)$ & Scalar NRT / Kinchin--Pease vacancies (no thermal spike) & None & None & Static planar surface & None & Widely adopted 1D amorphous range \& stopping benchmark; lacks crystallinity, in-cascade recombination, kinetics, and feedback \\
\textbf{MARLOWE} \cite{Ref-01} & 3D single crystal (simultaneous collisions) & Tabulated / numerical scattering; local + nonlocal $S_e$ & Ballistic displacement pairs; optional close-pair recombination & None (static crystal per cascade) & Static bicrystal / grain orientation sampling & Static planar surface & None & Foundational crystalline channeling \& collision-tree physics; not designed for high-fluence dynamic microstructure feedback \\
\textbf{Crystal-TRIM} \cite{Ref-07} & 3D single-crystal semiconductor & Fast semi-empirical channeling \& impact-parameter $S_e$ & Cumulative local damage fraction for dechanneling & Empirical damage accumulation only & None & Static planar surface & 1D/3D empirical damage-induced dechanneling & Rapid industrial dopant implantation profiles in Si; lacks explicit 3D defect/loop chemistry, surface partial differential equations (PDEs), and gas bubbles \\
\textbf{TRIDYN / SDTrimSP} \cite{Ref-04,Ref-05,Ref-06} & 1D/2D/3D dynamic amorphous composition mesh & MAGIC / Gauss--Mehler quadrature; dual $S_e$ & Dynamic recoil relocation \& stoichiometry relaxation & Optional 1D thermal diffusion (limited defect chemistry) & None (amorphous / random target) & 1D planar recession or 2D/3D voxel erosion & Dynamic implanted gas concentration (no discrete bubbles) & Benchmark for dynamic sputtering, mixing, and compositional profiling; lacks crystalline channeling, dislocation loops, and continuum capillary/viscous PDEs \\
\textbf{IRADINA / IM3D} \cite{Ref-08,Ref-09} & 3D voxelized or constructive solid geometry (CSG) / FEM nanostructures & Fast lookup tables (ZBL); nonlocal $S_e$ & Ballistic primary displacements (NRT-like) & None (primary damage output only) & Voxel-defined static multi-region domains & Static or voxel-stepped erosion & None & High-throughput 3D nanostructure primary damage; dense voxel memory scales as $O(L^3)$ and lacks inline thermal-spike/kinetic feedback \\
\textbf{RustBCA} \cite{Ref-10} & 0D/1D/2D amorphous \& triangulated geometries & High-order Gauss--Mehler / Gauss--Legendre quadrature & Instantaneous ballistic recoils \& sputtering & None (modular library kernel) & None & Static geometry (external coupling required) & None & Modern, high-performance, memory-safe ballistic kernel; intentionally decoupled from bulk defect kinetics and surface PDE evolution \\
\textbf{Offline BCA/MD $\to$ OKMC / CD} \cite{Ref-11,Ref-14,Ref-15} & Bulk periodic box (often homogeneous) & Pre-computed primary cascade library & High-fidelity MD cascades (limited energy/dose library) & Full thermally activated diffusion, clustering \& loop kinetics & Static GB sink planes or idealized sink strength & Usually periodic bulk or fixed flat absorbing plane & Separate domain-specific OKMC/CD extensions & High kinetic fidelity in bulk; one-way coupling omits real-time ballistic feedback from dechanneling, swelling, and rough surfaces \\
\textbf{Reference Multiscale BCA Architecture} \textit{(this review)} & Amorphous, multi-lattice crystal (body-/face-centered cubic BCC/FCC, hexagonal close-packed HCP, Diamond), or dense-voxel-free analytical polycrystal & 32-pt Gauss--Mehler (L'H\^opital desingularized); dual harmonic + Oen--Robinson $S_e$ & Pseudo-MD 3D Gaussian thermal spike, $O(N)$ Euclidean distance transform (EDT) subcascades, intrinsic core--shell \& overlap & Orthogonalized Debye--Arrhenius mean-field + 1D loop glide, Stage V + equilibrium climb, BCC/FCC/HCP reactions & Dense-voxel-free analytical Laguerre--Voronoi ($O(1)$ $\sim 1\text{ MB}$ hint grid), $C^1$ $S_{\text{GB}}(\Delta\theta)$, volume-conserving migration & Continuous 2D height field + 2D fast Fourier transform / exponential time differencing (FFT/ETD1) PDE (Bradley--Harper BH, Ehrlich--Schwoebel ES, Mullins, GB groove, Orchard) & 3D $f_a$ field, $T_c(\dot{\Phi})$, solid-phase epitaxial regrowth (SPER), "+1" end-of-range (EOR), Carnahan--Starling He bubbles, loop punching \& thermal desorption spectroscopy (TDS) & End-to-end bidirectional coupling under five runtime conservation invariants; bounded at very low energy ($<20\text{--}100\text{ eV}$), swift heavy-ion (SHI) two-temperature model (TTM) regime, and concentrated multi-principal-element alloys (Table~\ref{tab:4}) \\
\bottomrule
\end{tabularx}
\end{table}
\end{landscape}
Stepping back from specific code implementations, practitioners who attempt to couple ballistic BCA transport inline with thermal spikes, mesoscopic polycrystals, long-time reaction--diffusion kinetics, and evolving free surfaces commonly confront \textbf{four recurring numerical and engineering bottlenecks}---spanning computational scaling, cross-scale coupling, conservation accounting, and cross-material transferability \cite{Ref-05,Ref-11,Ref-14,Ref-15,Ref-16}:

\begin{enumerate}
\item \textbf{Dimensionality and stiffness walls.} Naively discretizing a mesoscopic polycrystalline target on a regular 3D voxel grid at atomic-scale boundary resolution ($\Delta x \approx 1.5\text{ \text{\AA}}$) incurs $O(L^3)$ memory scaling: representing grains of mean diameter $d_g = 500\text{ nm}$ inside a periodic representative volume element (RVE, $L \approx 1.925\text{ }\mu\text{m}$) would require over $24\text{ TB}$ of voxel random-access memory (RAM) alone. At the same time, regular cubic discretization introduces staircasing normal errors along curved or planar grain boundaries (Sec.~\ref{sec:4.1}). Analogously, integrating fourth-order capillary surface-evolution partial differential equations ($\partial_t h \propto -B_s \nabla^4 h$) with explicit finite differences imposes a restrictive Courant--Friedrichs--Lewy stability ceiling $\Delta t \propto \Delta x^4$, forcing millions of sub-steps during a single inter-cascade waiting interval (Sec.~\ref{sec:6.2}).
\item \textbf{Cross-scale double-counting traps.} When multiple physical closures coexist across adjacent time and length scales, overlapping responsibilities bias defect yields and transport profiles. Typical failure modes include recording both raw ballistic displacements and thermal-spike-quenched Frenkel pairs (FPs, inflating yields by $3\text{--}5\times$ \cite{Ref-11,Ref-16}), and applying crystalline point-defect scattering or static dislocation-loop strain \textit{inside} a region that has already switched to amorphous random scattering (double dechanneling). Additional double-counting traps include allowing both a 3D continuum mean-field sink solver and a discrete 1D glissile-loop sweeper to consume the same mobile monomers, retaining discrete vacancies and interstitials inside a fully amorphized continuum zone, and executing thermally activated inert-gas detrapping \textit{before} athermal mechanical overpressure relaxation (artificially venting high-pressure bubbles before blistering or prismatic loop punching can occur) \cite{Ref-14,Ref-15}.
\item \textbf{Cross-interface conservation leakage.} In static bulk simulations, defect balance reduces to a direct bulk identity ($N_V = N_I$). Once sputtering, surface escape, adatom deposition, grain-boundary segregation, shrinking-grain dissolution, amorphous volume swelling, and subsurface bubble exfoliation operate concurrently, even a $10^{-4}$ per-cascade rounding bias (for instance from independent Bernoulli integer rounding or uncompensated vacuum exposure of subsurface defects behind a receding surface) accumulates over $10^3\text{--}10^5$ ions into unphysical mass drift, spurious net vacancy excess, or runaway surface elevation errors.
\item \textbf{Cross-material-family regression contamination.} Simulators engineered around close-packed cubic metals frequently embed implicit structural assumptions---such as scaling all spatial interaction cutoffs to the cubic lattice parameter $a_0$, folding crystal directions into the centrosymmetric $O_h$ standard triangle, assuming strict interstitial dominance ($D_I \gg D_V$) in operator splitting, or inserting hardcoded temperature switches for annealing stages. Extending such a codebase to hexagonal close-packed (HCP) metals or open eight-atom diamond-cubic covalent semiconductors (where $d_{\text{NN}} = 0.433\,a_0$, point symmetry is non-centrosymmetric $T_d$, and $D_V > D_I$ at room temperature) either forces fragile element-specific patches or perturbs calibrated metallic benchmarks.
\end{enumerate}
\subsection{Five Transferable Design Paradigms for Extensible Multiscale BCA Construction}\label{sec:1.2}
\begin{figure}[!htbp]
\centering
\includegraphics[width=0.94\textwidth,height=0.74\textheight,keepaspectratio]{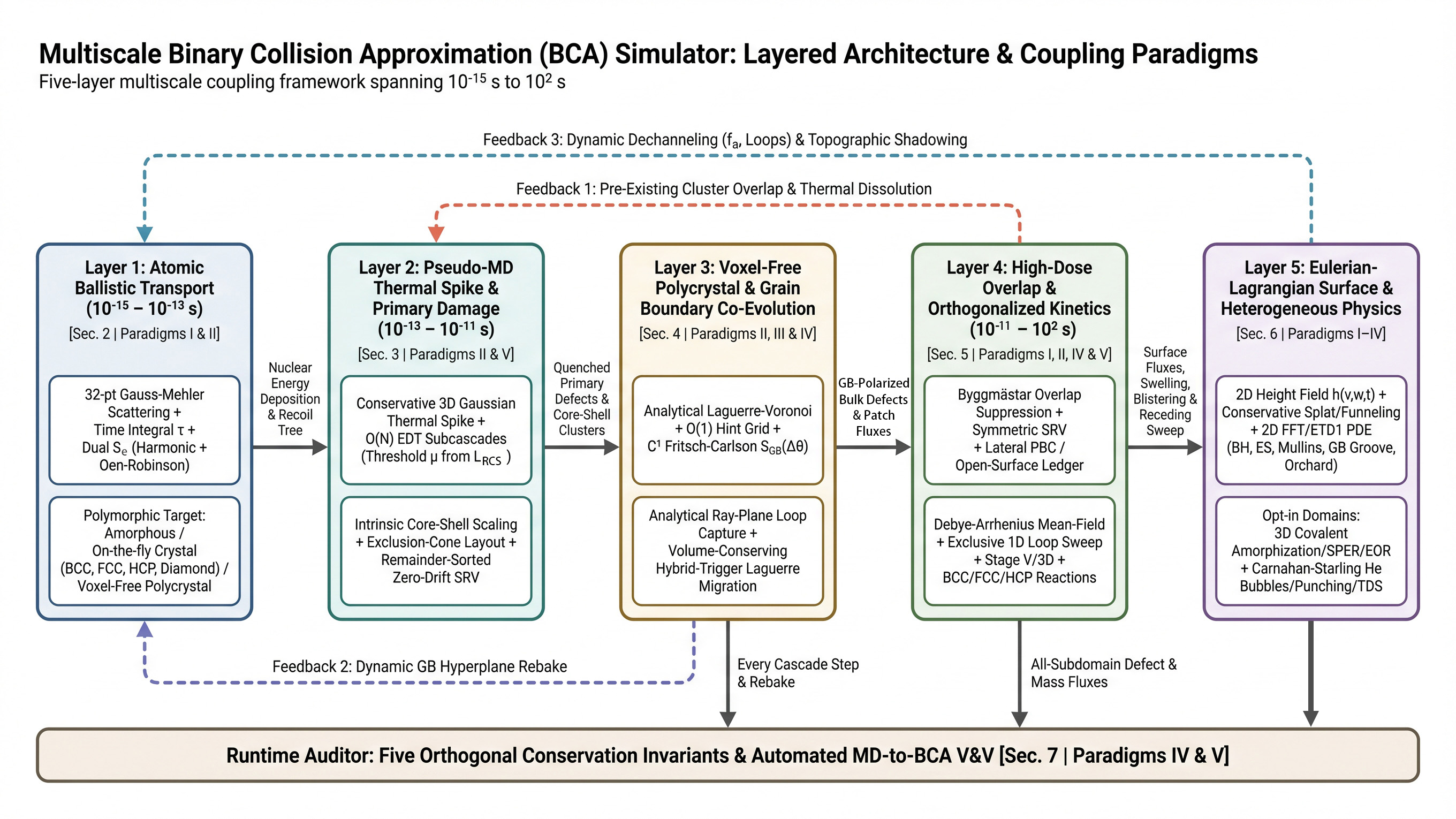}
\caption{Five-layer multiscale BCA coupling architecture spanning fourteen orders of magnitude in time ($10^{-15}\text{--}10^{2}\text{ s}$) and mapping the five transferable design paradigms (Table 2) onto the forward damage-evolution chain (solid horizontal arrows), runtime conservation auditing across coupled physical domains (solid vertical arrows into the Runtime Auditor), and three closed-loop physical feedbacks (dashed arrows): (Feedback 1) pre-existing cluster overlap suppression and thermal dissolution returned to subsequent cascades, (Feedback 2) hybrid-triggered analytical grain-boundary hyperplane rebaking, and (Feedback 3) dynamic dechanneling ($f_a$, dislocation loops) and topographic shadowing/sputtering returned to atomic ballistic transport (schematic architectural diagram; no empirical data plotted).}
\label{fig:1}
\end{figure}

To overcome these four structural walls systematically rather than through ad hoc empirical fixes, the methodological framework developed in this tutorial review is organized around \textbf{five language-agnostic, transferable design paradigms}---progressing from modular architecture and interface contracts to geometry/PDE efficiency, conservation closure, and closed-loop verification (summarized in Table~\ref{tab:2} and mapped onto the complete five-layer dataflow in Fig.~\ref{fig:1}).

Specifically, these five paradigms define the following architectural contracts:

\begin{itemize}
\item \textbf{Paradigm I --- Orthogonal Decoupling of Geometry, Bonding, and Transport.} Target spatial representation (amorphous continuum, on-the-fly multi-lattice single crystal, or analytical polycrystal) is decoupled from electronic bonding class (close-packed metallic vs. directional covalent). Spatial cutoffs ($a_0$ vs. $d_{\text{NN}}$), crystallographic symmetry reduction ($O_h$ vs. non-centrosymmetric $T_d$ dual-simplex interpolation), and kinetic operator splitting ($D_I \gg D_V$ sequential sweep vs. symmetric second-order Strang splitting when $D_V > D_I$) dispatch directly from intrinsic material descriptors without perturbing baseline metallic execution paths when extensions are inactive (Secs.~\ref{sec:2.3}, 5.3, and 6.3).
\item \textbf{Paradigm II --- Zero-Double-Counting Responsibility Contracts.} Every physical interface between engines or scales is governed by an explicit \textit{sole-authority contract} that specifies which module owns defect creation, scattering, annihilation, and state transitions. Five canonical contracts prevent overlapping defect and transport accounting across the coupled interfaces (Secs.~\ref{sec:2.3}, 3.1, 4.2, 5.2, and 6.3): (i) ballistic scattering vs. thermal-spike defect registry, (ii) amorphous-fraction vs. point-defect dechanneling, (iii) 3D mobility-enhanced mean-field vs. exclusive 1D glissile-loop sweeping, (iv) continuum amorphous-zone absorption vs. discrete crystalline defects, and (v) non-commutative mechanical-before-thermal helium bubble operator splitting.
\item \textbf{Paradigm III --- Dense-Voxel-Free Analytical Geometry and Spectral PDE Reduction.} Memory-bound 3D dense crystal/grain voxel grids and stiffness-bound explicit PDE stencils are replaced by analytical or spectral formulations. Specifically, Laguerre--Voronoi power-diagram half-spaces paired with a fixed-size $O(1)$ triangle-inequality hint grid ($\sim 1\text{ MB}$ at $64^3$, alongside compact local thermal-spike grids) compress mesoscopic polycrystal RAM by up to $>10^6\times$ relative to a $1.5\text{ \text{\AA}}$ dense voxel grid at $d_g = 500\text{ nm}$ (Sec.~\ref{sec:4.1}). Analytical ray--plane intersection replaces leaky 3D digital-differential-analyzer (3D-DDA) voxel marching for thin grain faces (Sec.~\ref{sec:4.3}). Finally, a zero-dependency periodic 2D radix-2 fast Fourier transform (FFT) with first-order ETD1 renders the linear stiff curvature and capillary surface operators linearly stable under exponential integration, bounds nonlinear step-edge mounding via slope saturation $m_0$, and preserves the zero-wavenumber ($k=0$) volume mode of uniform linear spectral operators to floating-point precision (Sec.~\ref{sec:6.2}).
\item \textbf{Paradigm IV --- Bidirectional Eulerian--Lagrangian Conservation Closure.} Every exchange between discrete Lagrangian defects (vacancies, interstitials, dislocation loops, gas bubbles) and continuous Eulerian fields (thermal-spike energy density, 3D amorphous fraction $f_a$, 2D surface height $h$, dynamic Laguerre grain weights) is monitored by \textbf{five orthogonal conservation invariants}. These five invariants (host displacement integer balance, incident projectile balance, extended surface integral volume balance, inert-gas integer balance, and dynamic polycrystal grain-volume balance) are audited at runtime after every cascade step (Secs.~\ref{sec:4.3}, 5.1, 6.1, 6.3, and 7.1).
\item \textbf{Paradigm V --- Physics-Anchored Intrinsic Scaling and Closed-Loop Verification.} Element-by-element empirical fitting and hardcoded temperature switches are replaced by intrinsic thermodynamic/acoustic scaling laws, such as deriving the acoustic subcascade threshold $\mu = N_{\text{blast}} E_{d,\text{avg}}$ from the replacement-collision-sequence range $L_{\text{RCS}} = 3.5\,d_{\text{NN}}$. In addition, continuous Debye--Arrhenius kinetics allow annealing Stages I--V to emerge without manual switches, while a closed-loop workflow links automated single-Frenkel-pair MD calibration to a hierarchical verification and validation (V\&V) benchmark pyramid (Secs.~\ref{sec:3.1}, 5.2, and 7.1).
\end{itemize}
\begin{table}[htbp]
\centering
\scriptsize
\setlength{\tabcolsep}{3.8pt}
\renewcommand{\arraystretch}{1.12}
\caption{Summary of the five transferable design paradigms, the numerical pathologies they resolve, their general mathematical or data-structure recipes, and the quantitative verification anchors presented in subsequent sections.}
\label{tab:2}
\begin{tabularx}{\linewidth}{>{\raggedright\arraybackslash}p{2.6cm} >{\raggedright\arraybackslash}X >{\raggedright\arraybackslash}p{4.3cm} >{\raggedright\arraybackslash}X >{\raggedright\arraybackslash}p{2.2cm}}
\toprule
Paradigm & Target Numerical / Physical Pathology & General Mathematical \& Data-Structure Recipe & Complexity / Conservation Gain & Detailed Sections \\
\midrule
\textbf{I. Orthogonal Geometry--Bonding--Transport Decoupling} & Metallic assumptions ($a_0$ cutoffs, $O_h$ symmetry, $D_I \gg D_V$) break down in HCP metals and diamond-cubic semiconductors & Polymorphic target interface + opt-in non-owning field handles; $d_{\text{NN}}$ spatial rescaling; non-centrosymmetric $T_d$ dual-simplex $E_d(\hat{\mathbf{d}})$ interpolation; automatic Strang splitting when $D_V > D_I$ & Negligible branch overhead, zero extension memory allocation, and deterministic invariance of metallic baseline when extensions are inactive & Secs.~\ref{sec:1.2}, 2.3, 5.3, 6.3 \\
\textbf{II. Zero-Double-Counting Responsibility Contracts} & Overlapping physics across scales inflates defect yields ($3\text{--}5\times$), double-counts dechanneling, or prematurely vents overpressurized bubbles & Explicit sole-authority ownership at five boundaries: ballistic (Phase 1B) vs. thermal-spike (Phase 2B) separation, Step-0 amorphous early-return dechanneling, exclusive 1D-loop monomer sweep, level-triggered $f_a$ defect absorption/release, and H-A \(\rightarrow\) H-B \(\rightarrow\) H-C non-commutative bubble splitting & Structural prevention of cross-scale double counting across the five coupled interfaces; closed single-cascade bulk drift $\max\lvert V - I\rvert = 0$ & Secs.~\ref{sec:2.3}, 3.1, 4.2, 5.2, 6.3 \\
\textbf{III. Dense-Voxel-Free Analytical Geometry \& Spectral PDE Reduction} & $O(L^3)$ polycrystal voxel RAM ($>24\text{ TB}$ at $500\text{ nm}$), leaky 3D-DDA ray marching, and $\Delta t \propto \Delta x^4$ explicit surface PDE stiffness & Analytical Laguerre--Voronoi half-spaces + fixed $O(1)$ hint grid ($\sim 1\text{ MB}$); analytical ray--plane intersection ($\sim 14$ dot products); zero-dependency 2D radix-2 FFT + ETD1 spectral integrator & $>10^6\times$ polycrystal memory compression (23.7--27.1 MB across $d_g=10\text{--}500\text{ nm}$ at fixed grain count); ETD1 linear-operator stability \& linear-operator $k=0$ volume preservation & Secs.~\ref{sec:4.1}, 4.3, 6.2 \\
\textbf{IV. Bidirectional Eulerian--Lagrangian Conservation Closure} & Compounding rounding drift and uncompensated mass/volume leakage across open surfaces, receding fronts, moving GBs, swelling, and blistering & Remainder-sorted integer normalization; Hamilton largest-remainder sink allocation; receding-surface vacuum sweep; volume-conserving Laguerre grain-weight migration; five orthogonal runtime conservation audits & Audited integer closure (0 atom drift) and tight numerical surface integral balance ($\le 4.80 \times 10^{-10}\text{ \text{\AA}}^3$) across six tested coupled regimes & Secs.~\ref{sec:3.2}, 4.3, 5.1, 6.1, 6.3, 7.1 \\
\textbf{V. Physics-Anchored Intrinsic Scaling \& Closed-Loop V\&V} & Fragile element-by-element parameter fitting, artificial annealing temperature gates, and regression drift during iterative development & Crystal-geometry-anchored subcascade threshold $\mu = N_{\text{blast}} E_{d,\text{avg}}$ from $L_{\text{RCS}}=3.5\,d_{\text{NN}}$; intrinsic thermodynamic core--shell radii; continuous Debye--Arrhenius kinetics; automated MD-to-BCA calibration \& 4-tier V\&V pyramid & Median 7.1\% FP deviation vs. MD across 8 metals (vs. 3.63\(\times\) NRT/MD); emergent Stage I--V recovery trends; 8/8 native analytical/physics gate suites passing & Secs.~\ref{sec:3.1}, 5.2, 7.1 \\
\bottomrule
\end{tabularx}
\end{table}
To maximize instructional value for code developers and computational materials scientists alike, every subsequent chapter of this tutorial review follows a uniform three-stage progression: (i) diagnosing the physical phenomenon and the numerical failure mode of legacy approximations, (ii) formulating the transferable mathematical or data-structure recipe, and (iii) substantiating the recipe with controlled ablations and cross-code or experimental benchmarks drawn from a unified reference implementation \cite{Ref-10,Ref-11}.

A concrete software-architecture illustration of Paradigm I is the coupling between the core ballistic transport loop and higher-order spatial fields. Rather than branching the transport kernel into separate executables for amorphous, single-crystal, polycrystalline, rough-surface, or semiconductor-implantation studies, a single polymorphic target contract supplies three local queries (nearest collision partner search, local crystal frame orientation, and boundary/surface normal evaluation), while all continuum and heterogeneous physics modules (2D dynamic surface height field, 3D covalent amorphization field, and inert-gas bubble kinetics) attach as \textit{non-owning opt-in field handles}. When a handle is unbound, the hot ballistic loop skips the corresponding hook at negligible branch cost and zero memory allocation, preserving invariance of baseline metallic single-crystal trajectories as new physics domains are introduced. Complementing this modularity is a dual execution model that respects the physics of concurrency: statistically independent single-ion studies execute in embarrassingly parallel fashion using thread-local deterministic pseudorandom number generators (PRNGs), whereas finite-flux high-fluence simulations enforce strictly sequential ion ordering so that overlapping cascades, thermal annealing steps, and surface updates remain causally consistent and \textbf{deterministically reproducible under fixed compiler optimization flags, floating-point contraction settings, thread count, and PRNG seed}. Quantitative profiling of the reference implementation (detailed in Sec.~\ref{sec:7.2}) illustrates the computational footprint of this reference implementation: single-ion OpenMP execution achieves 7.17\(\times\) speedup at 100 keV Fe and 5.82\(\times\) speedup at 500 keV Fe across 12 logical CPU threads (6 physical cores); repeated cumulative runs initialized with seed = 42 pass deterministic repeatability checks under identical build and thread settings. Furthermore, fully coupled sequential simulations were profiled across five 100-ion benchmark domains: single-crystal Fe (10 keV), analytical polycrystal Fe with dynamic grain-boundary migration (10 keV), Fe with 2D FFT dynamic surface evolution (6 keV), covalent Si with 3D amorphization and Orchard viscous surface flow (2 keV Ar), and He-implanted Si with pressurized bubbles, amorphization, and dynamic topography (1 keV He). Across these five regimes, the reference engine sustains 14.5--94.5 ms/ion runtime and 5.9--20.4 MB peak resident set size (RSS).

Taken together, the five paradigms and polymorphic target blueprint establish a common structural vocabulary for the remainder of this review. The next five sections walk sequentially through Layers 1--5 of Fig.~\ref{fig:1}, beginning with the femtosecond atomic ballistic transport kernel in Sec.~\ref{sec:2}.

\section{Ballistic Transport and Multi-Path Target Abstraction: Precision Trade-offs, Dual-Channel Stopping, and Dynamic Dechanneling}\label{sec:2}
\begin{quote}\small
\textbf{Design Paradigms Anchored in This Section}: \textbf{Paradigm I} (\textit{Orthogonal Decoupling of Geometry, Bonding, and Transport}) and \textbf{Paradigm II} (\textit{Zero-Double-Counting Responsibility Contracts}).
\end{quote}
Entering Layer 1 of the five-layer workflow (Fig.~\ref{fig:1}), every multiscale damage calculation begins with the femtosecond ballistic trajectory of energetic projectiles and primary knock-on atoms. This section examines how nuclear scattering quadrature and surface kinematics (Sec.~\ref{sec:2.1}), dual-channel electronic stopping (Sec.~\ref{sec:2.2}), and dual-path target abstraction with mutually exclusive dynamic dechanneling (Sec.~\ref{sec:2.3}) are structured to remain accurate across amorphous, crystalline, and damaged targets.

\subsection{Nuclear Scattering Quadrature and Trajectory Fidelity}\label{sec:2.1}
Elastic two-body nuclear scattering determines recoil energy transfer, angular deflection, and near-surface sputtering across the entire collision tree. Below, we examine the numerical trade-offs in solving the screened scattering integral (Sec.~\ref{sec:2.1.1}) and the trajectory-level kinematic refinements needed for recoil birth and surface escape (Sec.~\ref{sec:2.1.2}).

\subsubsection{Accuracy--Extensibility Trade-Offs in Screened Scattering Integrals: Desingularized Gauss--Mehler Quadrature vs. Analytic Approximations}\label{sec:2.1.1}
\begin{figure}[!htbp]
\centering
\includegraphics[width=0.94\textwidth,height=0.74\textheight,keepaspectratio]{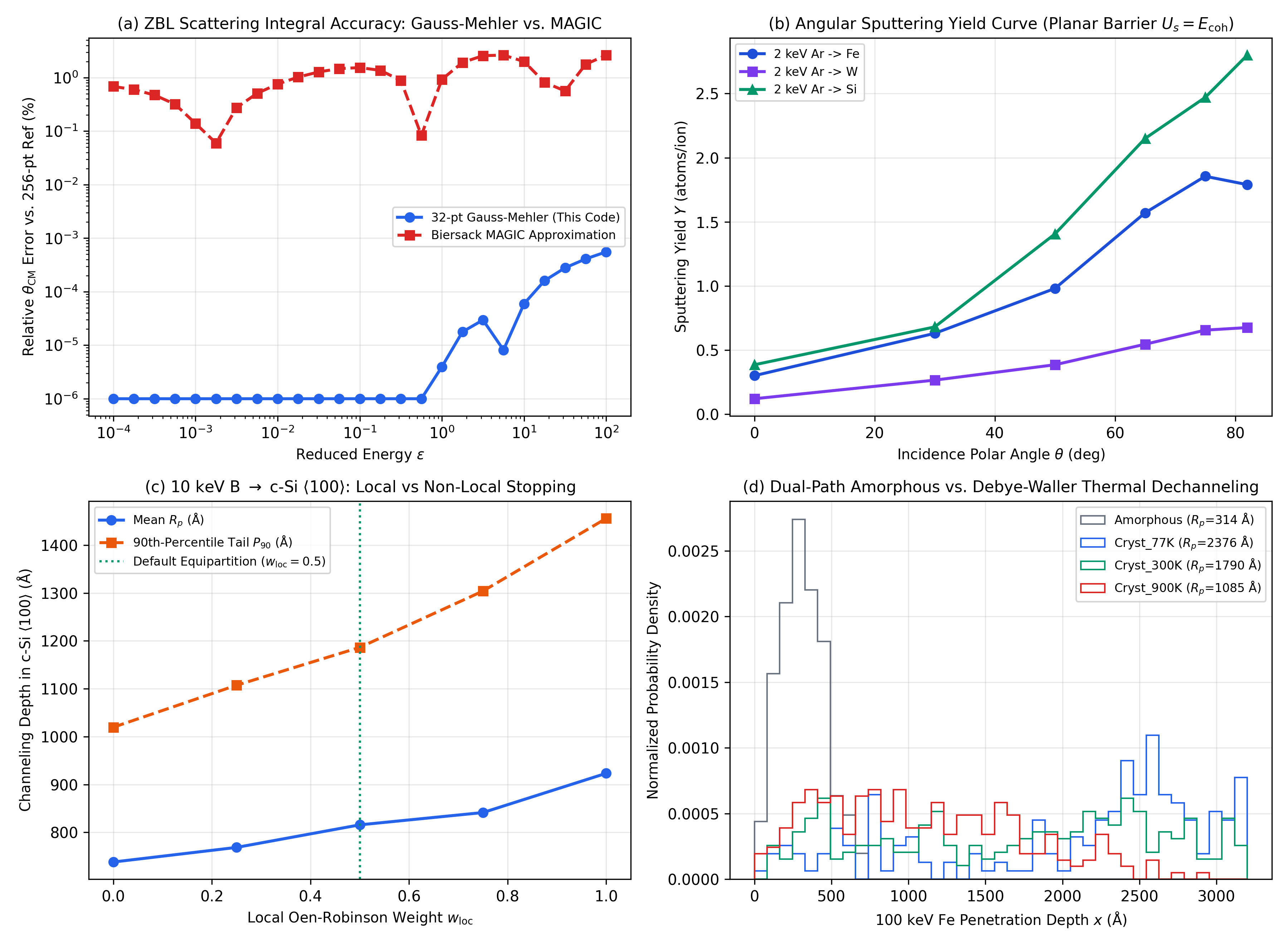}
\caption{Four-panel ablation benchmark of the atomic ballistic transport kernel. \textbf{(a)} Relative center-of-mass scattering angle error vs. a 256-point reference across reduced energy $\varepsilon \in [10^{-4}, 10^2]$ (analytical ZBL integral): 32-point L'H\^opital-desingularized Gauss--Mehler quadrature maintains $<6 \times 10^{-4}\%$ error throughout, improving numerical quadrature accuracy by $3\text{--}5$ orders of magnitude relative to Biersack's MAGIC fit ($0.06\%\text{--}2.5\%$) on the same ZBL integral. \textbf{(b)} Polar-angle dependence of ensemble-mean sputtering yield $Y(\theta)$ ($\text{atoms/ion}$, $N = 200$ ions per angle, $300\text{ K}$) for $2\text{ keV}$ $\text{Ar} \to \text{Fe, W, Si}$ under the unified planar surface barrier ($U_s = E_{\text{coh}}$). \textbf{(c)} Sensitivity of $10\text{ keV}$ $\text{B} \to c\text{-Si}\langle 100\rangle$ ensemble-mean projected range $R_p$ ($\text{\text{\AA}}$) and 90th-percentile tail $P_{90}$ ($N = 250$ ions per $w_{\text{loc}}$, $300\text{ K}$) to the local Oen--Robinson stopping weight $w_{\text{loc}} \in [0, 1]$. \textbf{(d)} Dual-path amorphous baseline ($R_p = 314.3\text{ \text{\AA}}$) vs. crystalline $\langle 100\rangle$ thermal dechanneling depth profiles in $100\text{ keV}$ $\text{Fe} \to \text{Fe}$ ($N = 250$ ions per temperature, fixed-seed runs) at $77$, $300$, and $900\text{ K}$ under 64-point quantum Debye--Waller lattice vibrations.}
\label{fig:2}
\end{figure}

At the core of every BCA code lies the evaluation of the classical center-of-mass (CM) scattering angle $\theta_{\text{CM}}$ for a projectile $(Z_1, M_1)$ and target atom $(Z_2, M_2)$ interacting through a repulsive screened Coulomb potential $V(r) = (Z_1 Z_2 e^2 / 4\pi \varepsilon_0 r)\,\Phi(r/a_U)$ at CM energy $E_{\text{CM}} = E\,M_2/(M_1 + M_2)$ and impact parameter $b$ \cite{Ref-05,Ref-12}:

\begin{equation}
\label{eq:2.1}
\theta_{\text{CM}} = \pi - 2b \int_{r_{\min}}^{\infty} \frac{\mathrm{d}r}{r^2 \sqrt{1 - \dfrac{V(r)}{E_{\text{CM}}} - \dfrac{b^2}{r^2}}}, \qquad 1 - \frac{V(r_{\min})}{E_{\text{CM}}} - \frac{b^2}{r_{\min}^2} = 0
\end{equation}
where $r_{\min}$ is the distance of closest approach (apsis) and $a_U = 0.88534\,a_B / (Z_1^{0.23} + Z_2^{0.23})$ is the universal ZBL screening length \cite{Ref-12}. Across five decades of BCA software engineering, three distinct numerical strategies have emerged to solve Eq.~(\ref{eq:2.1}), trading raw evaluation speed against potential-form generality:

\begin{enumerate}
\item \textbf{Analytic MAGIC approximation} (TRIM/SRIM \cite{Ref-02,Ref-12}): replaces the integral with a five-coefficient rational fit to the scattering triangle. Although fast, its coefficients are tuned to a single universal screening function (typically standard ZBL) and exhibit systematic percent-level error oscillations across reduced energy $\varepsilon = a_U E_{\text{CM}} / [Z_1 Z_2 e^2 / (4\pi\varepsilon_0)]$.
\item \textbf{Precomputed two-dimensional lookup tables} (MARLOWE, IM3D \cite{Ref-01,Ref-09}): interpolate $\theta_{\text{CM}}(\varepsilon, b/a_U)$ on logarithmic grids. Lookup tables approach analytic speed, yet require regenerating multi-megabyte tables whenever the screening function or pairwise repulsive stiffness is modified (for instance, when adopting ab initio pair-specific potentials or mild screening-length adjustments $\alpha_{\text{He}}(Z_2)$ for low-energy helium--metal reflection).
\item \textbf{Direct numerical quadrature} (RustBCA \cite{Ref-10} and the reference implementation examined here): transforms the semi-infinite integral onto $x = r_{\min}/r \in [0, 1]$ and integrates directly via $N$-point Gauss--Mehler quadrature with Chebyshev nodes $x_k = \cos\!\bigl[\pi(2k-1)/(4N)\bigr]$ ($k = 1,\dots,N$):
\end{enumerate}
\begin{equation}
\label{eq:2.2}
\theta_{\text{CM}} \approx \pi - \frac{\pi b}{N r_{\min}} \sum_{k=1}^{N} \frac{1}{\sqrt{g(x_k)}}, \qquad g(x) = \frac{1 - \dfrac{V(r_{\min}/x)}{E_{\text{CM}}} - \left(\dfrac{b x}{r_{\min}}\right)^2}{1 - x^2}
\end{equation}
A well-known numerical pitfall in Eq.~(\ref{eq:2.2}) is the $0/0$ removable singularity as $x \to 1$ ($r \to r_{\min}$), where direct floating-point subtraction amplifies cancellation noise. A numerically stable, potential-agnostic remedy is to evaluate the exact \textbf{L'H\^opital limit} using the analytic radial derivative $\mathrm{d}V/\mathrm{d}r$ whenever $|1 - x| < 10^{-6}$:

\begin{equation}
\label{eq:2.3}
\lim_{x \to 1} g(x) = \frac{1}{2}\!\left[-\frac{r_{\min}}{E_{\text{CM}}}\left.\frac{\mathrm{d}V}{\mathrm{d}r}\right|_{r_{\min}} + 2\left(\frac{b}{r_{\min}}\right)^2\right]
\end{equation}
Fig.~\ref{fig:2}(a) quantifies the resulting accuracy--extensibility trade-off across six decades of reduced energy $\varepsilon \in [10^{-4}, 10^2]$ against a 256-point reference solution. Whereas Biersack's MAGIC formula exhibits relative errors of $0.06\%\text{--}2.5\%$ throughout this range, 32-point desingularized Gauss--Mehler quadrature maintains relative error below $10^{-5}\%$ for $\varepsilon \le 1$ and below $6 \times 10^{-4}\%$ up to $\varepsilon = 10^2$---a three-to-five order-of-magnitude numerical quadrature margin relative to the 256-point ZBL reference---while remaining compatible with any smooth, monotonically repulsive pairwise potential without coefficient refitting. The engineering cost is transparent: direct 32-point quadrature (together with 50-iteration bisection for $r_{\min}$) represents the single largest computational hotspot in uncached single-ion trajectories (Sec.~\ref{sec:7.2}). A practical workflow is to adopt desingularized Gauss--Mehler quadrature as a high-accuracy reference kernel during physics development and validation, and optionally layer an adaptive spline cache on top for billion-ion production campaigns (Sec.~\ref{sec:7.3}) \cite{Ref-05,Ref-10}.

\subsubsection{Classical Time-Integral Shift $\tau$, True Lattice-Site Recoil Birth, and Unified Surface Barrier Refraction}\label{sec:2.1.2}
Higher-fidelity collision trees apply three kinematic refinements sequentially along each collision-and-escape trajectory \cite{Ref-01,Ref-13,Ref-17,Ref-18}:

\begin{enumerate}
\item \textbf{Classical time-integral spatial shift ($\tau$).} In screened Coulomb collisions, the asymptotes of the incoming and outgoing trajectories do not intersect at the point of closest approach. Following Robinson and Torrens \cite{Ref-01}, the projectile experiences an axial time-integral shift along its incoming flight direction:
\end{enumerate}
\begin{equation}
\label{eq:2.4}
\tau = \sqrt{\max\!\left(0,\, r_{\min}^2 - b^2\right)}\,\sin\!\left(\frac{\theta_{\text{CM}}}{2}\right), \qquad \Delta x_{\text{eff}} = \max\!\left(0.05\,\Delta x,\; \Delta x - \bar{\tau}\cos\!\left(\frac{\bar{\theta}_{\text{CM}}}{2}\right)\right)
\end{equation}
where $\bar{\tau}$ and $\bar{\theta}_{\text{CM}}$ denote the partner-averaged time integral and deflection angle for simultaneous collisions (reducing to $\tau$ and $\theta_{\text{CM}}$ for single binary collisions). Applying $\Delta x_{\text{eff}}$ prior to velocity rotation reduces premature trajectory deflection in close, large-angle collisions while preventing backward steps.

\begin{enumerate}\setcounter{enumi}{1}
\item \textbf{True lattice-site recoil birth and binding-energy partitioning.} Spawning secondary recoils at the projectile's deflection apex $\mathbf{r}_{\text{proj}}$ destroys the collinearity of RCSs along close-packed atomic rows. Instead, each displaced target atom is initialized at its struck lattice coordinate $\mathbf{r}_{\text{atom}} = \mathbf{r}_{\text{proj}} + \Delta x\,\hat{\mathbf{u}} + \mathbf{b}$. When transferred kinetic energy $T = \gamma E\sin^2(\theta_{\text{CM}}/2)$ (with $\gamma = 4 M_1 M_2 / (M_1 + M_2)^2$) exceeds the directional displacement threshold $E_d(\hat{\mathbf{d}})$, the recoil expends the local lattice binding energy $E_b = \min(E_{\text{coh}}, E_d(\hat{\mathbf{d}}))$ (with cohesive energy $E_{\text{coh}}$) \cite{Ref-13} and enters the cascade stack with kinetic energy $E_{\text{recoil}} = T - E_b$, while $E_b$ is deposited locally as lattice thermal-spike energy. Sub-threshold transfers ($T \le E_d$) leave the atom bound and route the entire energy $T$ into the local thermal-spike grid, closing the per-collision nuclear energy balance.
\end{enumerate}
\begin{enumerate}\setcounter{enumi}{2}
\item \textbf{Unified front-surface crossing and planar refraction.} Routing outward-moving particles that traverse the free surface during \textit{either} free flight or post-collision steps through a single unified surface-crossing handler prevents path-dependent bookkeeping leaks. Primary projectiles exiting the target terminate immediately and increment the backscattering tally ($N_{\text{backscattered}}$), remaining completely isolated from host defect pools. Secondary target recoils encounter a planar surface binding barrier $U_s$ (default $U_s = E_{\text{coh}}$ \cite{Ref-17}, modulated by crystal orientation on polycrystalline faces in Sec.~\ref{sec:6.1}): if the normal kinetic energy satisfies $E_\perp = E u_x^2 > U_s$, the recoil escapes with reduced energy $E_{\text{out}} = E - U_s$ and refracts away from the inward normal according to
\end{enumerate}
\begin{equation}
\label{eq:2.5}
u_{x,\text{out}} = -\sqrt{\frac{E u_x^2 - U_s}{E - U_s}}, \qquad (u_y, u_z)_{\text{out}} = (u_y, u_z)\sqrt{\frac{E}{E - U_s}}
\end{equation}
simultaneously injecting a host surface-sputter vacancy at its recorded lattice birth site (Sec.~\ref{sec:5.1}). Conversely, sub-threshold recoils ($E_\perp \le U_s$) undergo specular reflection back into the near-surface region, preserving shallow cascade energy deposition. Fig.~\ref{fig:2}(b) tests this unified surface-barrier formulation for $2\text{ keV}$ $\text{Ar} \to \text{Fe, W, Si}$ across polar incidence angles $\theta \in [0^\circ, 82^\circ]$: sputtering yields rise monotonically from normal incidence ($Y = 0.30, 0.12, 0.385\text{ atoms/ion}$ for Fe, W, and Si, respectively) to characteristic Sigmund oblique maxima. Specifically, Fe peaks at $Y = 1.855$ near $75^\circ$ before turning over to $1.79$ at $82^\circ$ due to grazing-angle projectile reflection, while W and Si rise monotonically to $0.675$ and $2.80$ at the $82^\circ$ scan limit (prior to grazing-angle turnover), qualitatively consistent with the oblique-angle trends compiled by Behrisch and Eckstein \cite{Ref-17,Ref-18}.

\subsection{Local/Nonlocal Electronic Stopping Coupling and Light-Ion / Semiconductor $Z_1$ Oscillation Calibration}\label{sec:2.2}
Alongside the elastic nuclear collisions of Sec.~\ref{sec:2.1}, energetic ions lose kinetic energy continuously to target electrons. A purely nonlocal electronic friction model ($\Delta E_e = \rho S_e(E)\,\Delta x$) is accurate in random amorphous solids but systematically underpredicts deep channeling tails in crystals, because channeled ions glide along open inter-row axes where electron density is lower than the spatial average. The reference electronic-stopping formulation builds a transferable dual-channel coupling ($w_{\text{loc}} + w_{\text{nonloc}} = 1$, default equipartition $0.5$) in three stages---macroscopic nonlocal cross-section, local impact-parameter partitioning, and tiered $Z_1$ oscillation calibration \cite{Ref-19,Ref-20,Ref-21}:

\begin{enumerate}
\item \textbf{Harmonic nonlocal stopping with low-energy electronic-stopping cutoff.} To bridge velocity-proportional Lindhard--Scharff friction ($S_{\text{LS}} = \zeta_{Z_1, Z_2}\,k_L \sqrt{E}$) at low energies with high-energy Bethe--Bloch stopping ($S_{\text{BB}}$) without unphysical $\sqrt{E}$ divergence above $\sim 25\text{ keV/amu}$, the reference stopping cross-section uses Biersack--Varelas harmonic interpolation modulated by a smooth $5.0\text{ eV}$ low-energy stopping cutoff to prevent unphysical damping of thermal lattice vibrations \cite{Ref-12,Ref-19,Ref-22}:
\end{enumerate}
\begin{equation}
\label{eq:2.6}
\begin{gathered}\frac{1}{S_e^{\text{raw}}(E)} = \frac{1}{S_{\text{LS}}(E)} + \frac{1}{S_{\text{BB}}(E)},\qquad S_e(E) = f_{\text{cut}}(E)\,S_e^{\text{raw}}(E), \\ f_{\text{cut}}(E) = \begin{cases} 0, & E \le 5\text{ eV}, \\ \tanh^2\!\left(\dfrac{E - 5\text{ eV}}{5\text{ eV}}\right), & E > 5\text{ eV}. \end{cases}\end{gathered}
\end{equation}
\begin{enumerate}\setcounter{enumi}{1}
\item \textbf{Exactly normalized Oen--Robinson local loss.} At each collision vertex with closest approach $r_{\min}$, the localized shell-penetration loss follows Oen and Robinson \cite{Ref-20}:
\end{enumerate}
\begin{equation}
\label{eq:2.7}
\Delta E_{e,\text{loc}}(E, r_{\min}) = w_{\text{loc}}\,\frac{\alpha^2}{2\pi a_U^2}\,S_e(E)\exp\!\left(-\frac{\alpha r_{\min}}{a_U}\right), \qquad \alpha = 0.3
\end{equation}
In the straight-line limit ($r_{\min} \approx b$), the prefactor $\alpha^2 / (2\pi a_U^2)$ in Eq.~(\ref{eq:2.7}) is the \textbf{exact} normalization constant satisfying $\int_0^{\infty} \Delta E_{e,\text{loc}}(E, b)\,2\pi b\,\mathrm{d}b \equiv w_{\text{loc}} S_e(E)$. Inserting an extra empirical prefactor (a frequent transcription error when adapting the original Oen--Robinson notation where $0.045 = \alpha^2/2$ already absorbs $\alpha^2$) distorts the random-target stopping integral by an order of magnitude. When normalized consistently as in Eq.~(\ref{eq:2.7}), in the straight-line, unbounded-$b$ limit, random amorphous trajectories recover the macroscopic stopping cross-section $S_e(E)$ independently of $w_{\text{loc}}$, whereas channeled ions maintaining large $r_{\min}$ experience reduced electronic friction. Fig.~\ref{fig:2}(c) demonstrates this decoupling directly for $10\text{ keV}$ $\text{B} \to c\text{-Si}\langle 100\rangle$: sweeping $w_{\text{loc}}$ from $0.0$ (pure nonlocal friction) to $1.0$ (pure local Oen--Robinson) extends mean $R_p$ monotonically from $737.9\text{ \text{\AA}}$ (through $815.6\text{ \text{\AA}}$ at equipartition $w_{\text{loc}} = 0.5$) to $923.2\text{ \text{\AA}}$, while the 90th-percentile channeling tail $P_{90}$ expands by $+42.8\%$ from $1019.6\text{ \text{\AA}}$ to $1456.0\text{ \text{\AA}}$.

\begin{figure}[!htbp]
\centering
\includegraphics[width=0.94\textwidth,height=0.74\textheight,keepaspectratio]{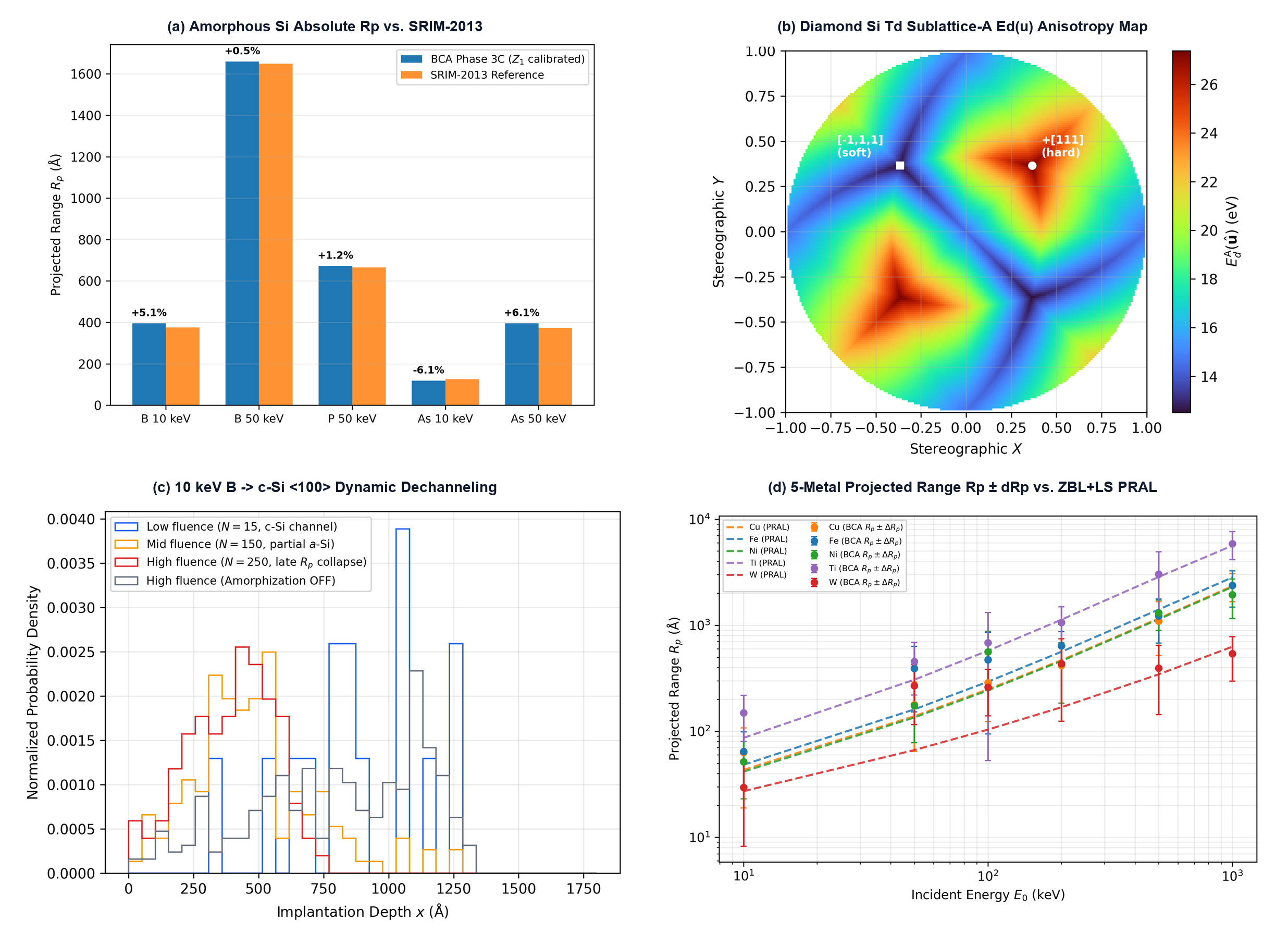}
\caption{Benchmarks and ablation tests of heterogeneous electronic stopping, non-centrosymmetric displacement thresholds, and mutually exclusive dynamic dechanneling across covalent silicon and five transition metals. \textbf{(a)} Ensemble-mean projected range $R_p$ ($\text{\text{\AA}}$) comparison against SRIM-2013 for $10\text{--}50\text{ keV}$ $\text{B/P/As}$ and $0.1\text{--}40\text{ keV}$ $\text{He}$ in $a\text{-Si}$ under tiered $Z_1$ oscillation calibration, contrasted against uncalibrated Lindhard--Scharff stopping and $c\text{-Si}$ $\langle 100\rangle/\langle 110\rangle$ channeling. \textbf{(b)} Analytical stereographic map of normalized displacement threshold $E_d / E_{d,\min}$ on diamond-cubic Si sublattice A (121-node $T_d$ mesh) showing the hard $+\langle 111\rangle$ covalent bond vs. soft $-\langle 111\rangle$ tetrahedral cavity. \textbf{(c)} High-fluence dynamic dechanneling ($R_p$ vs. fluence, $N = 220$ cumulative ions, $300\text{ K}$, fixed-seed runs) of $10\text{ keV}$ $\text{B} \to c\text{-Si}\langle 100\rangle$ governed by the Step-0 mutually exclusive amorphous/crystalline contract. \textbf{(d)} 60-cell free-surface projected range benchmark (5 metals $\times$ 6 energies $\times$ 2 overlap modes) across $\text{Cu, Fe, Ni, Ti, W}$ from $10$ to $1000\text{ keV}$ plotting BCA $R_p$ relative to analytical ZBL+LS PRAL reference ranges.}
\label{fig:3}
\end{figure}

\begin{enumerate}\setcounter{enumi}{2}
\item \textbf{Tiered $Z_1$ oscillation calibration without metallic regression.} Because Lindhard--Scharff theory treats the projectile and target electron clouds in a Thomas--Fermi statistical average, it omits atomic-shell $Z_1$ oscillations---measured in silicon by Eisen \cite{Ref-23}---causing strong systematic range errors for light dopants such as boron ($Z_1 = 5$, sitting near an oscillation peak) vs. arsenic ($Z_1 = 33$, near a trough). Following Paradigm I, low-energy oscillation multipliers $\zeta_{Z_1, Z_2}$ are isolated in a tiered lookup table: all non-He metallic pairs retain $\zeta = 1.0$ (leaving those baseline metallic stopping tables unchanged), while silicon ($Z_2 = 14$) applies calibrated multipliers ($\text{He}: 1.12$, $\text{B}: 1.85$, $\text{Si}: 1.20$, $\text{P}: 1.25$, $\text{Ar}: 0.95$, $\text{As}: 0.88$) and low-energy $\text{He} \to \text{metals}$ applies mild stopping/screening refinements ($k_e^{\text{He}} = 1.05\text{--}1.08$, $\alpha_{\text{He}} = 0.94\text{--}0.97$). As shown in Fig.~\ref{fig:3}(a) (collected with the Sec.~\ref{sec:2.3} benchmarks in Fig.~\ref{fig:3}), this tiered calibration brings $10\text{--}50\text{ keV}$ $\text{B/P/As} \to a\text{-Si}$ projected ranges within $0.5\%\text{--}6.1\%$ of SRIM-2013: 10 keV B ($395.3$ vs. $376.0\text{ \text{\AA}}$, $+5.1\%$), 50 keV B ($1659.0$ vs. $1650.0\text{ \text{\AA}}$, $+0.5\%$), 50 keV P ($672.9$ vs. $665.0\text{ \text{\AA}}$, $+1.2\%$), and 10/50 keV As ($-6.1\%/+6.1\%$). Disabling $Z_1$ scaling ($\zeta = 1.0$) inflates the 10 keV B deviation to $+23.6\%$ ($464.7\text{ \text{\AA}}$). Across $0.1\text{--}40\text{ keV}$ $\text{He} \to a\text{-Si}$, agreement with SRIM-2013 remains within $1.9\%\text{--}4.7\%$ for $0.3\text{--}40\text{ keV}$ ($+10.8\%$ at $0.1\text{ keV}$). For single-crystal $10\text{ keV}$ $\text{B} \to c\text{-Si}$, the model separates random tilt ($7^\circ/22.5^\circ$, $R_p = 377.2\text{ \text{\AA}}$) from $\langle 100\rangle$ ($810.1\text{ \text{\AA}}$) and open $\langle 110\rangle$ ($1380.7\text{ \text{\AA}}$) channeling \cite{Ref-03,Ref-21}. On the metallic side, Fig.~\ref{fig:3}(d) benchmarks five core metals ($\text{Cu, Fe, Ni, Ti, W}$) across $10\text{--}1000\text{ keV}$ (60 free-surface cells: 5 metals $\times$ 6 energies $\times$ 2 overlap modes) against analytical ZBL+LS Projected Range Algorithm (PRAL) range calculations \cite{Ref-12,Ref-19}, yielding a median absolute range deviation of $15.6\%$ (root-mean-square, RMS, $\log_{10} R_p$ deviation $0.203$). The mean BCA/PRAL ratio of $1.416$ likely reflects both crystallographic channeling enhancement in the crystalline BCA trajectories at intermediate energies ($50\text{--}200\text{ keV}$) and the omission of free-surface backscattering truncation in infinite-medium analytical PRAL at $10\text{ keV}$, whereas at $1000\text{ keV}$ both formulations converge closely.
\end{enumerate}
\subsection{Amorphous / Multi-Lattice Crystalline Dual-Path Transport, Tetrahedral $T_d$ Anisotropy, and Mutually Exclusive Dynamic Dechanneling}\label{sec:2.3}
With elastic scattering (Sec.~\ref{sec:2.1}) and electronic stopping (Sec.~\ref{sec:2.2}) defined, trajectory fidelity next depends on how candidate collision partners are generated and updated as damage accumulates. This subsection outlines the dual-path amorphous/crystalline partner generator and channeling kinematics (Sec.~\ref{sec:2.3.1}), followed by non-centrosymmetric displacement thresholds and mutually exclusive dynamic dechanneling (Sec.~\ref{sec:2.3.2}).

\subsubsection{On-the-Fly Multi-Lattice Generation, Quantum Debye--Waller Vibrations, and MARLOWE Simultaneous Ring Collisions}\label{sec:2.3.1}
Supporting both disordered and crystalline targets without duplicating the transport loop can be achieved with a dual-path collision partner generator contrasting amorphous and crystalline geometries (Paradigm I):

\begin{itemize}
\item \textbf{Amorphous path:} draws exponentially distributed Poisson free-flight paths around mean atomic spacing $\rho^{-1/3}$ and area-uniform impact parameters $b \le b_{\max} = (\pi \rho^{2/3})^{-1/2}$ with random azimuth.
\item \textbf{On-the-fly multi-lattice crystalline path:} stores \textit{zero macroscopic atom arrays} in RAM; instead, at each flight step it generates candidate lattice sites on the fly inside a local $5 \times 5 \times 5$ unit-cell stencil around the projectile for BCC (2-atom basis), FCC (4-atom basis), orthorhombic HCP (4-atom basis of cell dimensions $(a_0, \sqrt{3}\,a_0, c_0)$), or 8-atom two-sublattice diamond cubic lattices.
\end{itemize}
Within the crystalline path, two complementary physical refinements---thermal lattice disorder and axial collision symmetry---govern channeling stability \cite{Ref-01,Ref-07,Ref-24}:

\begin{enumerate}
\item \textbf{Quantum-corrected Debye--Waller thermal vibration amplitude.} Lattice atoms are displaced from ideal sites by $\Delta \mathbf{r}_{\text{th}} \sim \mathcal{N}(0, u_1^2 \mathbf{I})$, where the 1D root-mean-square amplitude $u_1(T)$ includes both finite-temperature phonon excitation and zero-point quantum motion ($+\frac{1}{4}$ term) \cite{Ref-24}:
\end{enumerate}
\begin{equation}
\label{eq:2.8}
\begin{gathered}u_1(T) = \sqrt{\frac{3\hbar^2}{M k_B \Theta_D}\!\left[\frac{\Phi(x)}{x} + \frac{1}{4}\right]} = 12.0615 \sqrt{\frac{1}{M \Theta_D}\!\left[\frac{\Phi(x)}{x} + \frac{1}{4}\right]}\text{ \text{\AA}}, \\ x = \frac{\Theta_D}{T}, \quad \Phi(x) = \frac{1}{x}\int_0^x \frac{t\,\mathrm{d}t}{e^t - 1}\end{gathered}
\end{equation}
Evaluating $\Phi(x)$ (with target Debye temperature $\Theta_D$) via 64-point midpoint quadrature (with the analytic small-$x$ series $\Phi(x) \approx 1 - x/4 + x^2/36$ for $x \le 10^{-4}$) produces accurate Debye-model room-temperature amplitudes ($u_1 = 0.0617\text{ \text{\AA}}$ for $\alpha$-Fe at $\Theta_D = 470\text{ K}$; $u_1 = 0.0394\text{ \text{\AA}}$ for W at $\Theta_D = 400\text{ K}$) and avoids the $>50\%$ overestimation common in simplified high-temperature approximations.

\begin{enumerate}\setcounter{enumi}{1}
\item \textbf{MARLOWE simultaneous ring collisions.} An ion steering down a symmetric $\langle 100\rangle$ or $\langle 110\rangle$ channel approaches a ring of $m$ equidistant wall atoms simultaneously ($\Delta x_k - \Delta x_{\min} \le 0.05\text{ \text{\AA}}$). Selecting a single partner arbitrarily breaks axial symmetry and injects spurious transverse kicks. Following MARLOWE \cite{Ref-01}, kinematics $\{T_k, \theta_{\text{lab},k}, \phi_k\}$ are computed independently for all $m$ partners in the ring and superposed vectorially in momentum space:
\end{enumerate}
\begin{equation}
\label{eq:2.9}
\frac{\Delta \mathbf{p}_k}{p_0} = (\cos\theta_{\text{lab},k} - 1)\hat{\mathbf{u}} + \sin\theta_{\text{lab},k}(\hat{\mathbf{v}}\cos\phi_k + \hat{\mathbf{w}}\sin\phi_k), \qquad \hat{\mathbf{u}}_{\text{new}} = \frac{\hat{\mathbf{u}} + \sum_{k=1}^{m} \Delta \mathbf{p}_k / p_0}{\left\|\hat{\mathbf{u}} + \sum_{k=1}^{m} \Delta \mathbf{p}_k / p_0\right\|}
\end{equation}
subject to strict total energy-transfer clamping $\sum_{k=1}^{m} (T_k + \Delta E_{e,\text{loc},k}) \le E_{\text{in}}$. Fig.~\ref{fig:2}(d) illustrates the resulting thermal dechanneling sensitivity for $100\text{ keV}$ $\text{Fe} \to \text{Fe}$: compared to the amorphous baseline ($R_p = 314.3\text{ \text{\AA}}$), $\langle 100\rangle$ channeling extends penetration by $7.56\times$ at $77\text{ K}$ ($2375.7\text{ \text{\AA}}$) and contracts progressively under increasing Debye--Waller phonon broadening to $1789.9\text{ \text{\AA}}$ at $300\text{ K}$ and $1084.7\text{ \text{\AA}}$ at $900\text{ K}$.

\subsubsection{Non-Centrosymmetric $T_d$ Displacement-Threshold Surfaces and the Mutually Exclusive Dynamic Dechanneling Contract}\label{sec:2.3.2}
Extending crystalline BCA to covalent semiconductors and high-fluence cumulative irradiation exposes two orthogonal design pitfalls---non-centrosymmetric displacement-threshold polarity (Paradigm I) and overlapping dynamic dechanneling channels (Paradigm II):

\begin{enumerate}
\item \textbf{Non-centrosymmetric site symmetry in diamond-cubic thresholds ($T_d$ vs. $O_h$).} In cubic metals (BCC/FCC), centrosymmetric site symmetry ($O_h$, order 48) allows any recoil unit vector $\hat{\mathbf{d}}$ to be folded into the single irreducible standard stereographic triangle $[100]\text{--}[110]\text{--}[111]$. In diamond-cubic silicon, the crystal space group ($Fd\bar{3}m$) is globally centrosymmetric through bond-midpoint inversion swapping the two interpenetrating FCC sublattices \textbf{A} ($s_{\text{sub}} = +1$, covalent bonds along $+\langle 111\rangle$) and \textbf{B} ($s_{\text{sub}} = -1$, bonds along $-\langle 111\rangle$). However, each individual lattice site has the non-centrosymmetric, achiral tetrahedral site point group $T_d$ (order 24): pushing an A-site atom directly into a nearest-neighbor covalent bond along $+[111]$ requires more than twice the displacement energy of pushing it into the open tetrahedral interstitial void along $-[111]$ \cite{Ref-25,Ref-26}. A compact way to capture this polarity without dense 3D lookup tables is to tag each struck lattice atom with its sublattice parity $s_{\text{sub}} \in \{+1, -1\}$ and compute the exact $T_d$ \textbf{octant-parity invariant}:
\end{enumerate}
\begin{equation}
\label{eq:2.10}
\sigma = \operatorname{sgn}(d_x d_y d_z)\cdot s_{\text{sub}} \in \{+1, -1\}
\end{equation}
Sorting $|d_x|, |d_y|, |d_z|$ into $a \ge b \ge c \ge 0$ maps $\hat{\mathbf{d}}$ onto a pair of simplex-10 barycentric triangles sharing the planar $[100]\text{--}[110]$ seam ($c = 0$)---66 nodes for the hard bond-pointing octant ($\sigma = +1$, $E_d^{\text{A}}(+[111])/E_{d,\min} = 2.20$) and 55 unique off-seam nodes for the soft tetrahedral-void (back-bond) octant ($\sigma = -1$, $E_d^{\text{A}}(-[111])/E_{d,\min} = 1.00$, with $E_{d,\min} = 12.5\text{ eV}$), totaling 121 unique $T_d$ grid nodes. This dual-simplex construction enforces inversion duality $E_d^{\text{B}}(\hat{\mathbf{d}}) \equiv E_d^{\text{A}}(-\hat{\mathbf{d}})$ and $C^0$ seam continuity in $O(1)$ lookup time (Fig.~\ref{fig:3}(b)).

\begin{enumerate}\setcounter{enumi}{1}
\item \textbf{Mutually exclusive dynamic dechanneling (Paradigm II).} During high-fluence cumulative irradiation, previously accumulated crystal disorder feeds back onto subsequent projectiles via three crystalline mechanisms \cite{Ref-27,Ref-28}. These are: (i) \textit{vacancy site skipping}, which omits ideal lattice sites within a lookup tolerance of an active registered vacancy; (ii) \textit{static dislocation-loop strain broadening}, which superposes Qu\'er\'e-inspired elastic displacement fields $u_{\text{static}}^2(\mathbf{r}) = \sum_c [\alpha_{\text{disl}} a_0 r_{d,c}^2 / (d_c^2 + r_{d,c}^2)]^2$ onto $u_1^2(T)$ in quadrature \cite{Ref-28}; and (iii) \textit{off-lattice interstitial channel obstruction}, which injects registered SIAs directly as collision partners inside open channels. When a continuous 3D amorphous fraction field $f_a(\mathbf{r}) \in [0, 1]$ is simultaneously active in covalent silicon (Sec.~\ref{sec:6.3}), stacking these three crystalline mechanisms on top of amorphous random scattering would severely \textbf{double-count dechanneling}. The Paradigm II contract places an explicit \textbf{Step-0 mutually exclusive branch} at the very entry of the collision partner query: with probability $f_a(\mathbf{r})$, the projectile switches immediately to randomized amorphous collision mechanics and \textit{returns early}, ensuring that vacancy skipping, static loop strain, and interstitial obstruction operate only inside the remaining $(1 - f_a)$ crystalline fraction. Furthermore, in the open 8-atom diamond cell ($a_0 = 5.431\text{ \text{\AA}}$, $d_{\text{NN}} = 0.433\,a_0 = 2.352\text{ \text{\AA}}$), scaling the vacancy-skipping tolerance to $0.45\,d_{\text{NN}} = 1.058\text{ \text{\AA}}$ (rather than the metallic $0.45\,a_0 = 2.444\text{ \text{\AA}} > d_{\text{NN}}$) prevents a single vacancy from erroneously erasing its four intact covalent nearest neighbors.
\end{enumerate}
Fig.~\ref{fig:3}(c) tests this dynamic dechanneling contract in cumulative $10\text{ keV}$ $\text{B} \to c\text{-Si}\langle 100\rangle$ implantation from $6 \times 10^{13}$ to $1 \times 10^{15}\text{ ions cm}^{-2}$. As the buried continuous amorphous layer thickness $h_{a\text{-Si}}$ builds from $0.5\text{ \text{\AA}}$ ($6 \times 10^{13}$) through $36.5\text{ \text{\AA}}$ ($2.4 \times 10^{14}$) and $279.9\text{ \text{\AA}}$ ($6 \times 10^{14}$) to $480.2\text{ \text{\AA}}$ ($1 \times 10^{15}$), the late-ion projected range contracts monotonically from deep-channeled $868.5\text{ \text{\AA}}$ down to amorphous-like $391.9\text{ \text{\AA}}$---approaching the $395.3\text{ \text{\AA}}$ $a\text{-Si}$ reference baseline in Fig.~\ref{fig:3}(a) within $0.9\%$. By contrast, the identical high-fluence run with amorphization disabled retains deep channeling at $764.1\text{ \text{\AA}}$ even at $1 \times 10^{15}\text{ ions cm}^{-2}$, indicating that, within this model, the crystalline point-defect/loop channel and the Step-0 amorphous branch remain separated without double counting.

Together, the desingularized scattering quadrature, unified surface-barrier kinematics, dual-channel electronic stopping, and mutually exclusive dynamic dechanneling of Layer 1 supply energy-balanced recoil deposition fields without double counting. These femtosecond nuclear energy distributions pass directly into Layer 2 (Sec.~\ref{sec:3}), where picosecond thermal-spike quenching determines surviving primary defect counts and spatial clustering.

\section{From Ballistic Cascades to Primary Damage Morphology: Pseudo-MD Thermal Spikes, Topological Segmentation, and Unbiased Core--Shell Mapping}\label{sec:3}
\begin{quote}\small
\textbf{Design Paradigms Anchored in This Section}: \textbf{Paradigm II} (\textit{Zero-Double-Counting Responsibility Contracts}), \textbf{Paradigm IV} (\textit{Bidirectional Eulerian--Lagrangian Conservation Closure}), and \textbf{Paradigm V} (\textit{Physics-Anchored Intrinsic Scaling and Closed-Loop Verification}).
\end{quote}
Whereas Sec.~\ref{sec:2} resolves the femtosecond ballistic collision tree and nuclear energy deposition, raw ballistic displacement tallies omit the subsequent picosecond collective quench. Entering Layer 2 of the architecture (Fig.~\ref{fig:1}), this section details how deposited recoil energy is smoothed and segmented into molten thermal-spike cores (Sec.~\ref{sec:3.1}) and mapped onto spatially resolved, conservation-closed primary defect morphologies (Sec.~\ref{sec:3.2}).

\subsection{Conservative Thermal-Spike Smoothing, $O(N)$ Euclidean Distance Transform, and RCS-Derived Subcascade Threshold $\mu$}\label{sec:3.1}
Converting raw ballistic energy deposition into realistic primary defect yields involves resolving the transient nanoscale molten core and deciding when energetic cascades fragment into independent subcascades. We first present the energy-conserving 3D smoothing, melting criterion, and linear-time geometric segmentation pipeline (Sec.~\ref{sec:3.1.1}), and then formulate the crystal-geometry-anchored subcascade fragmentation threshold $\mu$ (Sec.~\ref{sec:3.1.2}).

\subsubsection{Ambient-Temperature-Referenced Melting Enthalpy, Conservative 3D Gaussian Diffusion, and Exact Linear-Time $O(N)$ EDT}\label{sec:3.1.1}
Raw binary-collision displacement counts---formalized by the Norgett--Robinson--Torrens (NRT-1975) standard $N_{\text{NRT}}(T_d) = 0.8\,T_d / (2 E_{d,\text{avg}})$ (where $T_d$ denotes nuclear damage energy, distinct from the $T_d$ point group in Sec.~\ref{sec:2.3}) \cite{Ref-13}---overestimate surviving primary Frenkel pairs in dense transition-metal cascades by $3\text{--}5\times$ and discard all three-dimensional (3D) spatial clustering information \cite{Ref-11,Ref-16}. The physical reason is well established from MD: during the $0.1\text{--}10\text{ ps}$ quenching phase following ballistic stopping, concentrated nuclear energy deposition transiently melts a nanoscale core within which rapid collective atomic rearrangement annihilates $60\%\text{--}80\%$ of ballistic displacements while ejecting self-interstitial atoms (SIAs) and dislocation-loop embryos into a surrounding compressive shock shell \cite{Ref-29,Ref-30,Ref-31,Ref-32}.

To couple discrete BCA recoil trees with continuum thermal-spike physics, our reference framework employs a \textbf{pseudo-MD Eulerian energy-to-topology pipeline} operating in three sequential stages---energy smoothing, local melting detection, and multi-lobe geometric segmentation---with explicit energy and defect accounting (Paradigms II and IV):

\begin{enumerate}
\item \textbf{Conservative 3D Gaussian thermal diffusion and electron--phonon damping.} As ballistic recoils come to rest or transfer sub-threshold energy, nuclear energy deposition is accumulated onto a sparse unit-cell grid of volume $V_{\text{cell}} = a_0^3$. Direct thresholding of raw cell energies produces severe discretization shot noise---such as single-voxel punctures inside hot molten lobes and artificial fragmentation of compact cores. To emulate thermal equilibration over the $\sim 0.3\text{ ps}$ spike lifetime without sacrificing energy accounting, raw cell energies are convolved with a normalized $3 \times 3 \times 3$ three-dimensional Gaussian kernel of width $\sigma_{\text{th}} = 0.65\,a_0$ and damped by the material's electron--phonon coupling efficiency $\eta_{e\text{-ph}}$ ($0.92$ for metals, $0.60$ for covalent silicon) \cite{Ref-29,Ref-30}:
\end{enumerate}
\begin{equation}
\label{eq:3.1}
E_{\text{smooth}}(\mathbf{r}) = \eta_{e\text{-ph}} \sum_{\Delta\mathbf{r} \in \{-1,0,1\}^3} E_{\text{raw}}(\mathbf{r} + \Delta\mathbf{r})\, \frac{\exp\!\left(-\dfrac{\|\Delta\mathbf{r}\|^2}{2\sigma_{\text{th}}^2}\right)}{\sum_{\Delta\mathbf{r}'} \exp\!\left(-\dfrac{\|\Delta\mathbf{r}'\|^2}{2\sigma_{\text{th}}^2}\right)}
\end{equation}
The normalized Gaussian stencil conserves total deposited nuclear energy prior to $\eta_{e\text{-ph}}$ damping, separating \textit{topological shape detection} (evaluated on $E_{\text{smooth}}$) from \textit{survival budget evaluation} (evaluated on conserved raw subdomain $T_d$). Under Paradigm II, ballistic collision vertices do not directly insert persistent defects; sole authority over primary defect creation passes directly to the quenched thermal-spike solver.

\begin{figure}[!htbp]
\centering
\includegraphics[width=0.94\textwidth,height=0.74\textheight,keepaspectratio]{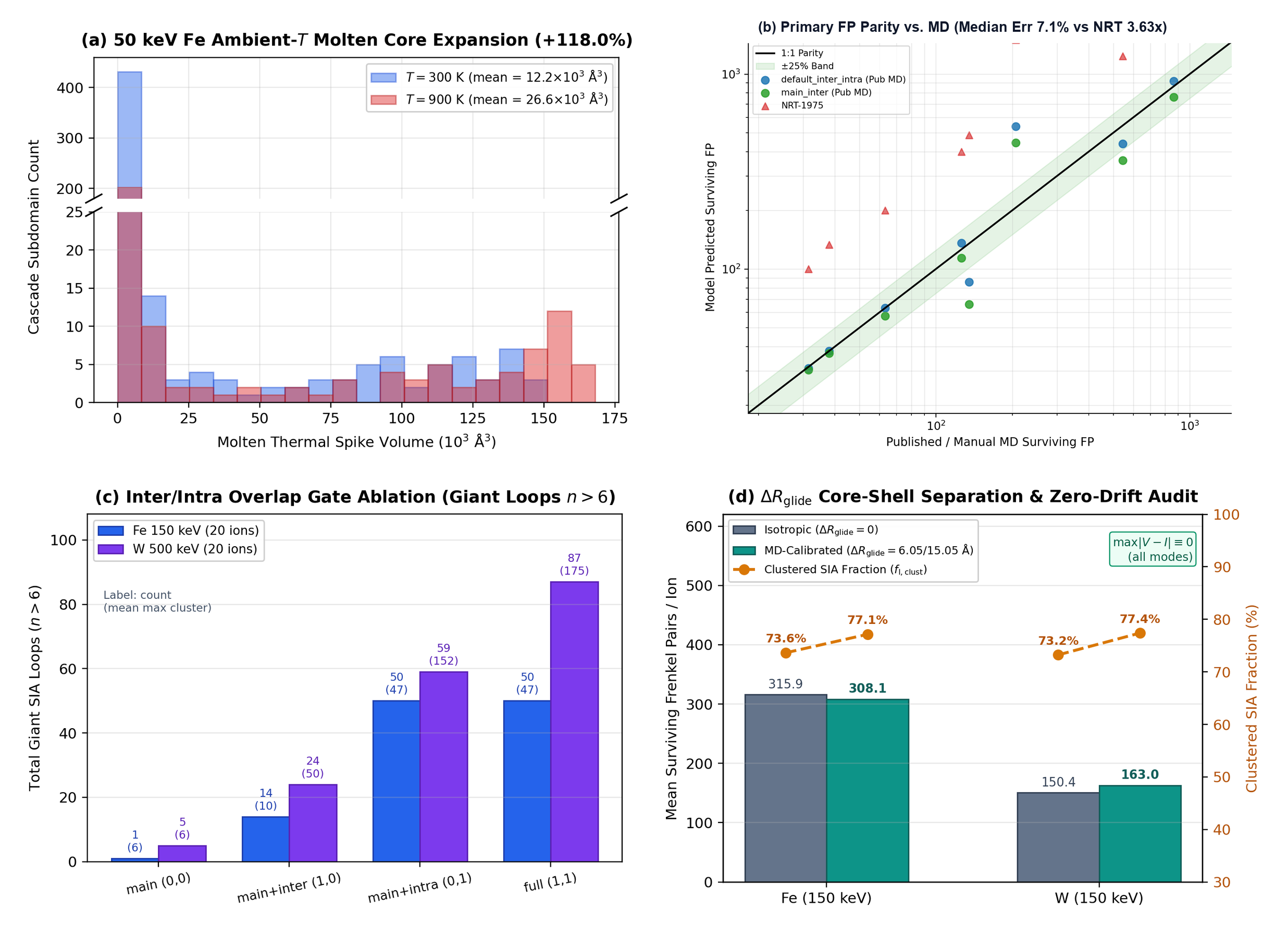}
\caption{Benchmarks and ablation studies of the pseudo-MD thermal spike, primary Frenkel-pair production, and core--shell morphological mapping. \textbf{(a)} Broken-axis cascade-count histograms of molten thermal-spike volume ($N = 50$ ions per temperature, $300\text{ K}$ vs. $900\text{ K}$) for $50\text{ keV}$ Fe cascades, demonstrating $+118.0\%$ mean expansion ($12{,}219 \to 26{,}635\text{ \text{\AA}}^3$) and tail growth beyond $150 \times 10^3\text{ \text{\AA}}^3$ under the ambient-temperature-referenced melting criterion, Eq. (3.2). \textbf{(b)} Parity plot of ensemble-mean surviving Frenkel pairs across the 160-condition 8-metal ($1\text{ keV}\text{--}1\text{ MeV}$) matrix against published MD databases \cite{Ref-11,Ref-16,Ref-34,Ref-35} and NRT-1975 (median abs deviation = 7.1\% relative to reference MD vs. NRT/MD = 3.63\(\times\)). \textbf{(c)} Ablation of the four inter-/intra-subdomain overlap gate combinations ($N = 20$ ions per configuration, $300\text{ K}$) in $150\text{ keV}$ Fe and $500\text{ keV}$ W (main (0,0), main+inter (1,0), main+intra (0,1), full (1,1)), quantifying giant SIA dislocation-loop emergence ($n > 6$ loops rising from $5 \to 24 \to 59 \to 87$ in W, with mean max cluster size annotated in parentheses). \textbf{(d)} Impact of MD-calibrated crowdion glide separation $\Delta R_{\text{glide}}$ ($6.05\text{ \text{\AA}}$ in Fe, $15.05\text{ \text{\AA}}$ in W) relative to the isotropic $\Delta R_{\text{glide}} = 0$ baseline at $150\text{ keV}$ ($N = 25$ ions per condition, $300\text{ K}$, fixed-seed runs), alongside closed single-cascade bulk mass conservation ($\max\lvert V - I\rvert \equiv 0$ across all modes, forming the closed-ledger foundation of Eq. (7.1)).}
\label{fig:4}
\end{figure}

\begin{enumerate}\setcounter{enumi}{1}
\item \textbf{Ambient-temperature-referenced local melting enthalpy.} Defining the local molten threshold relative to a fixed $300\text{ K}$ reference misses thermal softening of the cascade core during elevated-temperature irradiation. Accordingly, the melting enthalpy threshold per cell is anchored to the target ambient temperature $T_{\text{ambient}}$:
\end{enumerate}
\begin{equation}
\label{eq:3.2}
E_{\text{cell}} \ge E_{\text{melt}}(T_{\text{ambient}}) = N_{\text{atoms/cell}} \left[ 3 k_B \max\!\left(0,\, T_m - T_{\text{ambient}}\right) + \Delta H_m \right]
\end{equation}
where $3 k_B \max(0, T_m - T_{\text{ambient}})$ captures Dulong--Petit sensible heating up to the melting point $T_m$, and $\Delta H_m$ denotes the latent heat of fusion (approximated by Richards' rule $1.15\,k_B T_m$ for metals, or explicit covalent $\Delta H_m = 0.520\text{ eV/atom}$ for silicon). Anchoring Eq.~(\ref{eq:3.2}) to $T_{\text{ambient}}$ ensures that elevated target temperatures physically lower the sensible heat barrier while remaining bounded from below by the strictly positive latent-heat floor. Fig.~\ref{fig:4}(a) demonstrates this effect for $50\text{ keV}$ Fe cascades: raising $T_{\text{ambient}}$ from $300\text{ K}$ to $900\text{ K}$ reduces $E_{\text{melt}}$ by $27\%$ and expands the mean molten thermal-spike volume by $+118.0\%$, from $12{,}219\text{ \text{\AA}}^3$ to $26{,}635\text{ \text{\AA}}^3$, while visibly populating the large-spike tail up to $\sim 165 \times 10^3\text{ \text{\AA}}^3$.

\begin{enumerate}\setcounter{enumi}{2}
\item \textbf{Exact linear-time $O(N)$ 3D Euclidean Distance Transform (EDT) for multi-lobe core extraction.} High-energy subcascades frequently develop peanut-shaped or multi-lobed molten domains whose internal shockwave collisions nucleate giant dislocation loops (Sec.~\ref{sec:3.2.2}) \cite{Ref-32}. Naive local energy maxima are sensitive to flat plateaus or surface ripples. A geometrically exact, linear-time solution is provided by the separable parabolic lower-envelope EDT of Felzenszwalb and Huttenlocher \cite{Ref-33}, which computes for every voxel inside a connected molten domain $C_s$ the exact squared Euclidean distance to the nearest non-molten exterior voxel in three 1D passes, $O(N)$ total:
\end{enumerate}
\begin{equation}
\label{eq:3.3}
D^2(\mathbf{r}) = \min_{\mathbf{b} \notin C_s} \|\mathbf{r} - \mathbf{b}\|_2^2, \qquad \delta(\mathbf{r}) = \sqrt{D^2(\mathbf{r})}
\end{equation}
Regional plateau maxima of $D^2(\mathbf{r})$ yield candidate shock centers $\{\mathbf{c}_j\}$ that are filtered through three consecutive geometric and thermodynamic gates: (i) \textit{inscribed-sphere overlap suppression} (eliminating shallower peaks when $\|\mathbf{c}_A - \mathbf{c}_B\|_2 \le \delta_A + \delta_B$). Remaining pairs then pass (ii) \textit{dual geometric--thermal saddle necking verification}, requiring the line segment connecting distinct lobes to exhibit both a $\ge 40\%$ waist constriction ($\min_t \delta \le 0.60\min(\delta_A, \delta_B)$) and a genuine thermal saddle drop ($\min_t E_{\text{smooth}} \le 0.70\min(E_A, E_B)$), followed by (iii) \textit{closest-pair iterative coalescence} until all surviving centers satisfy $\|\mathbf{c}_A - \mathbf{c}_B\|_2 \ge \max(2\sigma_v, 2.5\,a_0)$ (where $\sigma_v$ is the molten vacancy-core radius defined in Eq.~(\ref{eq:3.5})). This three-gate EDT filtering pipeline suppresses single-core grid ripples while isolating genuine high-energy hydrodynamic bifurcations.

\subsubsection{Crystal-Geometry-Anchored Acoustic Subcascade Fragmentation Threshold $\mu = N_{\text{blast}} E_{d,\text{avg}}$ from RCS Range}\label{sec:3.1.2}
In classical radiation-damage theory, the energy threshold $\mu$ above which a single compact molten spike fragments into autonomous subcascades is commonly treated as an empirical constant ($10\text{--}30\text{ keV}$). Following \textbf{Paradigm V} (\textit{Physics-Anchored Intrinsic Scaling}), $\mu$ can instead be estimated without element-specific empirical fitting from a characteristic propagation range of RCSs along close-packed crystal rows ($\langle 111\rangle$ in BCC, $\langle 110\rangle$ in FCC, and $\langle 11\bar{2}0\rangle$ in HCP) \cite{Ref-31}.

A localized thermal spike acts as an acoustic piston driving a compressive blast wave into the surrounding crystal. Under ambient thermal vibrations and cascade disorder, thermal defocusing limits stable in-line replacement propagation---crossing the first saddle at $0.5\,d_{\text{NN}}$, replacing neighbors at $1.0, 2.0, 3.0\,d_{\text{NN}}$, and ejecting the terminal crowdion/dumbbell midway to the fourth site---to a characteristic reach of $L_{\text{RCS}} = 3.5\,d_{\text{NN}}$. The minimum spherical blast-core volume capable of sustaining a coherent compressive wavefront over radius $L_{\text{RCS}}$ therefore contains

\begin{equation}
\label{eq:3.4}
N_{\text{blast}} = \frac{\frac{4}{3}\pi L_{\text{RCS}}^3}{\Omega_a} = \begin{cases} \sqrt{3}\pi (3.5)^3 \approx 233\text{ atoms} & (\text{BCC},\; \Omega_{\text{BCC}} = \frac{4}{3\sqrt{3}} d_{\text{NN}}^3), \\ \dfrac{4\sqrt{2}\pi}{3}(3.5)^3 \approx 254\text{ atoms} & (\text{FCC/HCP},\; \Omega_{\text{CP}} = \frac{1}{\sqrt{2}} d_{\text{NN}}^3), \end{cases}
\end{equation}
and the resulting crystal-anchored subcascade fragmentation threshold follows as $\mu = N_{\text{blast}} E_{d,\text{avg}}$ \cite{Ref-11,Ref-31}. The $+9\%$ difference between close-packed FCC/HCP ($254$ atoms: $\mu = 7.62\text{ keV}$ in Cu, $8.38\text{ keV}$ in Ni, $6.86\text{ keV}$ in Al) and BCC ($233$ atoms: $\mu = 9.32\text{ keV}$ in Fe, $20.97\text{ keV}$ in W, $15.15\text{ keV}$ in Mo) follows directly from the geometric ratio of atomic packing fractions in Eq.~(\ref{eq:3.4}) ($\eta_{\text{CP}} / \eta_{\text{BCC}} = 0.7405 / 0.6802$). Physically, $\mu$ unifies three distinct switches across the primary damage engine: when $E_{\text{sub}} < \mu$, all deposited energy remains inside a single acoustic envelope; once $E_{\text{sub}} \ge \mu$, subcascades project inter-subcascade acoustic shells (Sec.~\ref{sec:3.2.2}), activate supercritical intra-subdomain overlap proliferation, and govern high-energy clustering scaling \cite{Ref-34,Ref-35}.

Combined with the athermal recombination efficiency $\xi(T_d) = (1 - c_{\text{arc}})[T_d / (2.5\,E_{d,\text{avg}})]^{b_{\text{arc}}} + c_{\text{arc}}$ of the arc-dpa standard \cite{Ref-11,Ref-16,Ref-36}, this framework is benchmarked in Fig.~\ref{fig:4}(b) across a \textbf{160-condition benchmark matrix} spanning eight transition and refractory metals ($\text{Cu, Fe, Mo, Ni, Ta, Ti, V, W}$) from $1\text{ keV}$ to $1\text{ MeV}$ against published MD cascade databases \cite{Ref-11,Ref-16,Ref-34,Ref-35}. Across the matched published MD comparison points in this 8-metal matrix, the reference BCA--thermal-spike model yields a \textbf{median absolute deviation of $7.1\%$} relative to the reference MD datasets (mean BCA/MD = 1.147 in full overlap mode and 0.993 in inter-only mode, RMS $\log_{10}$ deviation $= 0.167$), compared with mean NRT/MD = 3.63\(\times\) for NRT-1975.

\subsection{Intrinsic Thermodynamic Core--Shell Scaling, Exclusion-Cone Placement, Subdomain Interference, and Unbiased Spontaneous Recombination Volume (SRV)}\label{sec:3.2}
Once the surviving Frenkel-pair budget is assigned to each segmented molten domain (Sec.~\ref{sec:3.1}), those defects must be placed into 3D coordinates without introducing radial bias, cluster overlap distortion, or integer rounding drift. The three parts below cover single-core thermodynamic scaling and exclusion-cone placement (Sec.~\ref{sec:3.2.1}), intra- and inter-subcascade shock-shell interference (Sec.~\ref{sec:3.2.2}), and grid-level integer conservation and unbiased close-pair recombination (Sec.~\ref{sec:3.2.3}).

\subsubsection{Intrinsic Core--Shell Scaling Laws and Shifted Log-Normal Spherical Exclusion-Cone Layout}\label{sec:3.2.1}
Placing surviving vacancies and SIAs into 3D space without element-specific radial curve fitting can be formulated with global prefactors ($k_v, b_{\text{sh}}$) anchored to intrinsic thermodynamic and acoustic quantities, paired with MD-calibrated $\Delta R_{\text{glide}}$ (Paradigm V) \cite{Ref-31,Ref-37}:

\begin{equation}
\label{eq:3.5}
\sigma_v = k_v \left(\frac{E_{\text{sub}}}{\rho\,E_{\text{coh}}}\right)^{1/3}, \qquad \sigma_i = (b_{\text{sh}}\cdot 10^{-6})\,C_s\,T_m
\end{equation}
where $\sigma_v$ is the molten vacancy-core radius scaled to cohesive energy density ($k_v = 0.58$), and $\sigma_i$ is the acoustic shock-layer thickness determined by longitudinal sound speed $C_s$ and melting temperature $T_m$ ($b_{\text{sh}} = 0.11$, giving $\sigma_i \approx 1.02\text{ \text{\AA}}$ in Fe and $2.12\text{ \text{\AA}}$ in W). The interstitial ejection distance beyond the molten core boundary is anchored to the ballistic/dynamic crowdion glide reach $\Delta R_{\text{glide}}$ measured directly from single-Frenkel-pair MD Wigner--Seitz separation (Sec.~\ref{sec:7.1.2}; e.g., $6.05\text{ \text{\AA}}$ for Fe and $15.05\text{ \text{\AA}}$ for W, with dimensionless auxiliary link $k_i^{\text{1D}} = (\Delta R_{\text{glide}}/a_0)(E_{m,\text{1D}}/E_{d,\min})$).

Two morphological artifacts commonly afflict analytic interstitial placement algorithms:

\begin{enumerate}
\item \textbf{Continuous angular $E_d(\hat{\mathbf{u}})$ modulation artifacts.} Continuously stretching the shell radius along soft crystal axes creates anisotropically spiked radial shells that artificially decouple neighboring interstitials and suppress realistic clustering.
\item \textbf{Coaxial cluster overlapping.} Randomly placing power-law-sampled SIA clusters ($P(s) \propto s^{-1.7}$, $s \in [1, 6]$ \cite{Ref-31,Ref-38}) around an isotropic core frequently stacks multiple loops along identical solid angles, underestimating elastic sweep-up and loop coalescence.
\end{enumerate}
A geometric placement recipe mitigates both artifacts simultaneously. First, the radial offset $x = r - \sigma_v > 0$ is sampled from a \textbf{size-dependent shifted log-normal distribution} ($\sigma = 0.25$) discretized into discrete nearest-neighbor jump bins $\Delta r_{\text{bin}} = d_{\text{NN}}$:

\begin{equation}
\label{eq:3.6}
\ln x_0(n) = \ln(\Delta R_{\text{glide}}) - \frac{n - 1}{5}\ln\!\left(\frac{\Delta R_{\text{glide}}}{a_0}\right), \qquad n \in [1, 6]
\end{equation}
so single monomers ($n = 1$) peak at $x_0(1) = \Delta R_{\text{glide}}$ to represent long-range crowdion ejection, whereas larger collective clusters ($n \ge 6$) peak at the high-density shock extrusion front $x_0(6) = a_0$. Second, placement proceeds in \textbf{descending cluster size order with spherical exclusion cones}: each placed cluster registers a planar loop radius $r_{\text{loop}}(n) = \sqrt{n\Omega_a / (\pi |\mathbf{b}|)} = a_0\sqrt{n/(\pi\sqrt{3})}$ (obtained directly from platelet volume conservation $\pi r_{\text{loop}}^2 |\mathbf{b}| = n\Omega_{\text{BCC}}$ with BCC atomic volume $\Omega_{\text{BCC}} = a_0^3/2$ and Burgers vector magnitude $|\mathbf{b}| = \frac{\sqrt{3}}{2}a_0$ for $\frac{1}{2}\langle 111\rangle$ prismatic loops) and an exclusion half-angle $\theta_{\text{excl}}(n) = \arcsin\min\!\bigl(0.95,\, r_{\text{loop}}(n)/R(n)\bigr)$. Subsequent smaller clusters or monomers are admitted only into unobstructed solid angles satisfying $\hat{\mathbf{u}}_i \cdot \hat{\mathbf{u}}_j < \cos(\theta_i + \theta_j)$, while overlapping conflicts coalesce directly into existing loops to emulate elastic sweep-up. As illustrated in Fig.~\ref{fig:4}(d) under the tested $150\text{ keV}$ conditions, activating MD-calibrated $\Delta R_{\text{glide}}$ preserves near-constant surviving FP counts in $150\text{ keV}$ Fe ($315.9 \to 308.1$) and W ($150.4 \to 163.0$) while increasing the clustered SIA fraction from $73.6\% \to 77.1\%$ in Fe and $73.2\% \to 77.4\%$ in W (raising mean maximum SIA cluster size in W from $21.6$ to $40.0$).

\subsubsection{Decoupled Bisecting-Plane Giant Dislocation-Loop Sweeping and Inter-Subcascade Acoustic-Shell Interference}\label{sec:3.2.2}
High-energy MD cascades in heavy metals routinely produce giant sessile and glissile dislocation loops ($n > 6\text{--}100+$ SIAs) that are not captured by independent $P(s) \propto s^{-1.7}$ fragmentation of isolated spherical cores \cite{Ref-32,Ref-34,Ref-35}. MD analyses by Calder et al. \cite{Ref-32} and Sand et al. \cite{Ref-34} identify two interference mechanisms. First, in \textbf{intra-subdomain bisecting-plane collision}, two molten lobes within the same connected spike launch opposing compressive shockwaves that meet at the bisecting plane, sweeping extruded SIAs into giant loops. Second, in \textbf{inter-subcascade acoustic-shell overlap}, shock shells from distinct supercritical subcascades ($E_{\text{sub}} \ge \mu$) intersect inside the cold intervening matrix.

A critical engineering requirement is \textbf{decoupling giant-loop sweeping from extra defect proliferation} so that turning either overlap gate on or off remains smooth across the $\mu$ energy boundary, executed in two sequential phases---intra-subdomain shock sweeping followed by inter-subcascade cold-matrix intersection:

\begin{enumerate}
\item \textbf{Phase 1 --- Bisecting-plane giant-loop sweeping (intra-subdomain).} Consider every coalesced lobe pair $(A, B)$ extracted by the $O(N)$ EDT whose core-anchored acoustic shells ($R_{s,\text{shell}} = \sigma_v + \max(\Delta R_{\text{glide}}, a_0)$) intersect ($2\sigma_v \le D_{AB} < 2 R_{s,\text{shell}}$). Sorted strongest head-on collision first, the normalized lens penetration depth $f_{\text{lens}}(D_{AB}) = \mathrm{clamp}\!\bigl[(2 R_{s,\text{shell}} - D_{AB}) / (2\max(\Delta R_{\text{glide}}, a_0)),\, 0,\, 1\bigr]$ sweeps a giant SIA loop ($s_{\text{giant}} \ge 6$) \textbf{out of the existing interstitial budget} $N_{I,\text{total}}$ along the bisecting intersection circle centered at $\frac{1}{2}(\mathbf{c}_A + \mathbf{c}_B)$ with radius $r_\perp = \sqrt{R_{s,\text{shell}}^2 - (D_{AB}/2)^2}$. Separately, supercritical extra Frenkel-pair generation activates only when $E_{\text{sub}} > \mu$ via the partition-normalized Gaussian lobe overlap $\phi_{\text{intra}} \in [0, 1)$ and a smooth soft gate:
\end{enumerate}
\begin{equation}
\label{eq:3.7}
\langle N_{\text{extra}}^{\text{intra}}\rangle = \beta_{\text{intra}} \left[\max\!\left(0,\, \frac{E_{\text{sub}} - \mu}{E_{\text{sub}}}\right)\right]^p \phi_{\text{intra}}\, N_{\text{arc}}(E_{\text{sub}}), \qquad p = 2.50
\end{equation}
\begin{enumerate}\setcounter{enumi}{1}
\item \textbf{Phase 2 --- Inter-subcascade cold-matrix shell intersection.} Subcascades satisfying $E_{\text{sub}} \ge \mu$ project discrete acoustic shells across $(R_s - 3\sigma_i) \le \|\mathbf{r} - \mathbf{c}_k\|_2 \le (R_s + 3\sigma_i)$ outside their molten cores; voxels visited by $N_{\text{subs}}(\mathbf{r}) \ge 2$ distinct subcascades stochastically nucleate extra interstitials directly in the cold overlap zone while assigning partner vacancies to one of the participating parent cores, preserving single-cascade $V\text{--}I$ integer parity.
\end{enumerate}
Fig.~\ref{fig:4}(c) quantifies this decoupling across all four gate combinations---main (0,0), main+inter (1,0), main+intra (0,1), and full (1,1)---for $150\text{ keV}$ Fe and $500\text{ keV}$ W (20 ions each). In $500\text{ keV}$ W, disabling overlap yields only 5 giant SIA loops ($n > 6$, mean max cluster 6.35), enabling inter-subcascade shells raises the count to 24 (49.75), and enabling intra-subdomain shock collision raises it to 59 (152.0). Enabling the full (1,1) coupling produces 87 giant loops with a mean maximum cluster size of 175.3 SIAs, qualitatively bridging the gap between isolated-core BCA primary damage and the large dislocation-loop tails reported in high-energy MD cascades \cite{Ref-34,Ref-35}.

\subsubsection{Geometric Lattice Density Caps, Remainder-Sorted Integer Conservation, and Euclidean-Ordered Unbiased SRV}\label{sec:3.2.3}
Three sequential discretization safeguards---governing cell capacity, integer rounding, and close-pair recombination---prevent cumulative systematic drift when mapping expected defect budgets onto lattice cells in high-fluence simulations:

\begin{enumerate}
\item \textbf{Physical lattice density saturation caps.} When overlapping cascades deposit defects into shared unit cells, unconstrained probabilistic sampling can stack $5\text{--}10$ vacancies into a 2-atom BCC unit cell. Enforcing a local geometric cap $N_V(\mathbf{r}) \le N_V^{\max} = \operatorname{round}(\rho\,a_0^3)$ (atoms per conventional cell, e.g. 2 in BCC Fe/W) and $N_I(\mathbf{r}) \le 3$ (adaptively relaxed to 8 in open 8-atom diamond silicon, Sec.~\ref{sec:6.3}) prevents non-physical local supersaturation while redirecting overflow to adjacent cells.
\item \textbf{Remainder-sorted integer normalization.} Assigning fractional expected cell occupancies $f_j = N_{\text{target}}\,w_j / \sum_m w_m$ via independent Bernoulli trials $n_j = \lfloor f_j \rfloor + \mathcal{B}(1, f_j - \lfloor f_j \rfloor)$ produces $\pm\sqrt{N_{\text{target}}}$ stochastic imbalances between total vacancies and total interstitials on every cascade. Over thousands of impacts, this random walk violates host conservation unless corrected. A remainder-sorted normalization remedy sorts candidate cells by fractional remainder $r_j = f_j - \lfloor f_j \rfloor$: if $\sum n_j < N_{\text{target}}$, cells below capacity are incremented in \textit{descending} order of $r_j$; if $\sum n_j > N_{\text{target}}$, populated cells are decremented in \textit{ascending} order of $r_j$, maintaining integer closure $\sum N_V \equiv \sum N_I \equiv N_{\text{target}}$ per cascade without introducing systematic mean-position bias.
\item \textbf{Euclidean-distance pre-sorted Spontaneous Recombination Volume (SRV).} Finally, unstable close Frenkel pairs inside the $50\text{--}80\,\Omega_a$ spontaneous recombination volume ($r \le r_{\text{srv}} \le \sqrt{3}\,a_0$) undergo barrierless recombination \cite{Ref-39,Ref-40,Ref-41,Ref-42}. Iterating over neighbor cells via a naive Cartesian triple loop ($\Delta x, \Delta y, \Delta z \in \{-r,\dots,+r\}$) systematically visits $(-x, -y, -z)$ corners \textit{before} $(+x, +y, +z)$ or closer axial neighbors, creating an artificial net vacancy--interstitial dipole drift along $-x$ that compounds under cumulative irradiation. Pre-sorting all relative neighbor offsets $\Delta\mathbf{r}_k$ once at initialization in strictly ascending order of squared Euclidean distance,
\end{enumerate}
\begin{equation}
\label{eq:3.8}
\|\Delta\mathbf{r}_1\|_2^2 \le \|\Delta\mathbf{r}_2\|_2^2 \le \dots \le \|\Delta\mathbf{r}_K\|_2^2 \le r_{\text{srv}}^2
\end{equation}
ensures that mutually closest Frenkel pairs annihilate first without directional raster bias. As audited directly in the zero-drift inset of Fig.~\ref{fig:4}(d) across all eight overlap configurations of Fe and W, combining lattice density caps, remainder-sorted normalization, and Euclidean-ordered SRV enforces closed single-cascade bulk parity ($\max |V - I| \equiv 0$, with open-boundary extensions governed globally by Eq.~(\ref{eq:7.1})) across all tested energies and overlap settings.

Together, the Layer 2 pipeline converts femtosecond ballistic energy deposition into spatially resolved, integer-conserved primary defect states that recover published MD damage trends without element-specific empirical curves. Section 4 next places these single-crystal kernels inside dense-voxel-free analytical polycrystalline aggregates to capture grain-boundary de-biasing, capture differentiation, and dynamic boundary migration.

\section{Breaking the Voxel Memory Wall: Dense-Voxel-Free Analytical Polycrystals and Grain-Boundary Co-Evolution}\label{sec:4}
\begin{quote}\small
\textbf{Design Paradigms Anchored in This Section}: \textbf{Paradigm II} (\textit{Zero-Double-Counting Responsibility Contracts}), \textbf{Paradigm III} (\textit{Dense-Voxel-Free Analytical Geometry and Spectral PDE Reduction}), and \textbf{Paradigm IV} (\textit{Bidirectional Eulerian--Lagrangian Conservation Closure}).
\end{quote}
Sections 2 and 3 treated ballistic transport and thermal-spike quenching inside homogeneous single-crystal or amorphous domains. Moving to Layer 3 of the architecture (Fig.~\ref{fig:1}), extending these kernels to realistic polycrystalline microstructures requires solving three coupled challenges: dense-voxel-free analytical grain representation and RVE scaling (Sec.~\ref{sec:4.1}), cross-boundary ballistic/thermal-spike de-biasing and grain-boundary character differentiation (Sec.~\ref{sec:4.2}), and long-time sink competition with volume-conserving boundary migration (Sec.~\ref{sec:4.3}).

\subsection{Analytical Laguerre--Voronoi Hyperplanes, $O(1)$ Triangle-Inequality Hint Grid, and RVE Scale Coupling}\label{sec:4.1}
Scaling crystalline BCA from single grains to mesoscopic polycrystals confronts two coupled computational barriers: 3D voxel memory explosion and impractical ion counts across coarse-grained cross-sections. We first detail the analytical Laguerre--Voronoi half-space representation and fixed hint grid (Sec.~\ref{sec:4.1.1}), and then introduce the RVE geometric scaling rules that keep coarse-grain fluences tractable (Sec.~\ref{sec:4.1.2}).

\subsubsection{Replacing $O(L^3)$ Dense Voxel Arrays: Analytical Laguerre Half-Spaces and Constant-Memory Hint Grids}\label{sec:4.1.1}
Extending BCA simulations from single crystals to realistic polycrystalline aggregates \cite{Ref-08,Ref-09} immediately triggers a severe $O(L^3)$ memory wall when implemented via regular 3D voxel grids. Resolving grain boundaries at near-atomic spacing ($\Delta x = 1.5\text{ \text{\AA}}$, storing 12 bytes per voxel for grain ID, neighbor ID, and 32-bit boundary patch ID) across a mesoscopic $d_g = 500\text{ nm}$ aggregate inside a scaled periodic box of side $L = 1.925\text{ }\mu\text{m}$ requires $2.11 \times 10^{12}$ voxels---or \textbf{24.2 TB of voxel RAM alone}, far exceeding standard workstations and even multi-node clusters. Simultaneously, regular cubic discretization introduces staircasing normal errors along inclined grain boundaries, corrupting directional boundary scattering and reflection.

Following \textbf{Paradigm III} (\textit{Dense-Voxel-Free Analytical Geometry}), the dense 3D lattice/grain voxel array is eliminated (0 MB grain-voxel storage, leaving only a fixed $\sim 1\text{ MB}$ $64^3$ spatial lookup hint grid and compact cascade grids) by adopting an analytical \textbf{Laguerre--Voronoi (weighted power-diagram) architecture} \cite{Ref-43,Ref-44}. A polycrystal of $N_g$ grains is parameterized compactly by seed coordinates $\mathbf{s}_i$, dynamic weights $w_i = r_i^2$, and Bunge $Z_1\text{--}X\text{--}Z_2$ Euler orientation matrices $\mathbf{R}_g = \mathbf{R}_z(\phi_1)\mathbf{R}_x(\Phi)\mathbf{R}_z(\phi_2)$ \cite{Ref-44}. For any spatial point $\mathbf{x}$ (wrapped laterally along $Y, Z$ via minimum-image periodic boundary conditions (PBC)), the power distance to seed $i$ is $d_{\text{power}}^2(\mathbf{x}, \mathbf{s}_i) = \|\Delta\mathbf{x}_{\text{PBC}}(\mathbf{x}, \mathbf{s}_i)\|_2^2 - w_i$, and the analytical dividing hyperplane against neighbor seed $j$ has outward unit normal $\hat{\mathbf{n}}_{ij}$ and plane offset

\begin{equation}
\label{eq:4.1}
h_{ij} = \frac{\|\mathbf{d}_{ij}\|_2^2 + w_i - w_j}{2\|\mathbf{d}_{ij}\|_2}, \qquad d_\perp(\mathbf{x}, \text{facet}_{ij}) = h_{ij} - \mathbf{u}\cdot\hat{\mathbf{n}}_{ij} = \frac{d_{\text{power}}^2(\mathbf{x}, \mathbf{s}_j) - d_{\text{power}}^2(\mathbf{x}, \mathbf{s}_i)}{2\|\mathbf{d}_{ij}\|_2}
\end{equation}
where $\mathbf{u} = \Delta\mathbf{x}_{\text{PBC}}(\mathbf{s}_i, \mathbf{x})$. Precomputing and sorting only the active neighbor planes of each grain in ascending order of $h_{ij}$ immediately yields an analytical grain-boundary transition buffer ($d_\perp \le \frac{1}{2}\delta_{\text{GB}}$, physical width $\delta_{\text{GB}} = 5.0\text{ \text{\AA}}$) without allocating a single voxel.

To achieve amortized $O(1)$ query time across typical RVE grain counts ($N_g \ll 64^3$), the analytical topology is paired with a \textbf{fixed-size $64^3$ coarse acceleration hint grid} (1 MB constant RAM total, invariant from $d_g = 10\text{ nm}$ to $500\text{ nm}$). By the triangle inequality, any coarse hint cell centered at $\mathbf{x}_{\text{cell}}$ with half-diagonal $R_{\text{cell}}$ whose nearest boundary distance satisfies

\begin{equation}
\label{eq:4.2}
\min_j d_\perp(\mathbf{x}_{\text{cell}}, \text{facet}_{ij}) > \frac{1}{2}\delta_{\text{GB}} + 1.05\,R_{\text{cell}}
\end{equation}
lies strictly inside the cached grain interior by the triangle inequality (for unchanged grain weights), enabling single-lookup $O(1)$ identification without checking any neighbor plane. Queries near boundaries resolve in $\le 3$ greedy adjacency hops across sorted neighbor hyperplanes. Similarly, instead of scanning a dense voxel lattice to allocate interfacial defect-storage patches, \textbf{hint-pruned virtual boundary sampling} skips all deep-interior hint cells, maps boundary-proximal facets onto collision-free 64-bit keys $\mathrm{Key}(g_1, g_2, c) = (\min(g_1, g_2) \ll 36) \mid (\max(g_1, g_2) \ll 20) \mid c$ indexed by monotonically assigned 32-bit active patch IDs (avoiding 16-bit integer overflow for coarse aggregates $\ge 90\text{ nm}$). Deterministic midpoint patches are also synthesized for ultra-thin facets so thin active Voronoi neighbor facets are retained during sampling.

\begin{figure}[!htbp]
\centering
\includegraphics[width=0.94\textwidth,height=0.74\textheight,keepaspectratio]{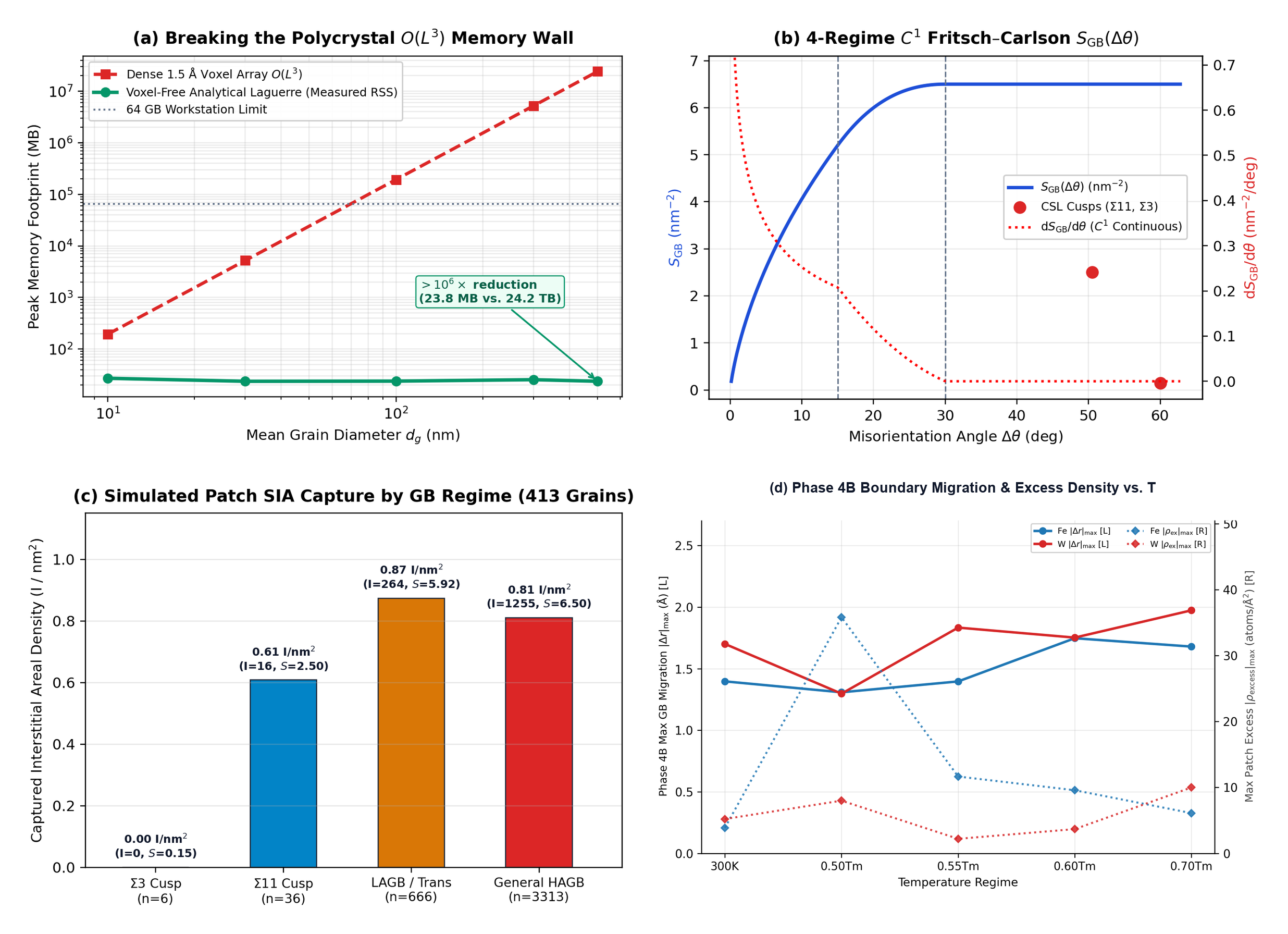}
\caption{Scaling benchmarks and internal verification of the dense-voxel-free analytical Laguerre--Voronoi polycrystal architecture and grain-boundary co-evolution. \textbf{(a)} Measured peak RSS ($\text{MB}$, fixed-seed runs, $N = 20$ ions per $d_g$, $300\text{ K}$) across mean grain diameters $d_g = 10\text{--}500\text{ nm}$ (23.7--27.1 MB constant, including the fixed $\sim 1\text{ MB}$ $64^3$ hint grid) vs. theoretical $1.5\text{ \text{\AA}}$ dense voxel scaling (24.2 TB at $500\text{ nm}$, yielding a $1.02 \times 10^6\times$ reduction). \textbf{(b)} Four-regime $C^1$-continuous Fritsch--Carlson thermodynamic scaling $S_{\text{GB}}(\Delta\theta)$ ($\text{nm}^{-2}$) and continuous derivative $\mathrm{d}S_{\text{GB}}/\mathrm{d}\theta$ ($\text{nm}^{-2}\text{ deg}^{-1}$) across $[0^\circ, 62.8^\circ]$, highlighting $\Sigma 3$ ($0.15\text{ nm}^{-2}$) and $\Sigma 11$ ($2.50\text{ nm}^{-2}$) coincidence-site-lattice (CSL) cusps. \textbf{(c)} Simulated areal interstitial capture ($\text{I nm}^{-2}$) across $413$ grains (50 keV Fe, $N = 60$ ions, 3,313 high-angle grain boundary HAGB / 666 low-angle \& transition LAGB-Trans / 36 $\Sigma 11$ / 6 $\Sigma 3$ patches), exhibiting zero capture at the sampled $\Sigma 3$ twin patches vs. stronger trapping across $\Sigma 11$ and general boundaries under the tested fluence. \textbf{(d)} Dynamic Laguerre boundary migration $|\Delta r|_{\max}$ ($\text{\text{\AA}}$) and peak patch excess $|\rho_{\text{excess}}|_{\max}$ ($\text{atoms \text{\AA}}^{-2}$) across $300\text{ K}\text{--}0.70\,T_m$ for single deterministic high-dose $500\text{ keV}$ Fe and W polycrystal runs.}
\label{fig:5}
\end{figure}

Fig.~\ref{fig:5}(a) demonstrates this $O(L^3) \to O(1)$ memory scaling at fixed grain count across mean grain diameters $d_g = 10, 30, 100, 300,$ and $500\text{ nm}$. Whereas a conventional $1.5\text{ \text{\AA}}$ dense voxel array grows from $193.5\text{ MB}$ at $10\text{ nm}$ past a $64\text{ GB}$ workstation ceiling ($193.5\text{ GB}$ at $100\text{ nm}$) to $24.19\text{ TB}$ at $500\text{ nm}$, the analytical Laguerre architecture maintains a \textbf{nearly constant measured peak RSS footprint of 23.7--27.1 MB}, achieving a \textbf{1,018,442\(\times\) ($>10^6\times$) memory compression} at $d_g = 500\text{ nm}$. Even on an intermediate $90\text{ nm}$ ($413$-grain) aggregate, this reduces peak RAM by 97.3\% (41.6--73.4 MB vs. 2.52--2.56 GB for the equivalent dense-voxel baseline), cuts initial geometry setup by 60\(\times\), accelerates dynamic Laguerre boundary rebaking to $\sim 0.24\text{ s}$ (vs. 20--50 s for a full dense-voxel rebuild of the same domain), and resolves all 4,134 analytical facets without missing facets.

\subsubsection{Mesoscopic Polycrystal RVE Scale Coupling: Homothetic Scaling, Independent Depth Tiling, and Energy-Dependent Box Capping}\label{sec:4.1.2}
Simulating $\Phi = 10^{14}\text{ ions cm}^{-2}$ across the full $500 \times 500\text{ nm}^2$ footprint of a coarse-grained polycrystal would demand $2.5 \times 10^7$ cascades, while high-energy ($200\text{--}500\text{ keV}$) ions simultaneously penetrate deeper than the primary periodic grain aggregate thickness $L_x$. Three complementary geometric coupling rules---governing grain-size scaling, depth-axis extension, and lateral irradiation footprint---reconcile statistical convergence with computational feasibility \cite{Ref-45,Ref-46}:

\begin{enumerate}
\item \textbf{Homothetic grain scaling with invariant interface width.} Grain centroids, radii, and Laguerre weights scale linearly/quadratically by $\lambda = d_g^{\text{target}} / \bar{d}_g^{(0)}$ ($w_i \leftarrow \lambda^2 w_i$), preserving dimensionless topology while holding the physical grain-boundary buffer $\delta_{\text{GB}} = 5.0\text{ \text{\AA}}$ fixed.
\item \textbf{Independent depth tiling along $+X$.} When cascade penetration exceeds the base RVE depth $L_x$, wrapping $+X$ periodically onto the \textit{same} grain-boundary defect ledger would artificially couple shallow peak-damage grain boundaries with deep-tail boundaries. Applying depth-layer-shuffled tiling along $+X$ preserves continuous analytical crystal orientation while isolating boundary-defect state ledgers across depth strata.
\item \textbf{Energy-dependent lateral RVE capping with a $\pm 10\%$ snap rule.} Because an individual ion's lateral cascade width scales sublinearly with incident energy $E_{\text{ion}}$, the active irradiation window is bounded by an energy-dependent RVE cap:
\end{enumerate}
\begin{equation}
\label{eq:4.3}
L_{\text{cap}}(E_{\text{ion}}) = 200.0\left[\max\!\left(0.02,\; \frac{E_{\text{ion}}}{50{,}000\text{ eV}}\right)\right]^{0.40}\text{ [\text{\AA}]}
\end{equation}
paired with a $\pm 10\%$ snap tolerance. Whenever the scaled periodic seed box $L_{\text{seed}}$ lies within $10\%$ of $L_{\text{cap}}$ (e.g., $263.9\text{ \text{\AA}}$ at $100\text{ keV}$ vs. $502.4\text{ \text{\AA}}$ at $500\text{ keV}$), the irradiation window snaps directly to $L_{\text{seed}}$ to avoid artificial boundary truncation. For ultra-coarse grains ($L_{\text{seed}} \gg L_{\text{cap}}$), the lateral window caps at $L_{\text{cap}}$ and rescales the total ion count $N_{\text{ions}} = \operatorname{round}(\Phi A_{\text{cap}})$ and inter-cascade interval $\Delta t_{\text{event}} = (\dot{\Phi} A_{\text{cap}})^{-1}$, compressing coarse-grain runtime by $2\text{--}3$ orders of magnitude while conserving physical dose rate.

\subsection{Cross-Boundary Ballistic Exclusion Gates, Phase 1B/2B De-Biasing, and $C^1$ Grain-Boundary Thermodynamics}\label{sec:4.2}
Representing grain boundaries analytically avoids voxel staircasing, but trajectories and thermal spikes traversing misoriented crystal frames still risk overlap singularities, double-counted interfacial defects, and overly uniform sink behavior. This subsection addresses cross-boundary ballistic/thermal-spike de-biasing (Sec.~\ref{sec:4.2.1}) and misorientation-resolved grain-boundary sink thermodynamics (Sec.~\ref{sec:4.2.2}).

\subsubsection{Local-Frame Triple Exclusion Gate and the Phase 1B / Phase 2B Ballistic De-Biasing Contract}\label{sec:4.2.1}
Transporting ballistic trajectories across analytical interfaces between misoriented grains introduces two distinct cross-boundary pathologies---kinematic overlap singularities during flight and defect double-counting across the ballistic/thermal-spike handoff---that corrupt damage statistics unless explicitly guarded:

\begin{enumerate}
\item \textbf{Unrelaxed lattice overlap singularities ($b \to 0$ artificial backscattering).} As a projectile approaches a grain boundary within grain $g$, its local $5 \times 5 \times 5$ crystal lattice generator extrapolates virtual atomic positions across the dividing hyperplane, where they can overlap unphysically with atoms belonging to neighbor grain $g'$ and trigger spurious $b \to 0$ head-on deflections. Enforcing a \textbf{three-stage local-frame exclusion filter} suppresses these cross-boundary overlap artifacts: (i) \textit{front-surface vacuum rejection} ($x < 0$); (ii) \textit{analytical domain-ownership gating} via Eq.~(\ref{eq:4.1}), immediately purging any candidate crystal partner whose global coordinate maps to grain($\mathbf{x}_{\text{atom}}$) $\neq g$; and (iii) a \textit{grain-boundary hard-core cutoff} requiring $\|\mathbf{x}_{\text{atom}} - \mathbf{x}_{\text{proj}}\|_2 \ge r_{\min}^{\text{GB}} = 0.65\,d_{\text{NN}}$ inside the boundary transition zone (coasting by $0.5\,r_{\min}^{\text{GB}}$ if blocked) \cite{Ref-47}.
\item \textbf{Interfacial defect double-counting (Paradigm II).} Disordered grain boundaries reduce local atomic displacement thresholds via a Read--Shockley misorientation modulation \cite{Ref-48}:
\end{enumerate}
\begin{equation}
\label{eq:4.4}
E_d^{\text{GB}}(\hat{\mathbf{u}}_{\text{loc}}, \Delta\theta) = E_d(\hat{\mathbf{u}}_{\text{loc}})\left[1 - 0.50\sin\!\left(\frac{\pi}{2}\min\!\left(1,\, \frac{\Delta\theta}{15^\circ}\right)\right)\right]
\end{equation}
accompanied by boundary static disorder $u_{\text{GB}}(\Delta\theta) \le 0.15\,a_0$. If ballistic (Phase 1B) recoils generated under reduced $E_d^{\text{GB}}$ were written directly into the persistent defect registry while thermal-spike (Phase 2B) quenching simultaneously evaluated boundary defect production, damage near grain boundaries would be severely double-counted. Under the \textbf{Phase 1B / Phase 2B de-biasing contract}, Phase 1B uses $E_d^{\text{GB}}$ \textit{exclusively} for scattering kinematics, recoil branching, and energy deposition; all persistent defect yields and interfacial partitioning are adjudicated \textit{solely} in Phase 2B. During Phase 2B, thermal-spike energy diffusion queries boundary membership on the fly over a 27-neighbor graph with dynamically normalized edge weights ($\alpha_\parallel = 1.50$ tangential boundary wetting, $\alpha_\perp = 0.45$ cross-boundary Kapitza thermal resistance, and $0.75\,E_m$ interfacial pre-melting enthalpy) while conserving total cascade nuclear energy ($\sum_{k=1}^{27}\tilde{w}_k = 1$ within floating-point precision). Cross-verified against single-crystal benchmarks in Table~\ref{tab:3} and Fig.~\ref{fig:5}(d) (500 keV Fe/W across $300\text{ K}\text{--}0.70\,T_m$), this de-biased coupling captures grain-boundary SIA sink shares of $52.8\%\text{--}99\%$ and net bulk vacancy enrichment ($\sim 2.2\times$ poly/single bulk vacancy ratio at $300\text{ K}$ in low-energy Fe/W [Table~\ref{tab:3}]) without spurious interfacial defect inflation \cite{Ref-45,Ref-47}.

\subsubsection{Four-Regime $C^1$-Continuous Fritsch--Carlson Scaling $S_{\text{GB}}(\Delta\theta)$, CSL Hashing, and Polarized Partitioning}\label{sec:4.2.2}
Treating all grain boundaries as uniform idealized sinks ignores the orders-of-magnitude variation in sink efficiency observed experimentally between coherent $\Sigma 3$ twins, low-angle dislocation arrays, and general high-angle boundaries \cite{Ref-45,Ref-49}. To capture grain-boundary character differentiation without introducing non-differentiable kinks across general misorientations during boundary migration, $S_{\text{GB}}(\Delta\theta) = \gamma / E_{\text{FP}}^{\text{gb}}$ is evaluated in lookup priority order across a discrete CSL cusp branch followed by three $C^1$-continuous disorientation (minimum misorientation) angle regimes spanning the cubic Mackenzie bound ($\Delta\theta \le 62.8^\circ$):

\begin{enumerate}
\item \textbf{Deterministic CSL energy cusps ($\Sigma 3 / \Sigma 11$).} Facets falling within $\pm 2.0^\circ$ of ideal CSL disorientation cusps ($\Sigma 3$ at $60.0^\circ$ about $\langle 111\rangle$, $S_{\Sigma 3} = 0.15\text{ nm}^{-2}$; $\Sigma 11$ at $50.48^\circ$ about $\langle 110\rangle$, $S_{\Sigma 11} = 2.50\text{ nm}^{-2}$) are selected probabilistically ($P_{\text{CSL}} = 0.10$) via a deterministic hash on the sorted grain-pair facet key, ensuring deterministic CSL assignment across restarts and hyperplane rebakes.
\item \textbf{Low-angle grain boundaries ($0^\circ < \Delta\theta \le 15^\circ$).} Read--Shockley logarithmic dislocation-array energy coupled with core formation-energy softening ($\rho_E = 1.60$, $\eta_{15} = 0.80$, $S_{\text{HAGB}} = 6.50\text{ nm}^{-2}$, $S_{15} = 5.20\text{ nm}^{-2}$) \cite{Ref-48}:
\end{enumerate}
\begin{equation}
\label{eq:4.5}
S_{\text{RS}}(\Delta\theta) = S_{15}\,\frac{u(1 - \ln u)}{\rho_E - (\rho_E - 1)u}, \qquad u = \frac{\Delta\theta}{15^\circ}, \qquad \left.\frac{\mathrm{d}S_{\text{RS}}}{\mathrm{d}(\Delta\theta)}\right|_{15^{\circ -}} = \frac{S_{15}(\rho_E - 1)}{15^\circ} = 0.208\text{ nm}^{-2}\text{/deg}
\end{equation}
\begin{enumerate}\setcounter{enumi}{2}
\item \textbf{Monotonic $C^1$ Fritsch--Carlson cubic Hermite transition ($15^\circ < \Delta\theta < 30^\circ$).} Over normalized $t = (\Delta\theta - 15^\circ)/15^\circ \in (0, 1)$, a cubic Hermite spline with Fritsch--Carlson monotonicity clamping $m_{15} = \min\!\bigl(S_{15}(\rho_E - 1),\, 3(S_{\text{HAGB}} - S_{15})\bigr) = 3.12\text{ nm}^{-2}$ \cite{Ref-50} matches both left and right first derivatives ($\mathrm{d}S/\mathrm{d}\theta = 0.208$ at $15^\circ$ and $0$ at $30^\circ$) with strict monotonicity and zero overshoot.
\item \textbf{General HAGB plateau ($\Delta\theta \ge 30^\circ$, non-CSL).} Disordered high-angle boundaries saturate at $S_{\text{HAGB}} = 6.50\text{ nm}^{-2} = 0.0650\text{ \text{\AA}}^{-2}$.
\end{enumerate}
Fig.~\ref{fig:5}(b) verifies $C^1$ continuity of the non-CSL Read--Shockley/Hermite baseline $S_{\text{GB}}(\Delta\theta)$ (with continuous first derivative $\mathrm{d}S_{\text{GB}}/\mathrm{d}\theta$ across the $15^\circ$ and $30^\circ$ junctions, while discrete CSL cusps are assigned separately). Fig.~\ref{fig:5}(c) demonstrates the resulting emergent trap differentiation across a $413$-grain random-Euler Fe aggregate (50 keV Fe, 60 ions): coherent $\Sigma 3$ twin patches capture 0.00 I/nm\(^2\) (0 SIAs), $\Sigma 11$ cusps capture 0.61 I/nm\(^2\), and LAGB/Transition and general HAGB patches capture 0.87 and 0.81 I/nm\(^2\), respectively.

When a molten subcascade core at analytical distance $d_{\text{offset}}$ intersects a boundary ($d_{\text{offset}} < R_s = \sigma_v + \Delta R_{\text{glide}}$), its effective geometric interaction cross-section $L_{\text{eff}}^2 = 2.10\,\sigma_v^2[1 - (d_{\text{offset}}/R_s)^2]$ couples with $S_{\text{GB}}$ and sink efficiency $\eta_{\text{sink}}$ to generate an unbiased stochastically rounded increment $N_{\text{GB}}^{\text{extra}}$. Following MD findings that grain boundaries strongly attract interstitials while repelling vacancy cores \cite{Ref-45,Ref-47}, a \textbf{dual-step polarized partition} routes all vacancies ($N_V^{\text{bulk}} = N_{\text{bulk\_base}} + N_{\text{GB}}^{\text{extra}}$) into the bulk core while channeling both $N_{\text{GB}}^{\text{extra}}$ and a distance-weighted bulk fraction $N_I^{\text{from\_bulk}}$ into the boundary patch ($N_I^{\text{to\_GB}} = N_{\text{GB}}^{\text{extra}} + N_I^{\text{from\_bulk}}$), exempting boundary-absorbed SIAs from bulk SRV recombination while enforcing single-cascade integer parity: $N_V^{\text{bulk}} \equiv N_I^{\text{bulk}} + N_I^{\text{to\_GB}}$.

\subsection{Grain-Boundary Sink Competition, Analytical Ray--Plane Interception, and Volume-Conserving Migration}\label{sec:4.3}
Beyond single-cascade interfacial partitioning (Sec.~\ref{sec:4.2}), sustained irradiation couples diffusing bulk point defects and glissile dislocation loops to migrating grain boundaries. The subsection below formulates the long-timescale sink competition, analytical ray--plane loop interception, and volume-conserving Laguerre migration closures.

\subsubsection{Species-Signed Sink Efficiency, Analytical Ray--Plane Interception, and Hybrid-Triggered Laguerre Migration}\label{sec:4.3.1}
Under cumulative irradiation, three coupled long-timescale processes---progressing from point-defect sink capture through 1D loop interception to volume-conserving boundary migration---are closed under \textbf{Paradigms III and IV}:

\begin{enumerate}
\item \textbf{Species-signed sink efficiency and spatially resolved denuded zones (DZ).} A grain boundary saturated with absorbed interstitials ($\rho_{\text{excess}} > 0$) slows additional SIA trapping via $\eta_{\text{sink},I} = \max(0, 1 - (\rho_{\text{excess}}/\rho_{\text{sat}})^2)$, yet \textit{remains receptive} to incoming vacancies ($\eta_{\text{sink},V} = 1.0$) because vacancy--interstitial annihilation restores boundary structure. Combining Brailsford--Bullough distributed SIA sink strength $k_{\text{GB},I}^2 = Z_{\text{GB},I} C_{\text{GB}}\bar{\eta}_{\text{sink},I}/\bar{d}_g^2$ \cite{Ref-51} with spatially resolved 1D reaction--diffusion Green's-function vacancy capture $P_{\text{GB},V}(d_\perp) = \eta_{\text{sink},V}\exp(-d_\perp/\lambda_{\text{bulk},V})\operatorname{erfc}(d_\perp / 2 L_{D,V})$ along the analytical distance $d_\perp$ forms vacancy DZs alongside active boundary self-healing ($V_{\text{abs}} + I_{\text{abs}} \to 0$) \cite{Ref-49}.
\item \textbf{Analytical ray--plane 1D loop interception and Bai loop emission.} Stepping 1D glissile dislocation loops through grain interiors via discrete 3D-DDA voxel marching frequently tunnels across thin boundary buffers unless step sizes are uneconomically tiny. Instead, solving the exact ray--plane intersection $\mathbf{r}(t) = \mathbf{r}_0 + t\,\hat{\mathbf{b}}$ against the $\sim 14$ outward Laguerre neighbor planes of the enclosing grain,
\end{enumerate}
\begin{equation}
\label{eq:4.6}
t_{\text{hit}}^{(j)} = \frac{\bigl(h_{ij} - \frac{1}{2}\delta_{\text{GB}}\bigr) - \mathbf{u}_0\cdot\hat{\mathbf{n}}_{ij}}{\hat{\mathbf{b}}\cdot\hat{\mathbf{n}}_{ij}}, \qquad \hat{\mathbf{b}}\cdot\hat{\mathbf{n}}_{ij} > 10^{-9}
\end{equation}
identifies the exact boundary hit distance in $\sim 14$ dot products. To prevent spurious surface loss, Eq.~(\ref{eq:4.6}) is raced \textbf{prior to free-surface escape} ($u = 0$), ensuring interior grain boundaries shield deep grains from spurious surface loss; saturated boundaries pin impinging loops as sessile pile-ups, while unsaturated facets absorb them. Within each facet, 2D defect homogenization ($D_{\text{GB}} \gg D_{\text{bulk}}$) redistributes excess density via the Largest Remainder Method, and oversaturated patches ($\rho_{\text{excess}} > 0.05\text{ atoms/\text{\AA}}^2$) thermally re-emit crystal-aligned glissile SIA loops ($S \in [4, 7]$) into adjacent grains via the Bai mechanism ($\Gamma_{\text{emit}} = \nu_0\exp(-E_{\text{emit}}/k_B T)$, $E_{\text{emit}} = 0.35\text{ eV}$) \cite{Ref-45}.

\begin{enumerate}\setcounter{enumi}{2}
\item \textbf{Volume-conserving Laguerre migration, grain dissolution, and hybrid displacement-triggered rebaking.} To drive irradiation-induced grain coarsening \cite{Ref-52} without violating continuum volume conservation, incremental atomic fluxes across all facets of grain $i$ sum antisymmetrically ($\Delta V_i = \Omega_a \sum_{j \in \mathcal{N}(i)} \Delta N_{j \to i} \implies \sum_i \Delta V_i \equiv 0$) and update the Laguerre weight via a singularity-regularized increment:
\end{enumerate}
\begin{equation}
\label{eq:4.7}
\Delta(r_i^2) = M_{\text{GB}}\frac{\Delta V_i}{2\pi\max(r_i, a_0)}
\end{equation}
Whenever a shrinking grain drops below $(r_i^2)_{\text{new}} \le (2.0\,a_0)^2$, a \textbf{grain dissolution gate} deactivates its seed ($w_i \leftarrow 0$) and transfers all residual boundary defects conservatively to adjacent active patches so neighboring half-spaces expand continuously over the vanished grain without negative-weight singularities or atom leakage. Triggering hyperplane rebaking solely on a fixed ion interval (e.g., every 50 ions) introduces geometric phase lag during rapid coarsening or grain disappearance. \textbf{Hybrid displacement-triggered rebaking} monitors cumulative boundary shift and refreshes analytical planes and the $1\text{ MB}$ hint grid immediately (in $< 50\text{ ms}$) whenever $\max_i |\Delta r_i| \ge 0.25\,a_0$, a grain dissolves, or the safety step interval is reached. Across 50 keV Fe at 600 K (120 ions), hybrid rebaking tracks 1.259 \AA{} maximum radial migration at $< 1.6\%$ runtime overhead over frozen boundaries (66.50 s vs. 65.46 s), and across $6\text{--}13.5\text{ keV}$ low-energy and $500\text{ keV}$ Fe/W polycrystal campaigns (Fig.~\ref{fig:5}(d)) captures 4--12 grain dissolution events and 0.80--1.98 \AA{} migration while maintaining audited integer mass and grain-volume conservation (Table~\ref{tab:3}).

Together, Layer 3 equips the simulator with dense-voxel-free polycrystalline geometry, de-biased interfacial partitioning, and volume-conserving boundary migration at near-constant RAM. Section 5 next advances to Layer 4, governing cumulative high-dose cascade overlap, full-temperature defect kinetics, and crystal-specific dislocation networks.

\section{High-Dose Accumulation and Orthogonalized Multiscale Kinetics: Zero Double-Counting, Full-Temperature Evolution, and Crystal-Specific Dislocation Networks}\label{sec:5}
\begin{quote}\small
\textbf{Design Paradigms Anchored in This Section}: \textbf{Paradigm I} (\textit{Orthogonal Decoupling of Geometry, Bonding, and Transport}), \textbf{Paradigm II} (\textit{Zero-Double-Counting Responsibility Contracts}), \textbf{Paradigm IV} (\textit{Bidirectional Eulerian--Lagrangian Conservation Closure}), and \textbf{Paradigm V} (\textit{Physics-Anchored Intrinsic Scaling and Closed-Loop Verification}).
\end{quote}
While Secs.~\ref{sec:3} and 4 established single-cascade primary damage and polycrystalline grain-boundary coupling, practical ion-beam and reactor irradiations accumulate hundreds to millions of overlapping cascades over macroscopically long inter-cascade intervals. Entering Layer 4 of the architecture (Fig.~\ref{fig:1}), this section formulates athermal cascade-overlap and boundary closures (Sec.~\ref{sec:5.1}), an ungated full-temperature reaction--diffusion and 1D loop-glide pipeline (Sec.~\ref{sec:5.2}), and crystal-system-specific dislocation network reactions across BCC, FCC, and HCP metals (Sec.~\ref{sec:5.3}).

\subsection{Cross-Event Overlap Suppression, Symmetric Two-Way SRV, and Open-Surface / Implanted-Ion Ledger Isolation}\label{sec:5.1}
Under cumulative high-fluence irradiation, newly arriving cascades interact directly with pre-existing dislocation loops, point defects, and domain boundaries before thermal relaxation resumes. We first describe the athermal cascade-overlap and two-way recombination closures (Sec.~\ref{sec:5.1.1}), followed by the lateral periodic and open-surface ledger contracts that prevent domain-boundary artifacts (Sec.~\ref{sec:5.1.2}).

\subsubsection{MD-Calibrated Cross-Event Overlap Suppression, Two-Sphere Molten Dissolution, and Symmetric Two-Way SRV}\label{sec:5.1.1}
Because the lifetime of an individual collision cascade ($\tau_{\text{cascade}} \sim 10^{-13}\text{--}10^{-11}\text{ s}$) is separated by $8\text{--}14$ orders of magnitude from the inter-cascade arrival interval ($\Delta t_{\text{event}} = (\dot{\Phi} A)^{-1} \sim 10^{-3}\text{--}10^{2}\text{ s}$), high-dose irradiation up to $10^{-4}\text{--}1.0\text{ dpa}$ proceeds as a strict sequential cycle: a newly arriving cascade quenches into an \textit{aged} microstructure, interacts athermally with pre-existing clusters, and then relaxes thermally before the next ion arrives \cite{Ref-53,Ref-54}. To model dose saturation without ad hoc dose-scaling factors, the reference architecture couples four cross-event mechanisms acting radially outward from the molten core to the surrounding crystal:

\begin{enumerate}
\item \textbf{Byggm\"astar sigmoidal overlap suppression (dose-parameter-free).} When a fresh subcascade molten core of radius $r_c = \sigma_v$ overlaps a pre-existing dislocation loop of effective radius $r_d = \sqrt{S\Omega_a / (\pi|\mathbf{b}|)}$ at center separation $r$, existing sinks drain energy and defects during recrystallization quench. Following the analytical MD-derived formulation of Byggm\"astar et al. \cite{Ref-53}, primary Frenkel-pair survival is suppressed to $N_d = \lfloor \eta\,N_{\text{arc}}(E_{\text{sub}}) + 0.5\rfloor$ with $\eta = N(r)/N_p \in [0, 1]$ and unperturbed primary yield $N_p = N_{\text{arc}}(E_{\text{sub}})$:
\end{enumerate}
\begin{equation}
\label{eq:5.1}
\begin{gathered}N(r) = \begin{cases} N_0(S), & r < r_d, \\ N_p - [N_p - N_0(S)]\exp\!\left(-\dfrac{(r - r_d)^2}{(a\,r_c)^2}\right), & r \ge r_d, \end{cases} \\ N_0(S) = N_p\max\!\left(0,\, 1 - \frac{r_d}{r_c}\right), \quad a = 0.75\end{gathered}
\end{equation}
Concentric overlap with any large loop ($r_d \ge r_c$) suppresses new defect creation ($N_0 \to 0$) using the MD-fitted width $a = 0.75$ without dose-dependent tuning parameters \cite{Ref-53,Ref-55}.

\begin{enumerate}\setcounter{enumi}{1}
\item \textbf{Deterministic two-sphere molten-spike dissolution.} Pre-existing clusters intersecting the liquid thermal-spike core ($|d - r_c| < r_d$) lose a deterministic defect fraction $\Delta S$ proportional to the exact geometric intersection volume $V_{\text{intersect}}(r_c, r_d, d)$ of the two spheres, updating cluster centroid and triggering athermal $\frac{1}{2}\langle 111\rangle \leftrightarrow \langle 100\rangle$ or Laves-phase C15 interstitial cluster morphological rearrangements along the molten boundary \cite{Ref-53,Ref-54}.
\item \textbf{Ballistic crowdion cylinder trapping.} Outside the molten core ($d > r_c$), freshly ejected interstitials and 1D crowdions are intercepted by pre-existing clusters within spherical capture envelope $r_d + 1.5\,a_0$ or projected glide cross-section $2 r_d \sin\theta_{\text{glide}}$.
\item \textbf{Symmetric two-way spontaneous recombination within the SRV.} Executing spontaneous recombination in \textit{both} directions---simultaneously annihilating $I_{\text{new}} + V_{\text{old}} \to 0$ and $V_{\text{new}} + I_{\text{old}} \to 0$ inside $r \le r_{\text{srv}}$---maintains host mass balance and yields exponential damage saturation in the low-temperature limit where thermal mobility is suppressed. Integrating $\mathrm{d}c_F / \mathrm{d}\phi = \sigma_d (1 - 2 v_{\text{rec}} c_F)$ (with Frenkel-pair concentration $c_F$, displacement cross-section $\sigma_d$, effective recombination volume $v_{\text{rec}}$, and resistivity per Frenkel pair $\rho_{\text{FP}}$) recovers the Schilling--Nakagawa electrical resistivity saturation law \cite{Ref-39,Ref-40}:
\end{enumerate}
\begin{equation}
\label{eq:5.2}
\Delta\rho(\phi) = \Delta\rho_{\text{sat}}\!\left(1 - e^{-2 v_{\text{rec}}\sigma_d \phi}\right), \qquad \Delta\rho_{\text{sat}} = \frac{\rho_{\text{FP}}}{2 v_{\text{rec}}}
\end{equation}
Fig.~\ref{fig:6}(d) (grouped with the Sec.~\ref{sec:5.1.2} boundary ablations and Sec.~\ref{sec:5.2.1} kinetic-mode scan in Fig.~\ref{fig:6}) tests this saturation behavior across five transition and HCP metals ($\text{Cu, Fe, Ni, Ti, W}$) at $500\text{ keV}$ up to $1.0 \times 10^{14}\text{ ions cm}^{-2}$. Normalized resistivity curves follow the Schilling--Nakagawa exponential envelope ($R^2 = 0.936\text{--}0.993$), yielding effective finite-temperature recombination volumes $V_{\text{rec}} = 13.6\text{--}42.4\text{ atomic volumes}$---smaller than cryogenic $4.6\text{ K}$ spontaneous volumes because of thermal mobility and clustering at $300\text{ K}$ and $0.50\,T_m$. Specifically, fitted values are Cu 300 K: $23.0$ ($R^2=0.993$), Fe 300 K: $40.2$ ($R^2=0.979$), Ni 300 K: $22.9$ ($R^2=0.981$), Ti 300 K: $36.5$ ($R^2=0.991$), and W $0.50\,T_m$: $13.6$ ($R^2=0.936$).

\subsubsection{Lateral Periodic Boundary Dispatch and Open-Surface vs. Implanted-Ion Ledger Isolation}\label{sec:5.1.2}
\begin{figure}[!htbp]
\centering
\includegraphics[width=0.94\textwidth,height=0.74\textheight,keepaspectratio]{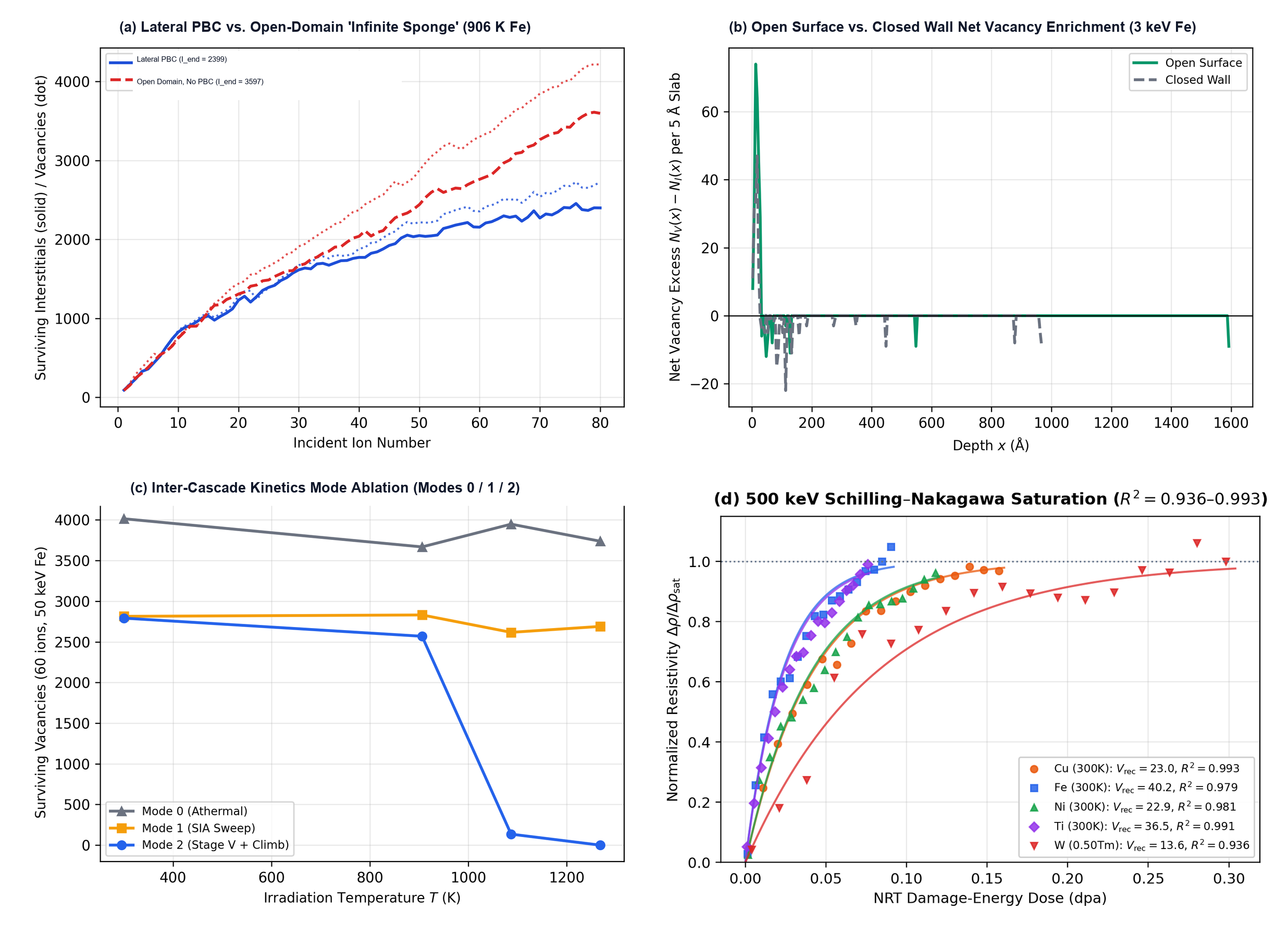}
\caption{Verification of high-dose boundary conditions, orthogonalized kinetics modes, and low-temperature saturation. \textbf{(a)} Suppression of open-domain lateral-leakage depletion via lateral $(Y, Z)$ periodic boundary conditions (surviving SIAs vs. ion index, $N = 80$ ions, $50\text{ keV}$ Fe, $906\text{ K}$, deterministic run). \textbf{(b)} Near-surface net vacancy enrichment $N_V(x) - N_I(x)$ per $5\text{ \text{\AA}}$ slab under open-surface sputter-vacancy and sink coupling vs. a closed reflective wall ($N = 150$ ions, $3\text{ keV}$ Fe, $300\text{ K}$). \textbf{(c)} Inter-cascade kinetics ablation across $300\text{--}1268\text{ K}$ ($N = 60$ ions per temperature, $50\text{ keV}$ Fe), separating athermal Mode 0, fast SIA-only Mode 1, and full coupled Stage V + equilibrium climb Mode 2. \textbf{(d)} Normalized resistivity increment $\Delta\rho/\Delta\rho_{\text{sat}}$ vs. dose across $\text{Cu, Fe, Ni, Ti, W}$ at $500\text{ keV}$ (deterministic trajectories fitted to Eq. (5.2), $R^2 = 0.936\text{--}0.993$).}
\label{fig:6}
\end{figure}

Two orthogonal boundary-condition and species-accounting traps---lateral domain leakage and open-surface/projectile mixing---frequently distort finite-flux high-fluence BCA simulations:

\begin{enumerate}
\item \textbf{Lateral-leakage depletion in open boxes.} When defects diffuse in an unbounded box under finite-area beam irradiation without lateral PBC, mobile defects leak across the beam footprint perimeter into surrounding pristine infinite crystal---creating an artificial lateral-leakage sink ("infinite sponge" effect) that distorts defect survival and prevents steady-state saturation. Activating lateral PBC in the surface plane $(Y, Z)$ while keeping the depth axis $+X$ strictly open enforces $\nabla_{\perp}\cdot\mathbf{J}_{\text{lat}} = 0$ without truncating longitudinal depth straggling, while leaving post-simulation volumetric dose binning (1D planar slabs, concentric hemispheres, or 2D cylindrical rings) decoupled from runtime transport. Fig.~\ref{fig:6}(a) contrasts both boundary treatments for $906\text{ K}$ Fe (80 ions, $50\text{ keV}$): lateral PBC stabilizes surviving interstitials at 2,399, whereas disabling PBC under matched $\Delta t$ causes open-domain runaway divergence (3,597, $+49.9\%$) as lateral defect dilution artificially suppresses mutual recombination.
\item \textbf{Open-surface exchange and strict isolation of implanted projectiles (Paradigm IV).} Real targets terminate at an open front surface ($u = 0$ or $u = h(v,w)$), where sputtering recoils inject surface-linked vacancies, shallow acoustic shells break out to vacuum, and image forces pull near-surface interstitials out of the crystal \cite{Ref-05,Ref-17,Ref-51}. Each incident ion is tracked in an \textbf{isolated implanted-species ledger} satisfying $N_{\text{ions}} \equiv N_{\text{implanted}} + N_{\text{backscattered}}$ and strictly segregated from the host $V/I$ reaction pool unless explicitly coupled to solute/gas reactions (Sec.~\ref{sec:6.3}). Fig.~\ref{fig:6}(b) demonstrates the open-surface physics in 3 keV Fe: compared against a closed reflective wall, activating sputter vacancies and open-surface sink escape produces a pronounced near-surface vacancy-rich peak ($N_V - N_I > +70$ per $5\text{ \text{\AA}}$ slab) tracked by audited surface host accounting.
\end{enumerate}
\subsection{Ungated Debye--Arrhenius Orthogonalized Kinetics Pipeline and High-Temperature Closures}\label{sec:5.2}
Between consecutive cascade impacts (Sec.~\ref{sec:5.1}), thermally activated point-defect diffusion and 1D loop glide evolve the microstructure across wide temperature ranges without artificial regime switches. Below, we first present the orthogonalized low-to-intermediate-temperature mean-field and loop-sweeping pipeline (Sec.~\ref{sec:5.2.1}), and then introduce the high-temperature Stage V emission, water-filling absorption, and equilibrium self-diffusion climb closures (Sec.~\ref{sec:5.2.2}).

\subsubsection{Orthogonalized Two-Level Hybrid Pipeline: Mobility-Enhanced Mean-Field and Exclusive 1D Loop Sweeping}\label{sec:5.2.1}
Hybrid multiscale solvers that combine analytical 3D reaction--diffusion rate theory with discrete 1D glissile dislocation-loop motion suffer from two recurring failure modes: (i) \textit{hardcoded temperature gates} (e.g., turning mobility on artificially above $77\text{ K}$ or $450\text{ K}$) paired with \textit{fixed control-volume dilution} (diluting shallow cascades across an arbitrary $1000\text{ \text{\AA}}$ depth), and (ii) \textit{double-counting} between the continuum sink solver and the discrete 1D sweeper \cite{Ref-37,Ref-51,Ref-56}.

A parameter-consistent remedy mitigates both flaws with a shared kinetic foundation followed by an \textbf{ungated, orthogonalized two-step execution pipeline} (Paradigms II and V):

\begin{enumerate}
\item \textbf{Element-specific Debye--Arrhenius kinetics and dynamic 98th-percentile control volume.} All 3D/1D jump rates evolve continuously across temperature via each element's Debye attempt frequency $\nu_0 = k_B \Theta_D / h$, lattice coordination $z$, and nearest-neighbor jump distance $d_{\text{NN}}$ ($\Gamma_\alpha^{\text{3D}} = z\nu_0 \exp(-E_m^\alpha/k_B T)$, $D_\alpha^{\text{3D}} = \frac{1}{6}\Gamma_\alpha^{\text{3D}} d_{\text{NN}}^2$, $D_I^{\text{1D}} = \nu_0 d_{\text{NN}}^2\exp(-E_{m,\text{1D}}^I/k_B T)$). To eliminate arbitrary depth-dilution bias without letting single deep-channeled outliers inflate the control volume, the shared kinetic control volume $V_{\text{kin}} = A_{\text{control}} D_{\text{kin}}$ updates dynamically every step from the 98th-percentile active vacancy envelope: $D_{\text{kin}} = \max(20\text{ \text{\AA}},\, 10\,a_0,\, D_{98,V} + 2\,a_0)$.
\item \textbf{Step 1 --- Mobility-enhanced mean-field capture with bounded 1D/3D diffusivity ratio and immediate registry eradication.} Following Barashev, Golubov, and Trinkaus \cite{Ref-56}, the effective loop capture radius scales through a dimensionless 1D-to-3D diffusivity ratio $Pe_j$ (an effective mobility ratio analogous to a P\'eclet parameter), bounded to prevent low-temperature floating-point overflow when $D_I^{\text{3D}} \to 0$, as
\end{enumerate}
\begin{equation}
\label{eq:5.3}
\begin{gathered}Pe_j = \begin{cases} \min\!\left(10^6,\; \dfrac{D_I^{\text{1D}} S_j^{-0.65}}{D_I^{\text{3D}}}\right), & D_I^{\text{3D}} > 10^{-30}\;\land\;\sqrt{2 D_{\text{eff},j}^{\text{1D}}\Delta t} \ge 0.25\,a_0, \\ 0, & \text{otherwise}, \end{cases} \\ r_{d,\text{eff},j} = \min\!\left(r_{\text{box}},\, r_{d,j}\sqrt{1 + \alpha_{\text{bias}} Pe_j}\right)\end{gathered}
\end{equation}
After draining shallow unobstructed free SIAs to the open surface via the 1D planar Green's function $P_{\text{surf}}(x) = \exp(-x/\lambda_s)\operatorname{erfc}(x / 2 L_{\text{diff}})$ (with sink screening length $\lambda_s$ and diffusion length $L_{\text{diff}}$), mutual recombination (weighted by the sink-strength ratio $k_{IV}^2 / k_{\text{eff},I}^2$) pairs drained SIAs with nearest vacancies and \textbf{immediately erases both defects from the persistent spatial registry} so Step 2 cannot touch them. Remaining sink-captured SIAs are distributed across glissile loops using the integer-exact \textbf{Hamilton--Hare Largest Remainder Method}, avoiding fractional round-off coarsening stagnation.

\begin{enumerate}\setcounter{enumi}{2}
\item \textbf{Step 2 --- Exclusive 1D loop glide under dimensionally consistent geometric obstacle spacing.} Each glissile loop executes 1D Brownian glide bounded by the grain chord and the planar obstacle mean free path \cite{Ref-37},
\end{enumerate}
\begin{equation}
\label{eq:5.4}
\lambda_{\text{mfp}} = \left(\rho_{\text{disl}} + \sum_k \frac{2 r_{d,k}}{V_{\text{kin}}}\right)^{-1/2}, \qquad \ell_{\text{1D},j} = \min\!\left(\lambda_{\text{mfp}},\, \frac{2}{3}d_g^{(i)},\, \sqrt{2 D_{\text{eff},j}\Delta t}\right)
\end{equation}
(where $\rho_{\text{disl}}$ is the background network dislocation density and $d_g^{(i)}$ is the enclosing grain diameter), including elastic image-force polarization toward $u = 0$ within $\max(3\,a_0, 2 r_d)$ and strict grain-boundary ray interception ahead of free-surface escape (Sec.~\ref{sec:4.3}). As each loop sweeps cylinder $V_{\text{cyl}} = \pi(r_d + a_0)^2\ell_{\text{1D}}$, it queries \textbf{exclusively opposite-type unclustered monomers} (SIA loops sweep isolated vacancies only; vacancy loops sweep isolated SIAs only). Because free SIAs have already been depleted by $r_{d,\text{eff}}$ in Step 1, same-species double counting between Steps 1 and 2 is prevented by construction.

\begin{figure}[!htbp]
\centering
\includegraphics[width=0.94\textwidth,height=0.74\textheight,keepaspectratio]{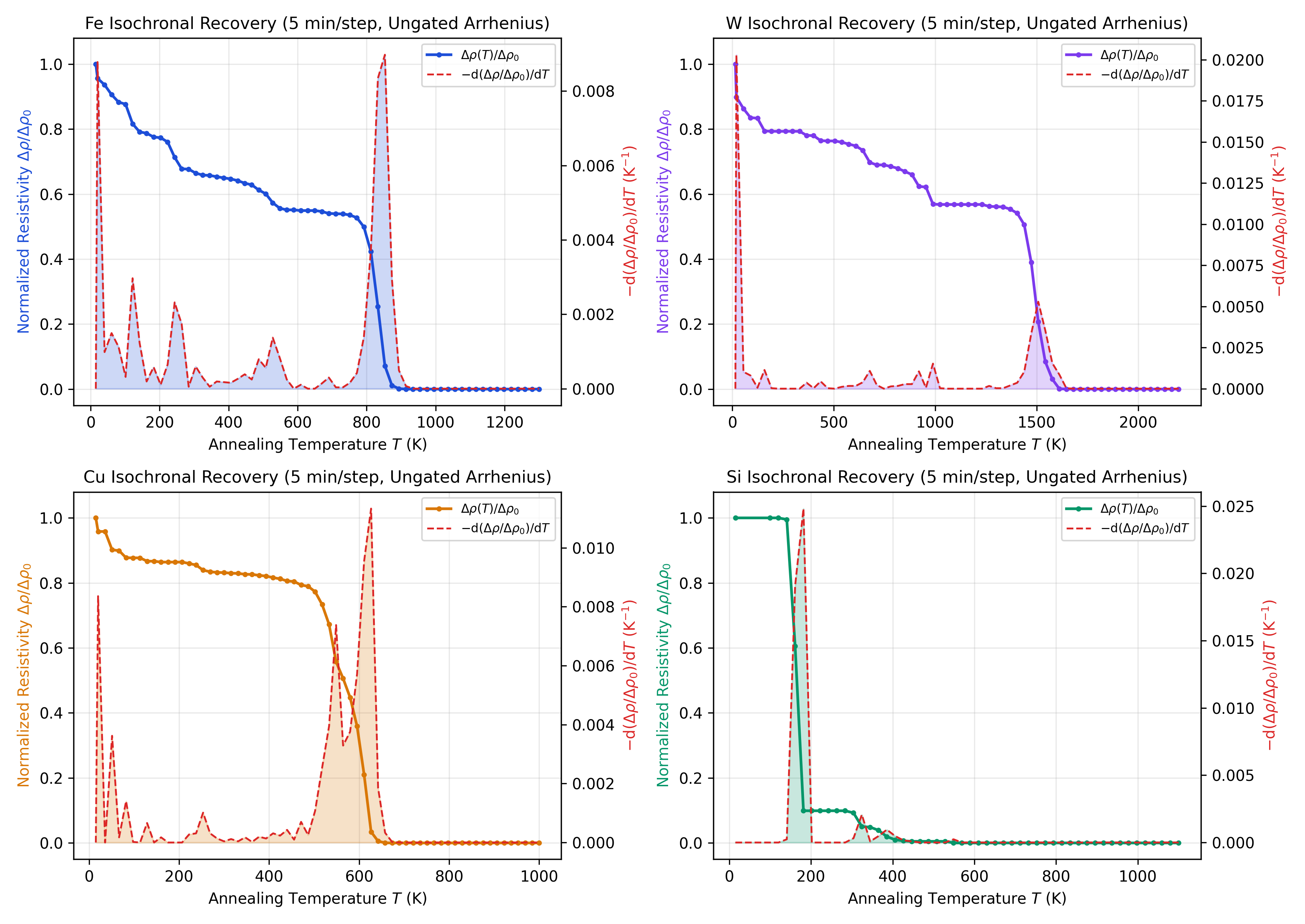}
\caption{Full-temperature ungated continuous Debye--Arrhenius isochronal annealing spectra ($5\text{ min/step}$ holds, initialized from $N = 40$ ions at $15\text{ K}$, fixed-seed deterministic trajectories) across $\text{Fe}$, $\text{W}$, $\text{Cu}$, and $\text{Si}$, showing emergent multi-stage resistivity recovery (normalized residual resistivity $\Delta\rho/\Delta\rho_0$, top axes) and differential recovery peaks ($-\mathrm{d}(\Delta\rho/\Delta\rho_0)/\mathrm{d}T$, bottom traces) emerging without hardcoded temperature gates.}
\label{fig:7}
\end{figure}

Fig.~\ref{fig:6}(c) illustrates kinetic mode separation in 50 keV Fe: Mode 0 freezes athermally ($\sim$3,700--4,000 vacancies across $300\text{--}1268\text{ K}$), Mode 1 enables fast SIA glide sweeping ($\sim$2,600--2,800), and Mode 2 activates vacancy recovery above $\sim 900\text{ K}$, annealing down to zero at $1268\text{ K}$. Simultaneously, Fig.~\ref{fig:7} demonstrates \textbf{ungated continuous isochronal recovery} ($5\text{ min/step}$ holds) across $\text{Fe}$ ($20\text{--}1300\text{ K}$, differential peak at $853\text{ K}$), $\text{W}$ ($20\text{--}2200\text{ K}$, $20\text{ K}$ Stage I + high-$T$ Stage III/V), $\text{Cu}$ ($20\text{--}1000\text{ K}$, $627\text{ K}$), and $\text{Si}$ ($100\text{--}1100\text{ K}$, $182\text{ K}$), qualitatively capturing multi-stage recovery trends spanning low-temperature Stage I and elevated-temperature Stage III/V annealing peaks without hardcoded temperature thresholds \cite{Ref-57,Ref-58}.

\subsubsection{High-Temperature Coupling Closures ($0.45\text{--}0.75\,T_m$): Coupled Net Emission, Water-Filling, and Equilibrium Self-Diffusion Climb}\label{sec:5.2.2}
At homologous temperatures $T \in [0.45, 0.75]\,T_m$, where void swelling and loop annealing compete closely, naive sequential operator splitting introduces numerical biases \cite{Ref-51,Ref-59,Ref-60,Ref-61,Ref-62}. Three sequential high-temperature kinetic closures (vacancy emission, competitive loop absorption, and equilibrium-vacancy climb) address these pathologies:

\begin{enumerate}
\item \textbf{Quasi-steady coupled net thermal vacancy emission (Stage V).} Computing pure thermal vacancy emission from all vacancy clusters prior to matrix re-absorption artificially erodes supercritical voids inside the swelling window ($0.45\text{--}0.55\,T_m$). Instead, net emission is evaluated against the coupled quasi-steady matrix concentration $\bar{C}_V$:
\end{enumerate}
\begin{equation}
\label{eq:5.5}
K_{\text{net},j}(S_j) = \max\!\left(0,\; K_{\text{emit},j}(S_j) - 4\pi R_{\text{eff},j} D_V \bar{C}_V\right), \qquad E_b^V(S_j) = \max\!\left(0,\; E_f^V - \frac{\partial E_{\text{cluster}}}{\partial S_j}\right)
\end{equation}
dispatching $\partial E_{\text{cluster}}/\partial S_j$ uniformly across sub-critical clusters ($2\text{--}6$), Gibbs--Thomson 3D voids ($2\gamma_s\Omega_a/R_v$), Silcox--Whelan 2D dislocation loops \cite{Ref-59}, and Zinkle--Seitzman--Wolfer (ZSW) stacking fault tetrahedra (SFTs) \cite{Ref-60}. Sub-critical clusters shrink progressively while supercritical voids remain shielded and coarsen by Ostwald ripening; additionally, whenever vacancy dimers are thermally unstable ($K_{\text{emit}}(2)\Delta t > 1$), transient evaporated monovacancies are prevented from re-nucleating spurious transient dimers.

\begin{figure}[!htbp]
\centering
\includegraphics[width=0.94\textwidth,height=0.74\textheight,keepaspectratio]{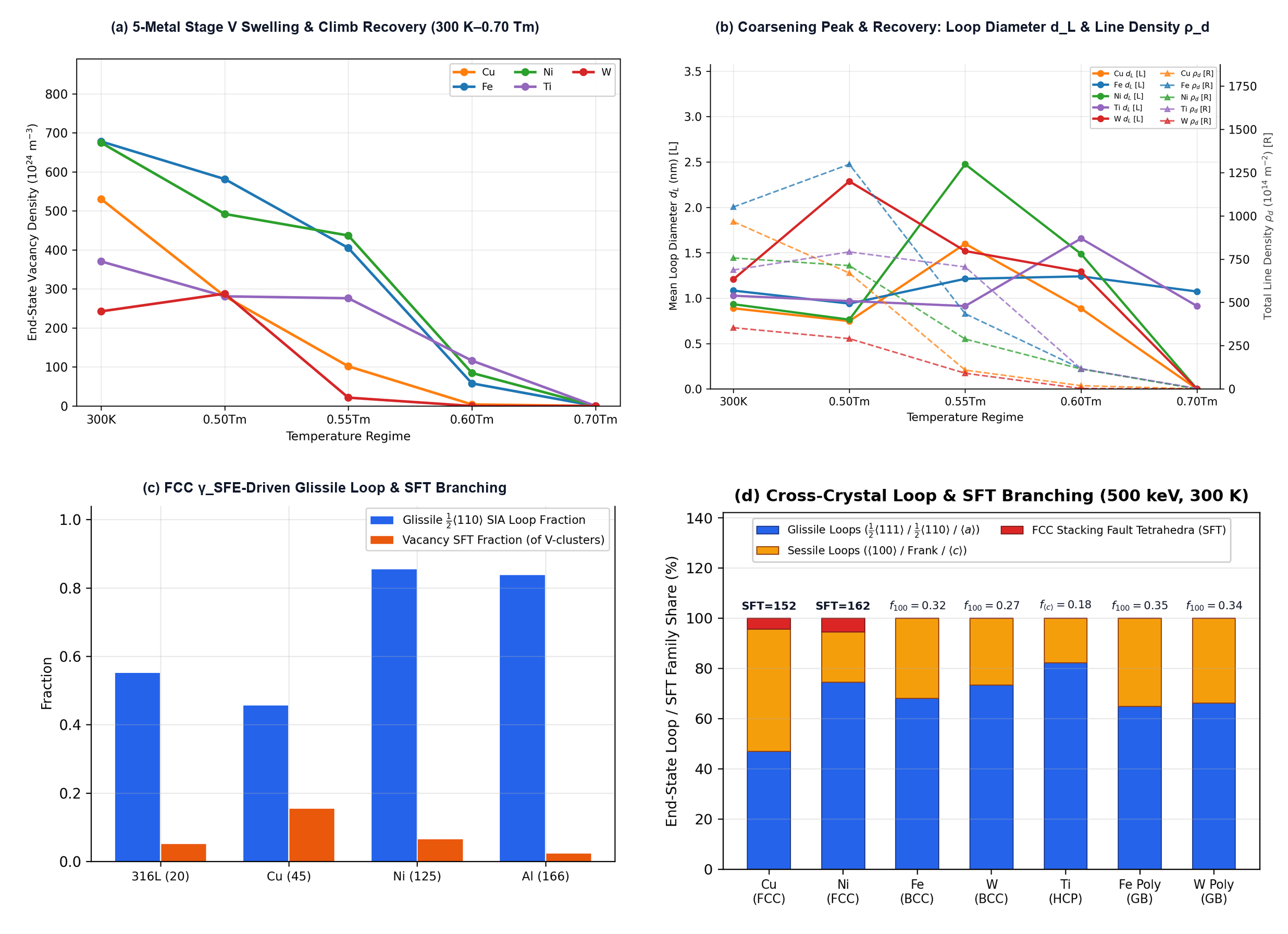}
\caption{High-temperature Stage V and equilibrium-climb annealing and crystal-specific dislocation network branching across $500\text{ keV}$ heavy-ion irradiations. \textbf{(a)} End-state surviving vacancy density ($\text{m}^{-3}$, deterministic cumulative runs) across $\text{Cu, Fe, Ni, Ti, W}$ from $300\text{ K}$ to $0.70\,T_m$, capturing the $0.50\text{--}0.55\,T_m$ swelling window and complete $0.70\,T_m$ equilibrium-climb recovery. \textbf{(b)} Synchronized loop coarsening and recovery trajectory in the same 5-metal $\times$ 5-temperature matrix, contrasting mean loop diameter $d_L$ ($\text{nm}$, solid curves, left axis) against dislocation line density $\rho_d$ ($\text{m}^{-2}$, dashed curves, right axis). \textbf{(c)} FCC stacking-fault-energy ($\gamma_{\text{SFE}} = 20\text{--}166\text{ mJ m}^{-2}$, $N = 120$ ions per material, $300\text{ K}$) control of glissile $\frac{1}{2}\langle 110\rangle$ SIA loop fraction and vacancy SFT branching (316L, Cu, Ni, Al). \textbf{(d)} Cross-crystal end-state dislocation loop and SFT family fractions across single-crystal FCC ($\text{Cu, Ni}$), BCC ($\text{Fe, W}$), HCP ($\text{Ti}$), and polycrystalline $\text{Fe/W}$ at $500\text{ keV}$, $300\text{ K}$ (fixed-seed cumulative runs).}
\label{fig:8}
\end{figure}

\begin{enumerate}\setcounter{enumi}{1}
\item \textbf{All-SIA-loop vacancy absorption with iterative Water-Filling reallocation.} Mobile matrix vacancies react with \textit{all} interstitial loops (both glissile and sessile) using static bias $Z_V = 1.00$ (preserving the $\sim 17\%$ dislocation bias $Z_I = 1.20 > Z_V$ without double-counting Step 2 sweeping). When a small SIA loop annihilates completely and overflows its allocated vacancy share, an \textbf{iterative Water-Filling pass} redistributes leftover vacancies across surviving SIA loops and large vacancy sinks so available vacancies are allocated across surviving sinks without unallocated remainder.
\item \textbf{Post-Stage-V thermal-equilibrium self-diffusion climb.} Above $0.55\text{--}0.70\,T_m$, once radiation vacancies recover below thermal equilibrium ($\bar{C}_V^{\text{post}} < C_V^{\text{eq}}(T)$), residual unpaired SIA loops still climb to annihilation via equilibrium vacancies supplied by physical reservoirs (open surface or grain boundaries) at distance $d_{\text{res}}$ with competing-sink screening length $\lambda_{\text{scr},j}$:
\end{enumerate}
\begin{equation}
\label{eq:5.6}
\begin{split}K_{\text{climb}}^{\text{eq}}(S_I) ={}& Z_V \frac{4\pi R_{\text{eff}}(S_I) D_V}{\Omega_a}\exp\!\left(-\frac{E_f^V}{k_B T}\right)\exp\!\left(-\frac{d_{\text{res}}}{\lambda_{\text{scr},j}}\right)\\ &\quad\times \operatorname{erfc}\!\left(\frac{d_{\text{res}}}{2 L_{\text{diff},V}}\right)\max\!\left(0,\, 1 - \frac{\bar{C}_V^{\text{post}}}{C_V^{\text{eq}}(T)}\right)\end{split}
\end{equation}
While surviving swelling voids keep $\bar{C}_V^{\text{post}} \ge C_V^{\text{eq}}$ and $\lambda_{\text{scr},j} \sim 1\text{--}3\text{ nm}$, equilibrium-vacancy climb stays dormant; once voids dissolve, unpaired SIA loops climb to extinction while crediting compensating transfers to the supplying reservoir (preserving integer host conservation). Figs.~\ref{fig:8}(a) and 8(b) demonstrate this coupled high-temperature evolution across $\text{Cu, Fe, Ni, Ti, W}$ at $500\text{ keV}$ from $300\text{ K}$ to $0.70\,T_m$: tungsten exhibits characteristic swelling-window retention peaking at $0.50\,T_m$ (1.19\(\times\) its $300\text{ K}$ vacancy density). All five metals traverse Stage V void recovery across $0.55\text{--}0.60\,T_m$ alongside dislocation-loop coarsening peaks in $d_L$ and monotonic $\rho_d$ decay, and thermal-equilibrium self-diffusion climb drives near-complete loop and vacancy annealing by $0.70\,T_m$, qualitatively consistent with experimental swelling-window and high-temperature recovery trends \cite{Ref-61,Ref-62}.

\subsection{Crystal-System-Specific Defect Collapse and Dislocation Reaction Networks}\label{sec:5.3}
While Sec.~\ref{sec:5.2} governs defect survival and coarsening rates, the resulting dislocation-loop habit planes, Burgers vectors, and stacking-fault structures depend sensitively on lattice symmetry and stacking-fault energy. The subsection below shows how a shared elastic-energy and reaction framework dispatches across BCC, FCC, and HCP metals.

\subsubsection{Unified Framework Across BCC, FCC, and HCP Symmetry and Intrinsic Stacking Fault Energy}\label{sec:5.3.1}
Rather than maintaining separate kinetic engines per lattice, \textbf{Paradigm I} shares three common building blocks---an elastic energy functional, non-degenerate Boltzmann competitive collapse, and a Burgers-vector reaction table---instantiated across the three primary metallic crystal systems \cite{Ref-60,Ref-63,Ref-64,Ref-65,Ref-66,Ref-67}:

\begin{enumerate}
\item \textbf{BCC metals ($\text{Fe, W, Mo, Ta, V}$):} Vacancy cores undergo two-stage (in-cascade shock + thermally activated equal-volume nucleation) collapse between glissile $\frac{1}{2}\langle 111\rangle$ and sessile $\langle 100\rangle$ loops, incorporating $\alpha$-Fe magnetic elastic softening ($f_{111}^V = 0.35$ in Fe vs. $0.85$ in non-magnetic BCC metals \cite{Ref-64,Ref-65}). Same-type intersections resolve collinear merging, the energetically favorable Marian--Wirth--Perlado reaction $\frac{1}{2}[111] + \frac{1}{2}[1\bar{1}\bar{1}] \to [100]$ \cite{Ref-63}, asymmetric plane rotation, and $0.25\,T_m$ pipe-diffusion reorganization; opposite-type encounters resolve collinear annihilation, pipe-diffusion consumption, or partial chord dipole pinning with exact Frenkel-pair integer conservation.
\item \textbf{FCC metals ($\text{Cu, Ni, Al, 316L}$):} Vacancy clusters partition continuously across 3D voids, SFTs, $\frac{1}{3}\langle 111\rangle$ Frank loops, and $\frac{1}{2}\langle 110\rangle$ perfect loops via ZSW shielded energy functionals and non-degenerate per-defect excess-energy Boltzmann weights ($T_{\text{eff}} = 2500\text{ K}$) \cite{Ref-60,Ref-66}, while intrinsic stacking fault energy (SFE) $\gamma_{\text{SFE}}$ controls the glissile perfect SIA fraction $P_{\text{glissile}}(\text{SIA}) = \mathrm{clamp}\!\bigl[(\gamma_{\text{SFE}} - 20)/150,\, 0.10,\, 0.85\bigr]$. Crystallographic reactions capture sessile Lomer--Cottrell ($60^\circ$) and Hirth ($90^\circ$) locks, Frank unfaulting, and conservative dislocation-channel clearing between glissile $\frac{1}{2}\langle 110\rangle$ loops and vacancy SFTs.
\item \textbf{HCP metals ($\alpha\text{-Ti}, \alpha\text{-Zr}$):} Using the exact hexagonal atomic volume $\Omega_{\text{HCP}} = \frac{\sqrt{3}}{4}a_0^2 c_0$ and basal $I_1$ stacking fault energy $\gamma_{I_1}$ \cite{Ref-67}, vacancy collapse branches competitively between glissile prismatic $\langle a\rangle$-type ($\mathbf{b} = \frac{1}{3}\langle 11\bar{2}0\rangle$) loops and sessile basal faulted $c$-component ($\mathbf{b} = \frac{1}{6}\langle 20\bar{2}3\rangle = \frac{1}{2}\langle c\rangle + \langle p\rangle$) loops, with energetically favorable basal-plane $\langle a\rangle$-loop junctions ($\mathbf{b}_1 \pm \mathbf{b}_2 = \mathbf{b}_3$, $|\mathbf{b}_3| = a_0$) zipping into the third $\langle a\rangle$ variant.
\end{enumerate}
Figs.~\ref{fig:8}(c) and 8(d) verify the internal consistency and qualitative trends of this unified cross-crystal dispatch. In Fig.~\ref{fig:8}(c), sweeping FCC $\gamma_{\text{SFE}}$ from $20\text{ mJ m}^{-2}$ (316L) and $45\text{ mJ m}^{-2}$ (Cu) up to $125\text{ mJ m}^{-2}$ (Ni) and $166\text{ mJ m}^{-2}$ (Al) raises the glissile $\frac{1}{2}\langle 110\rangle$ SIA loop fraction from 0.46--0.55 to 0.84--0.85, while SFTs peak at low-to-moderate SFE (20 in Cu vs. 8 in Al). Fig.~\ref{fig:8}(d) shows the resulting loop-family distributions across all three crystal classes under the modeled collapse rules at $500\text{ keV}$ and $300\text{ K}$: Cu (152 SFTs), Ni (162 SFTs), Fe ($f_{100}=0.32$), W ($f_{100}=0.27$), and Ti ($c$-component loop fraction $f_{\langle c\rangle}=0.18$, spanning $0.11\text{--}0.18$ across $300\text{ K}\text{--}0.60\,T_m$).

Together, Layer 4 integrates athermal cascade overlap, ungated full-temperature kinetics, and crystal-specific dislocation-loop reactions into a conservation-closed bulk evolution engine. Section 6 next turns to Layer 5, coupling these evolving bulk microstructures to spectral 2D dynamic surfaces, covalent silicon amorphization, and pressurized inert-gas helium bubbles.

\section{Bidirectional Eulerian--Lagrangian Frontier: Spectral 2D Dynamic Surfaces and Heterogeneous Physical Domains}\label{sec:6}
\begin{quote}\small
\textbf{Design Paradigms Anchored in This Section}: \textbf{Paradigm I} (\textit{Orthogonal Decoupling of Geometry, Bonding, and Transport}), \textbf{Paradigm II} (\textit{Zero-Double-Counting Responsibility Contracts}), \textbf{Paradigm III} (\textit{Dense-Voxel-Free Analytical Geometry and Spectral PDE Reduction}), and \textbf{Paradigm IV} (\textit{Bidirectional Eulerian--Lagrangian Conservation Closure}).
\end{quote}
The bulk defect networks and polycrystalline microstructures of Secs.~\ref{sec:4}--5 interact continuously with the irradiated free surface and, in non-metallic or gas-implanted targets, with evolving amorphous phases and pressurized cavities. Completing Layer 5 of the architecture (Fig.~\ref{fig:1}), this section introduces a continuous 2D height field coupled to ballistic transport (Sec.~\ref{sec:6.1}), a spectral 2D FFT/ETD1 PDE solver for continuum surface relaxation (Sec.~\ref{sec:6.2}), and stress tests of architectural extensibility across covalent silicon amorphization and inert-gas helium bubbles (Sec.~\ref{sec:6.3}).

\subsection{Continuous 2D Height-Field Geometry, Conservative Splatting/Funneling, and Receding-Surface Defect Sweeping}\label{sec:6.1}
Coupling atomic cascades to an evolving free surface introduces bidirectional feedback between surface curvature, oblique shadowing, orientation-dependent sputtering, and subsurface defect exposure. We first define the continuous periodic 2D height field and ballistic surface kinematics (Sec.~\ref{sec:6.1.1}), and then formulate volume-conserving deposition splatting, cryogenic funneling, and receding-surface sweeping (Sec.~\ref{sec:6.1.2}).

\subsubsection{Periodic 2D Height-Field Geometry, Oblique Ray Shadowing, and Polycrystalline Orientation-Differential Sputtering}\label{sec:6.1.1}
Classical BCA codes either hold the target surface frozen as an infinite static plane ($u = 0$) or track composition changes strictly along one-dimensional planar depth slices (TRIDYN \cite{Ref-04}). Under oblique, grazing, or high-fluence irradiation, however, evolving nanoscale surface ripples and grain-to-grain etching steps actively shadow incoming ions, modify local incidence angles, and redirect escaping recoils \cite{Ref-05,Ref-06,Ref-17}.

To capture this bidirectional geometric feedback, the reference architecture replaces the planar boundary with a continuous periodic 2D surface height field $u = h(v, w, t)$ defined over a power-of-two transverse mesh $N_v \times N_w$ spanning $[-L_v/2, +L_v/2) \times [-L_w/2, +L_w/2)$. Adopting the depth-positive convention where solid material occupies $F(\mathbf{r}) = u - h(v, w) \ge 0$, positive excursions ($h > 0$) denote \textbf{sputter cratering / surface recession}, whereas negative excursions ($h < 0$) denote \textbf{adatom hillocks, amorphous swelling, or blister uplift}. Continuous bilinear interpolation across periodic cell boundaries provides both $h(v, w)$ and central-difference slopes $(\partial_v h, \partial_w h)$, defining the local inward-pointing unit surface normal:

\begin{equation}
\label{eq:6.1}
\hat{\mathbf{n}}_{\text{in}}(v, w) = \frac{\hat{\mathbf{u}} - (\partial_v h)\hat{\mathbf{v}} - (\partial_w h)\hat{\mathbf{w}}}{\sqrt{1 + (\partial_v h)^2 + (\partial_w h)^2}}
\end{equation}
Two kinematic operations close the ballistic--topographic loop: (i) incoming projectiles march through vacuum and locate their first solid intersection to within $\Delta s / 256$ via 8-step bisection on $F(\mathbf{r}) = 0$, capturing geometric oblique-incidence topographic shadowing; and (ii) outward target recoils crossing $u < h(v, w)$ with $\hat{\mathbf{d}}\cdot\hat{\mathbf{n}}_{\text{in}} < 0$ evaluate planar surface refraction (Eq. 2.5) relative to $\hat{\mathbf{n}}_{\text{in}}$ rather than the global depth axis. On polycrystalline targets, rotating $\hat{\mathbf{n}}_{\text{in}}$ into the local surface grain crystal frame $\hat{\mathbf{n}}_{\text{cryst}} = \mathbf{R}_g^{\mathsf{T}}\hat{\mathbf{n}}_{\text{in}}$ modulates the effective surface binding energy through the cubic close-packing invariant $\Psi = n_x^4 + n_y^4 + n_z^4$ ($\{110\}$ tightest in BCC, $\{111\}$ in FCC, $\{0001\}$ in HCP; attenuated continuously by $1 - f_a$ whenever a semiconductor surface amorphizes toward isotropy). This modeled orientation-dependent surface binding is qualitatively consistent with correlative electron backscatter diffraction and atomic force microscopy (EBSD/AFM) measurements on polycrystalline tungsten showing continuous crystallographic orientation dependence of sputtering yield without an amorphous-equivalent crystal regime \cite{Ref-68}.

Fig.~\ref{fig:9}(a) demonstrates this dynamic height-field coupling across low-energy, high-fluence irradiation ($6\text{ keV}$ Fe and $13.5\text{ keV}$ W up to $1.0 \times 10^{15}\text{ ions cm}^{-2}$ across 12 single-crystal and polycrystalline cells at $300\text{ K}$, $0.50\text{--}0.55\,T_m$, and $0.70\,T_m$). At $300\text{ K}$, polycrystalline orientation-differential sputtering and preferential grain-boundary interstitial trapping amplify surface RMS roughness $R_q$ by 1.141\(\times\) in Fe (1.349 \AA{} vs. 1.183 \AA{}) and 2.752\(\times\) in W (2.048 \AA{} vs. 0.744 \AA{}, with $R_z = 9.967\text{ \text{\AA}}$ vs. 4.123 \AA{}). At elevated temperatures ($0.50\text{--}0.70\,T_m$), surface diffusion drives smooth planar recession ($R_q \to 0.000\text{ \text{\AA}}$), with 12/12 cells and 240/240 evolution snapshots passing conservation audits (Table~\ref{tab:3}).

\subsubsection{Volume-Conserving Gaussian Splatting, Cryogenic Downhill Funneling, and Receding-Surface Defect Sweeping}\label{sec:6.1.2}
\begin{figure}[!htbp]
\centering
\includegraphics[width=0.94\textwidth,height=0.74\textheight,keepaspectratio]{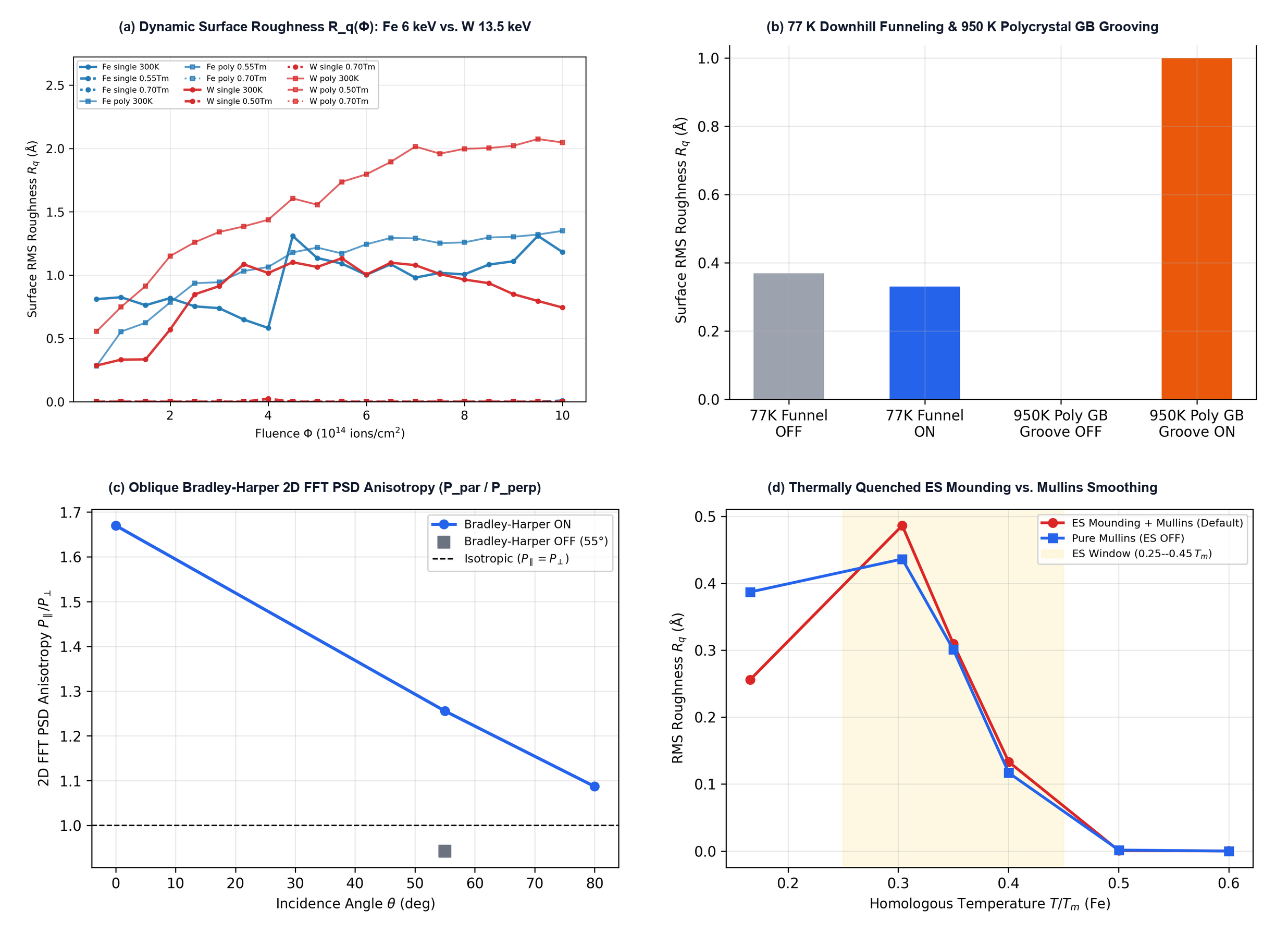}
\caption{Verification of the 2D periodic height field and linear-operator-stable 2D FFT / ETD1 surface PDE framework. \textbf{(a)} Dynamic RMS roughness $R_q(\Phi)$ ($\text{\text{\AA}}$) vs. fluence $\Phi$ ($10^{15}\text{ ions cm}^{-2}$) for $6\text{ keV}$ Fe and $13.5\text{ keV}$ W across 12 deterministic single-crystal and polycrystalline runs (300 K to $0.70\,T_m$). \textbf{(b)} Cryogenic ($77\text{ K}$, $N = 200$ ions) downhill funneling relaxation ($R_q: 0.369 \to 0.331\text{ \text{\AA}}$, volume residual $5.12 \times 10^{-13}\text{ \text{\AA}}^3$) paired with $950\text{ K}$ ($N = 150$ ions) polycrystalline GB thermal grooving ($R_q: 0.000 \to 1.000\text{ \text{\AA}}$, $R_z = 4.100\text{ \text{\AA}}$). \textbf{(c)} Oblique-incidence Bradley--Harper 2D FFT power-spectral anisotropy $P_\parallel/P_\perp$ vs. polar angle $\theta$ ($N = 220$ ions per angle, $300\text{ K}$) and BH OFF control at $55^\circ$. \textbf{(d)} Non-monotonic competition across homologous temperature $T/T_m$ ($N = 160$ ions per temperature) between thermally quenched ES mounding ($0.25\text{--}0.45\,T_m$ window) and Mullins capillary smoothing.}
\label{fig:9}
\end{figure}

Coupling discrete atomic fluxes ($\Delta V = \Delta N\cdot\Omega_a$) back onto a continuous Eulerian height grid exposes two complementary Eulerian--Lagrangian coupling challenges---deposition-step aliasing and erosion-step defect exposure---under \textbf{Paradigm IV} (\textit{Bidirectional Eulerian--Lagrangian Conservation Closure}):

\begin{enumerate}
\item \textbf{Cryogenic needle-spike divergence vs. volume-conserving downhill funneling.} Simply rounding each arriving adatom or sputter crater onto its single nearest grid cell triggers artificial vertical needle spikes at cryogenic temperatures where capillary diffusion vanishes. Distributing $\Delta V$ through a normalized periodic 2D Gaussian splat ($\sigma \approx 3.5\text{--}4.0\text{ \text{\AA}}$) suppresses single-cell grid aliasing. For arriving adatoms or interstitials ($\Delta N < 0$) at low temperatures, \textbf{athermal downhill funneling} \cite{Ref-69,Ref-70,Ref-71} shifts the deposition centroid downslope along $+\nabla_\perp h$ ($\Delta\mathbf{x}_{\text{fun}} = \frac{1}{2}r_f\nabla_\perp h / \sqrt{1 + |\nabla_\perp h|^2}$) and weights candidate cells by $\exp\!\bigl(\mathrm{clip}[\alpha_{\text{fun}}(h_{ij} - h_0)/a_0,\, -4,\, +4]\bigr)$ prior to kernel normalization. As demonstrated on the left side of Fig.~\ref{fig:9}(b), activating downhill funneling at $77\text{ K}$ relaxes surface RMS roughness from $0.369\text{ \text{\AA}}$ to $0.331\text{ \text{\AA}}$ while preserving volume balance ($\sum \Delta h_{ij}\Delta v\Delta w \equiv \Delta N\cdot\Omega_a$) to near machine precision (residual $= 5.12 \times 10^{-13}\text{ \text{\AA}}^3$).
\item \textbf{Receding-surface Eulerian--Lagrangian sweeping.} When sputter erosion recedes the front surface past $u$, previously buried bulk vacancies, voids, interstitial loops, swollen amorphous voxels, or shallow gas cavities suddenly emerge into the vacuum half-space ($u < h(v, w)$). Without an explicit sweeping pass after each cascade step, orphaned subsurface defects remain suspended in vacuum above the solid surface and violate surface mass balance. Sweeping every defect and voxel above $h(v, w)$ out of bulk registries---crediting $(N_{V,\text{surf}}, N_{I,\text{surf}})$ and depositing its atomic volume or reversing prior amorphous swelling on $h(v, w)$---provides a direct geometric mechanism for subsurface void breakthrough (pit formation) while closing the \textbf{extended surface integral volume invariant} within tight numerical tolerance ($\le 4.80 \times 10^{-10}\text{ \text{\AA}}^3$, Table~\ref{tab:3}):
\end{enumerate}
\begin{equation}
\label{eq:6.2}
\iint h(v, w)\,\mathrm{d}v\,\mathrm{d}w \equiv \left(N_{V,\text{surf}} - N_{I,\text{surf}}\right)\Omega_a - V_{\text{am,swell}} - V_{\text{bub,el}}
\end{equation}
\subsection{Spectral 2D FFT Surface PDE Integration: Oblique BH, Thermally Quenched ES/Mullins, GB Grooving, and Orchard Viscous Flow}\label{sec:6.2}
Between discrete ballistic impacts (Sec.~\ref{sec:6.1}), continuum curvature-driven and capillary surface transport relaxes nanoscale roughness through stiff fourth-order partial differential equations. Below, we formulate the periodic 2D FFT/ETD1 spectral integrator for metallic surface operators (Sec.~\ref{sec:6.2.1}) and extend it with an overflow-safe arbitrary-thickness Orchard viscous-flow law for amorphous semiconductors (Sec.~\ref{sec:6.2.2}).

\subsubsection{Zero-Dependency 2D FFT / ETD1 Spectral Solver for Coupled Ballistic--Capillary--Step--GB Topography}\label{sec:6.2.1}
Continuum surface relaxation obeys fourth-order morphological PDEs of the Bradley--Harper--Mullins--Villain class ($\partial_t h = \nu_v \partial_{vv} h + \nu_w \partial_{ww} h - B_{\text{eff}}\nabla^4 h + \dots$) \cite{Ref-69,Ref-70,Ref-72,Ref-73,Ref-74}. Integrating $\nabla^4 h$ with an explicit finite-difference stencil imposes a restrictive stability ceiling $\Delta t \le C\,\Delta x^4 / B_{\text{eff}}$: at sub-nanometer grid spacing ($\Delta x \approx 4\text{ \text{\AA}}$) and high homologous temperatures ($T \ge 0.5\,T_m$), an inter-cascade interval $\Delta t_{\text{event}} \sim 10^{-1}\text{--}10^{1}\text{ s}$ would demand millions of explicit sub-steps.

Under \textbf{Paradigm III}, replacing explicit finite differences with a \textbf{zero-dependency periodic 2D radix-2 FFT paired with first-order exponential time differencing (ETD1)} removes the explicit fourth-order parabolic CFL bottleneck: the linear curvature, capillary, and viscous damping operators are linearly unconditionally stable under exponential integration in Fourier space ($\hat{h}_{m,n}(t + \Delta t) = \hat{h}_{m,n}(t)\,e^{\omega(\mathbf{k})\Delta t} + \hat{N}_{m,n}(t)\,(e^{\omega(\mathbf{k})\Delta t} - 1)/\omega(\mathbf{k})$). Meanwhile, the explicit nonlinear Ehrlich--Schwoebel flux is amplitude-bounded via slope saturation $m_0$ (with time-step resolution still governing nonlinear accuracy), preserving the zero-wavenumber volume mode $\hat{h}_{0,0}$ of uniform linear operators to near machine precision ($\iint \Delta h_{\text{PDE}}\,\mathrm{d}A \equiv 0$) and unifying four competing physical surface-evolution mechanisms---ballistic curvature, thermal capillarity, step-edge mounding, and grain-boundary grooving---inside a single wavenumber spectrum \cite{Ref-69,Ref-70,Ref-72,Ref-73,Ref-74,Ref-75,Ref-76,Ref-77}:

\begin{enumerate}
\item \textbf{Energy-coupled Carter--Vishnyakov ballistic smoothing and oblique BH ripple instability:} At oblique incidence $\theta$, longitudinal ($\nu_v$) and transverse ($\nu_w$) curvature coefficients scale directly with incident ion energy and angular sputter-flux geometry, generating anisotropic ripples along the dominant unstable mode ($k^2$ growth stabilized at high wavevectors by fourth-order ion-induced effective surface diffusion, i.e., $k^4$ damping) and exhibiting characteristic $90^\circ$ mode rotation at grazing incidence ($\theta \ge 80^\circ$). Fig.~\ref{fig:9}(c) quantifies this spectral anisotropy via the 2D FFT power-spectral-density ratio parallel vs. perpendicular to the projected beam axis ($P_\parallel / P_\perp$): enabling BH curvature instability drives $P_\parallel/P_\perp = 1.670$ at $0^\circ$, $1.256$ at $55^\circ$, and drops toward $1.087$ at $80^\circ$, whereas disabling BH at $55^\circ$ collapses the spectrum to near-isotropic $0.943$.
\item \textbf{Gjostein-scaled Mullins thermal capillarity:} $B_{\text{th}}(T)\nabla^4 h$ relaxes high-frequency asperities at elevated temperatures ($Q_s \propto E_{\text{coh}}$) \cite{Ref-72}.
\item \textbf{Thermally quenched slope-saturated ES mounding:} Step-edge barriers \cite{Ref-76,Ref-77} drive conserved Villain-form mounding $\nabla\cdot[\mathbf{J}_{\text{ES}}(\nabla h)] \propto -\nabla\cdot[\nabla h / (1 + |\nabla h|^2/m_0^2)]$ via forward/inverse FFT pseudospectral derivatives (bounded away from finite-time blowup by slope saturation $m_0$), modulated by a fourth-order thermal quenching factor $\exp\!\bigl(-(T / 0.45\,T_m)^4\bigr)$ so step-edge barriers vanish physically above $0.45\,T_m$. Fig.~\ref{fig:9}(d) reveals the resulting non-monotonic competition across homologous temperature $T/T_m$ in Fe: ES mounding peaks near $0.30\,T_m$ ($R_q = 0.486\text{ \text{\AA}}$ vs. $0.437\text{ \text{\AA}}$ pure Mullins) and merges into the Mullins smoothing envelope for $T \ge 0.45\,T_m$.
\item \textbf{Live polycrystalline grain-boundary thermal grooving:} Where analytical Laguerre--Voronoi facets outcrop on the free surface, Read--Shockley grain-boundary energy $\gamma_{\text{GB}}(\Delta\theta)$ establishes an equilibrium Mullins groove dihedral angle $m_{\text{GB}} = \gamma_{\text{GB}}/(2\gamma_s)$ \cite{Ref-72,Ref-75}, imposed via a smoothed capillary Green's-kernel line source tapered near dissolving sub-critical grains ($r_i \to 2\,a_0$) to prevent pit singularities. As shown on the right of Fig.~\ref{fig:9}(b), turning GB thermal grooving on at $950\text{ K}$ Fe develops qualitative grain-boundary thermal grooves ($R_q$ rising from $0.000\text{ \text{\AA}}$ to $1.000\text{ \text{\AA}}$, peak-to-valley $R_z = 4.100\text{ \text{\AA}}$).
\end{enumerate}
\subsubsection{Overflow-Safe Orchard Arbitrary-Thickness Viscous Flow for Amorphous Semiconductors}\label{sec:6.2.2}
Ion bombardment of covalent semiconductors introduces radiation-enhanced viscous flow within a continuous amorphous surface layer of live thickness $h_a$ ($\eta_{\text{rad}} = (\eta\dot{\Phi})_0 / \dot{\Phi}_{\text{eff}}$, where $(\eta\dot{\Phi})_0$ is the radiation viscosity--flux product \cite{Ref-78,Ref-79}) that relaxes surface corrugations alongside thermal capillarity. A widespread numerical pitfall is substituting the \textbf{thin-film lubrication approximation} $|\omega_{\text{thin}}(k)| = (\gamma_s h_a^3 / 3\eta_{\text{rad}})\,k^4$: at short ripple wavelengths ($2 k h_a \gtrsim 1$), the $k^4$ approximation overpredicts physical relaxation rates by \textbf{$10^4\text{--}10^5\times$}, strongly over-damping short-wavelength nanoscale surface topography. Conversely, naively evaluating Orchard's exact arbitrary-thickness dispersion formula \cite{Ref-80} triggers \texttt{Inf / Inf = NaN} hyperbolic overflow for $2 k h_a \gtrsim 710$.

\begin{figure}[!htbp]
\centering
\includegraphics[width=0.94\textwidth,height=0.74\textheight,keepaspectratio]{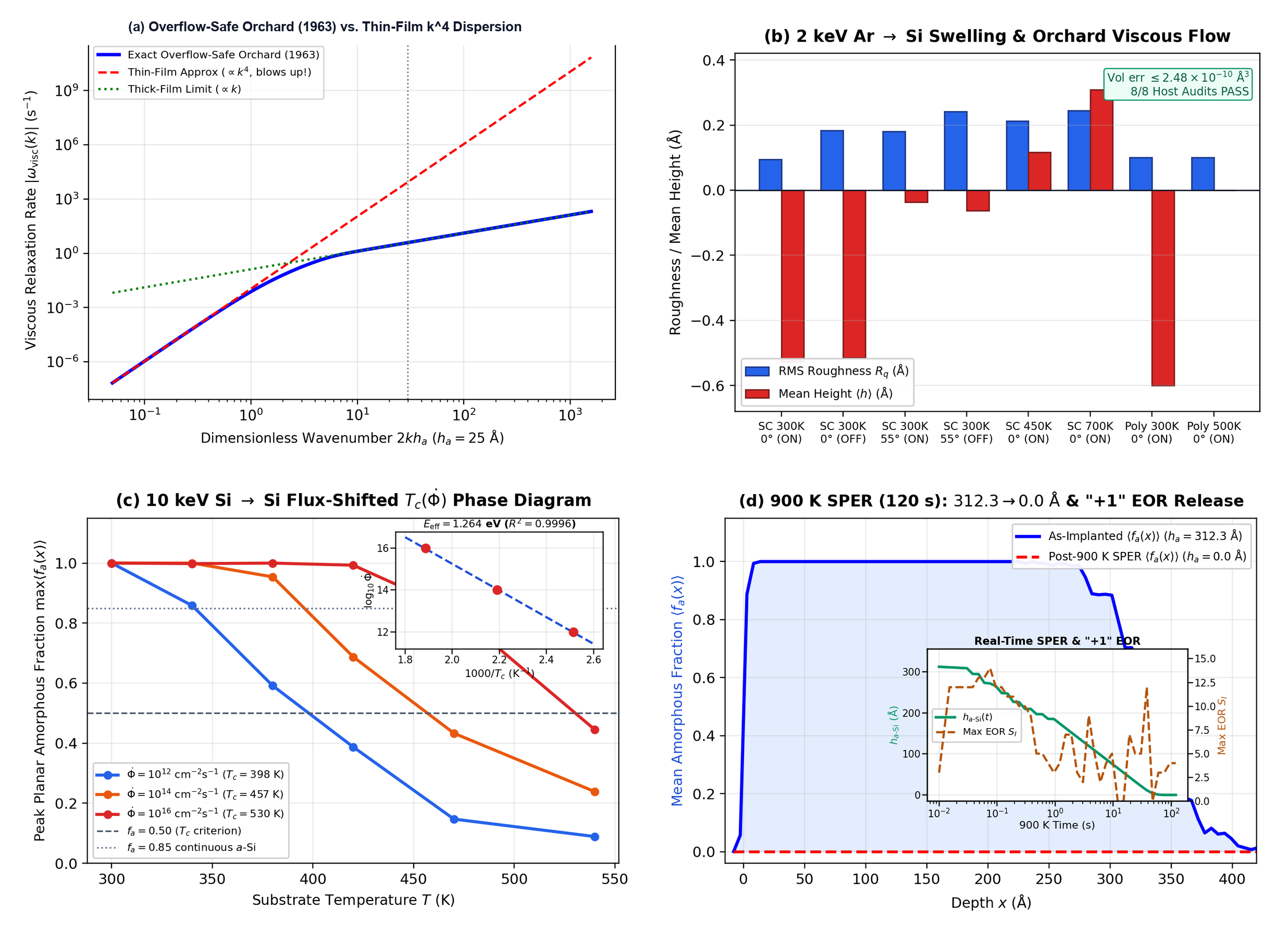}
\caption{Continuum--discrete coupling in covalent silicon. \textbf{(a)} Analytical relaxation rate $|\omega_{\text{visc}}(k)|$ vs. wavenumber $k$ for the three-regime overflow-safe Orchard (1963) dispersion vs. $10^4\text{--}10^5\times$ high-$k$ overestimation of the thin-film $k^4$ approximation ($h_a = 25\text{ \text{\AA}}$). \textbf{(b)} Paired $2\text{ keV}$ $\text{Ar} \to \text{Si}$ single-crystal/polycrystal swelling and Orchard viscous smoothing benchmark (8 deterministic runs, 8/8 host audits pass, surface volume residual $\le 2.48 \times 10^{-10}\text{ \text{\AA}}^3$). \textbf{(c)} 18-condition $10\text{ keV}$ $\text{Si} \to \text{Si}$ flux-shifted $T_c(\dot{\Phi})$ phase diagram ($3$ fluxes $\times$ $6$ temperatures, deterministic runs; $397.9\text{--}530.3\text{ K}$ across $10^{12}\text{--}10^{16}\text{ cm}^{-2}\text{s}^{-1}$, Arrhenius inset $E_{\text{eff}} = 1.264\text{ eV}$, $R^2 = 0.9996$). \textbf{(d)} Complete $900\text{ K}$ ($120\text{ s}$) SPER recrystallization ($a$-Si thickness vs. time, single deterministic run) of a $312.3\text{ \text{\AA}}$ $a$-Si layer to $0.0\text{ \text{\AA}}$ with real-time EOR "+1" interstitial cluster growth inset.}
\label{fig:10}
\end{figure}

Coupling live $h_a$ directly from the 3D amorphization field into a \textbf{three-regime overflow-safe analytical dispersion law} avoids both short-wavelength $k^4$ over-damping and hyperbolic floating-point overflow while keeping $\hat{h}_{0,0}$ invariant:

\begin{equation}
\label{eq:6.3}
|\omega_{\text{visc}}(k)| = \begin{cases} \dfrac{\gamma_s h_a^3}{3\,\eta_{\text{rad}}}\,k^4, & 2 k h_a < 10^{-3}, \\[8pt] \dfrac{\gamma_s}{2\,\eta_{\text{rad}}}\,k\,\dfrac{\sinh(2 k h_a) - 2 k h_a}{\cosh(2 k h_a) + 2(k h_a)^2 + 1}, & 10^{-3} \le 2 k h_a \le 30, \\[8pt] \dfrac{\gamma_s}{2\,\eta_{\text{rad}}}\,k, & 2 k h_a > 30. \end{cases}
\end{equation}
Fig.~\ref{fig:10}(a) shows smooth numerical continuity across all three regimes ($h_a = 25\text{ \text{\AA}}$) and illustrates the severe $k^4$ overestimation above $2 k h_a > 1$. This crossover between $k^4$ long-wavelength damping and linear short-wavelength damping is qualitatively consistent with experimental observations that nanoscale ripple wavelengths $\lambda^*$ on ion-eroded amorphous Si/SiO$_2$ scale nearly linearly with ion energy and transition above $\sim 200^\circ\text{C}$ into thermally/ion-assisted viscous smoothing ($\propto \lambda^{*-4}$ in the long-wavelength $2 k h_a \ll 1$ regime) \cite{Ref-78}, while short sub-nanometer grid modes require the arbitrary-thickness continuation. Fig.~\ref{fig:10}(b) benchmarks eight single-crystal and polycrystalline $2\text{ keV}$ $\text{Ar} \to \text{Si}$ runs: enabling Orchard flow smooths $300\text{ K}$, $0^\circ$ swelling ($h_a = 22.8\text{ \text{\AA}}$, $\langle h\rangle = -0.528\text{ \text{\AA}}$) from $R_q = 0.184\text{ \text{\AA}}$ down to $0.094\text{ \text{\AA}}$ (-49\%), reduces $55^\circ$ oblique roughness from $0.241\text{ \text{\AA}}$ to $0.181\text{ \text{\AA}}$, and passes 8/8 host audits with extended surface volume residuals $\le 2.48 \times 10^{-10}\text{ \text{\AA}}^3$ \cite{Ref-78,Ref-79,Ref-80}.

\subsection{Stress-Testing Extensibility in Heterogeneous Domains: Covalent Silicon 3D Amorphization and Inert-Gas Helium Bubble Kinetics}\label{sec:6.3}
To test whether the design paradigms developed for close-packed metals generalize without regression, this subsection extends the coupled architecture to two demanding non-metallic and multi-species regimes: diamond-cubic covalent silicon with 3D amorphization and regrowth (Sec.~\ref{sec:6.3.1}), and pressurized inert-gas helium nanobubbles across silicon and polycrystalline metals (Sec.~\ref{sec:6.3.2}).

\subsubsection{Covalent Silicon Stress Test: Bond-Length Rescaling, $D_V > D_I$ Strang Splitting, 3D Amorphization Field, and the "+1" EOR Closure}\label{sec:6.3.1}
Diamond-cubic covalent silicon ($a_0 = 5.431\text{ \text{\AA}}$, 8-atom open conventional cell, $d_{\text{NN}} = 0.433\,a_0 = 2.352\text{ \text{\AA}}$) serves as a cross-family stress test for \textbf{Paradigms I, II, and IV}, exposing metallic-default breakdowns across four coupled length- and time-scale axes---spatial cutoffs, point-defect diffusion ordering, 3D continuous amorphization (supplying the live $h_a$ of Sec.~\ref{sec:6.2.2}), and interface defect accounting:

\begin{enumerate}
\item \textbf{Nearest-neighbor bond-length ($d_{\text{NN}}$) spatial rescaling.} Because $d_{\text{NN}}/a_0 = 0.433$ in diamond Si (vs. $0.866$ in BCC Fe), metallic $a_0$-based spatial cutoffs inflate recombination and clustering volumes by $\sim 8\times$ and misclassify bonded neighbors as vacancies. Anchoring vacancy lookup tolerances ($0.45\,d_{\text{NN}} = 1.058\text{ \text{\AA}}$), cluster breadth-first search (BFS) connectivity ($2.0\,d_{\text{NN}}$), mutual recombination ($2.2\,d_{\text{NN}}$), and SRV radius ($0.80\,a_0 \approx 1.85\,d_{\text{NN}}$, vs. unrescaled metallic $3.0\,a_0$) to $d_{\text{NN}}$ preserves all four tetrahedral bonds and increases surviving point defects by $>3\times$ relative to unrescaled metallic cutoffs (101 vs. 30 vacancies at $30$ ions).
\item \textbf{Dynamic second-order Strang operator splitting when $D_V > D_I$.} Unlike BCC/FCC metals where interstitials outrun vacancies by orders of magnitude ($D_I \gg D_V$), neutral vacancies in silicon migrate faster than neutral interstitials at room temperature ($E_m^V = 0.45\text{ eV} < E_m^I = 0.90\text{ eV} \implies D_V > D_I$), with zero 1D crowdion glide. Whenever $D_V(T) > D_I(T)$, the kinetic stepper automatically switches from $I$-first sequential execution to symmetric second-order \textbf{Strang splitting} $\mathcal{U}(\Delta t) = \mathcal{S}_V(\Delta t/2)\circ\mathcal{S}_I(\Delta t)\circ\mathcal{S}_V(\Delta t/2)$ with stochastic remainder rounding on each half-step.
\item \textbf{Dynamic-index 3D continuous amorphization field, IBIEC, graded recovery, and SPER.} A lateral-periodic 3D voxel grid ($\Delta_{\text{am}} = a_0$) with dynamically expandable negative depth indices (accommodating outward $1.8\%$ amorphous swelling caps, $h < 0$) evolves the amorphous volume fraction $f_a \in [0, 1]$. Cascade nuclear energy deposition ($\varepsilon_{\text{nuc}}/E_{\text{am}}^{\text{crit}}$ with heterogeneous multiplier $1 + \gamma_{\text{het}} f_a$) competes against three recovery channels \cite{Ref-27,Ref-81,Ref-82}: interfacial ion-beam-induced epitaxial crystallization (IBIEC), graded sub-threshold pocket recovery ($\mathrm{d}f_a/\mathrm{d}t = -\nu_{\text{rec}} f_a\exp[-E_{\text{rec}}(f_a)/k_B T]$), and Olson--Roth solid-phase epitaxial regrowth (SPER) at $f_a \ge 0.85$ / $f_a < 0.30$ interfaces ($v_{\text{SPER}}(T) = 3.1 \times 10^{16}\exp(-2.70\text{ eV}/k_B T)\text{ \text{\AA} s}^{-1}$). Fig.~\ref{fig:10}(c) maps the resulting 18-condition $10\text{ keV}$ $\text{Si} \to \text{Si}$ phase diagram across flux ($10^{12}, 10^{14}, 10^{16}\text{ cm}^{-2}\text{s}^{-1}$) and temperature ($300\text{--}540\text{ K}$): extracted critical amorphization temperatures shift upward following a Morehead--Crowder Arrhenius trend ($397.9\text{ K} \to 456.8\text{ K} \to 530.3\text{ K}$, $E_{\text{eff}} = 1.264\text{ eV}$, $R^2 = 0.9996$ across the three tested fluxes) \cite{Ref-81} with 18/18 host conservation passes.
\item \textbf{Level-triggered defect ingestion and "+1" end-of-range (EOR) release (Paradigm II).} As soon as a voxel reaches continuous amorphization ($f_a \ge 0.85$), all active discrete vacancies and interstitials inside it are ingested into integer voxel ledgers \texttt{(abs\_\allowbreak{}V, abs\_\allowbreak{}I)}, preventing double counting inside amorphous networks. Upon high-temperature SPER recrystallization ($f_a < 0.30$), internal $V\text{--}I$ pairs annihilate inside the regrowing network and \textit{only the exact net excess} $\Delta N_{\text{EOR}} = \mathrm{abs\_I} - \mathrm{abs\_V}$ is released into the crystalline registry, recovering the net interstitial excess analogous to the semiconductor \textbf{"+1" EOR interstitial model} \cite{Ref-83}. This excess nucleates $\{311\}$ Takeda rod-like ribbons ($8 \le S_I < 100$) \cite{Ref-84} and transforms thermally above $S_I^* \approx 42$ into faulted sessile $\{111\}$ Frank loops ($\mathbf{b} = \frac{1}{3}\langle 111\rangle$) and unfaulted perfect $\frac{1}{2}\langle 110\rangle$ EOR dislocation loops \cite{Ref-27,Ref-85}. Fig.~\ref{fig:10}(d) illustrates complete $900\text{ K}$ ($120\text{ s}$) SPER recrystallization within the model of a $312.3\text{ \text{\AA}}$ continuous $a$-Si layer ($312.3\text{ \text{\AA}} \to 0.0\text{ \text{\AA}}$, real-time inset) accompanied by EOR interstitial cluster coarsening ($\max S_I: 3 \to 13+$).
\end{enumerate}
\subsubsection{Inert-Gas Helium Bubble Coupling: Carnahan--Starling Pole Guards, Non-Commutative Operator Splitting, Trap Mutation, and Lenticular GB Bubbles}\label{sec:6.3.2}
\begin{figure}[!htbp]
\centering
\includegraphics[width=0.94\textwidth,height=0.74\textheight,keepaspectratio]{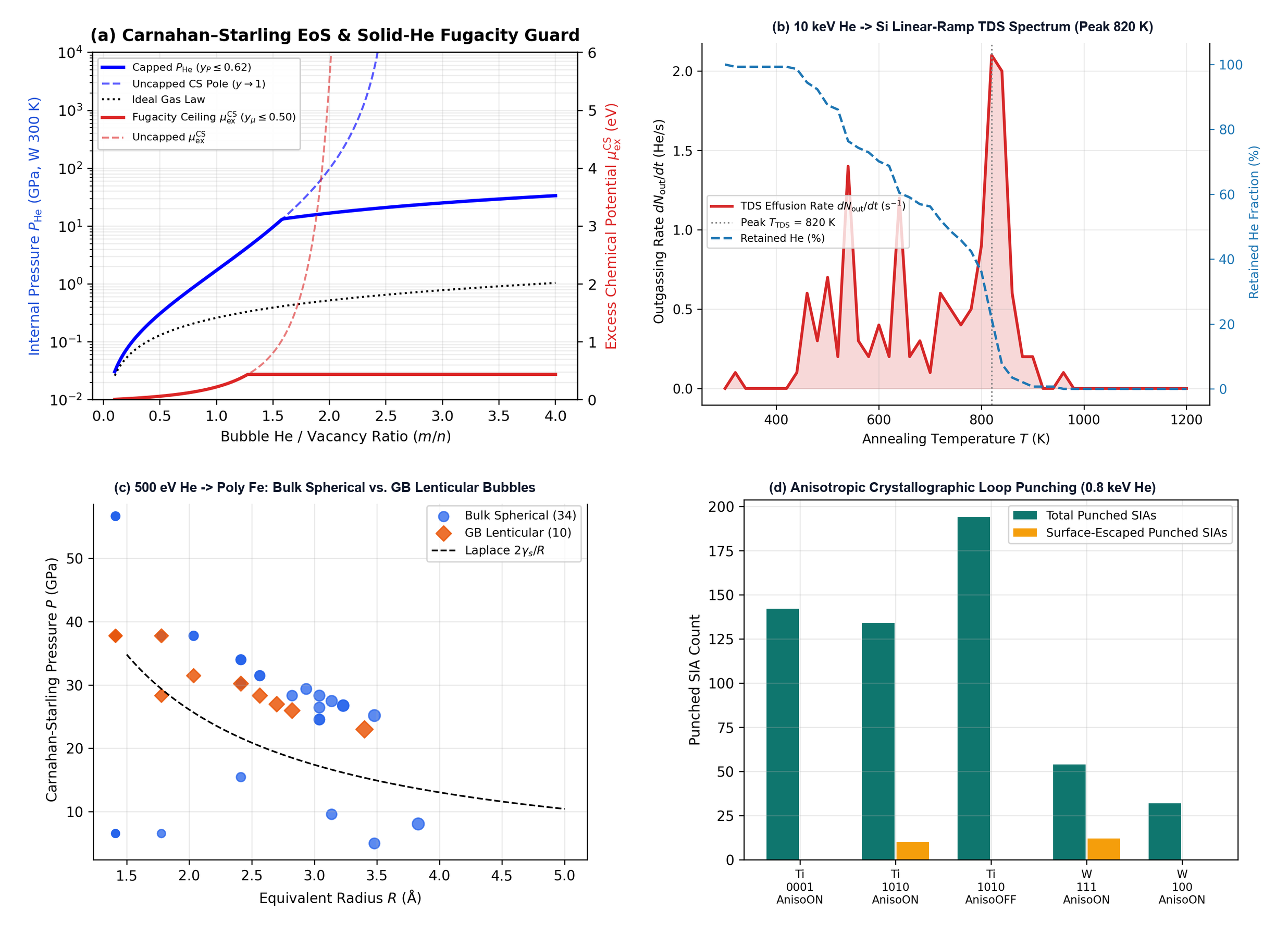}
\caption{Verification and benchmark behavior of inert-gas helium bubble thermodynamics, non-commutative mechanical--thermal splitting, and multi-material kinetics. \textbf{(a)} Analytical Carnahan--Starling internal pressure $P_{\text{He}}$ ($\text{GPa}$, $y_P \le 0.62$) and hard-sphere freezing chemical-potential ceiling ($y_\mu \le 0.50$) vs. uncapped $(1-y)^{-3}$ pole divergence and ideal-gas law across packing fraction $y$. \textbf{(b)} Linear-ramp ($2\text{ K s}^{-1}$, single deterministic run) TDS desorption spectrum and retained He fraction vs. $T$ for $10\text{ keV}$ $\text{He} \to \text{Si}$ (peak desorption at $820\text{ K}$, coupled with 74 punched host SIAs). \textbf{(c)} Bulk spherical (34) vs. polycrystalline GB lenticular (10) bubble Carnahan--Starling pressure $P$ ($\text{GPa}$) vs. radius $R$ ($\text{\text{\AA}}$) and Young--Laplace equilibrium curves in $500\text{ eV}$ $\text{He} \to \text{Poly Fe}$ ($N = 800$ ions, $500\text{ K}$). \textbf{(d)} Anisotropic crystallographic loop punching at $0.8\text{ keV}$ He ($N = 1000$ ions per orientation, $350\text{ K}$), contrasting total vs. surface-escaped SIAs across $\text{Ti}(0001)$ (0), $\text{Ti}(10\bar{1}0)$ (10), $\text{W}(111)$ (12), and $\text{W}(100)$ (0).}
\label{fig:11}
\end{figure}

\begin{figure}[!htbp]
\centering
\includegraphics[width=0.94\textwidth,height=0.74\textheight,keepaspectratio]{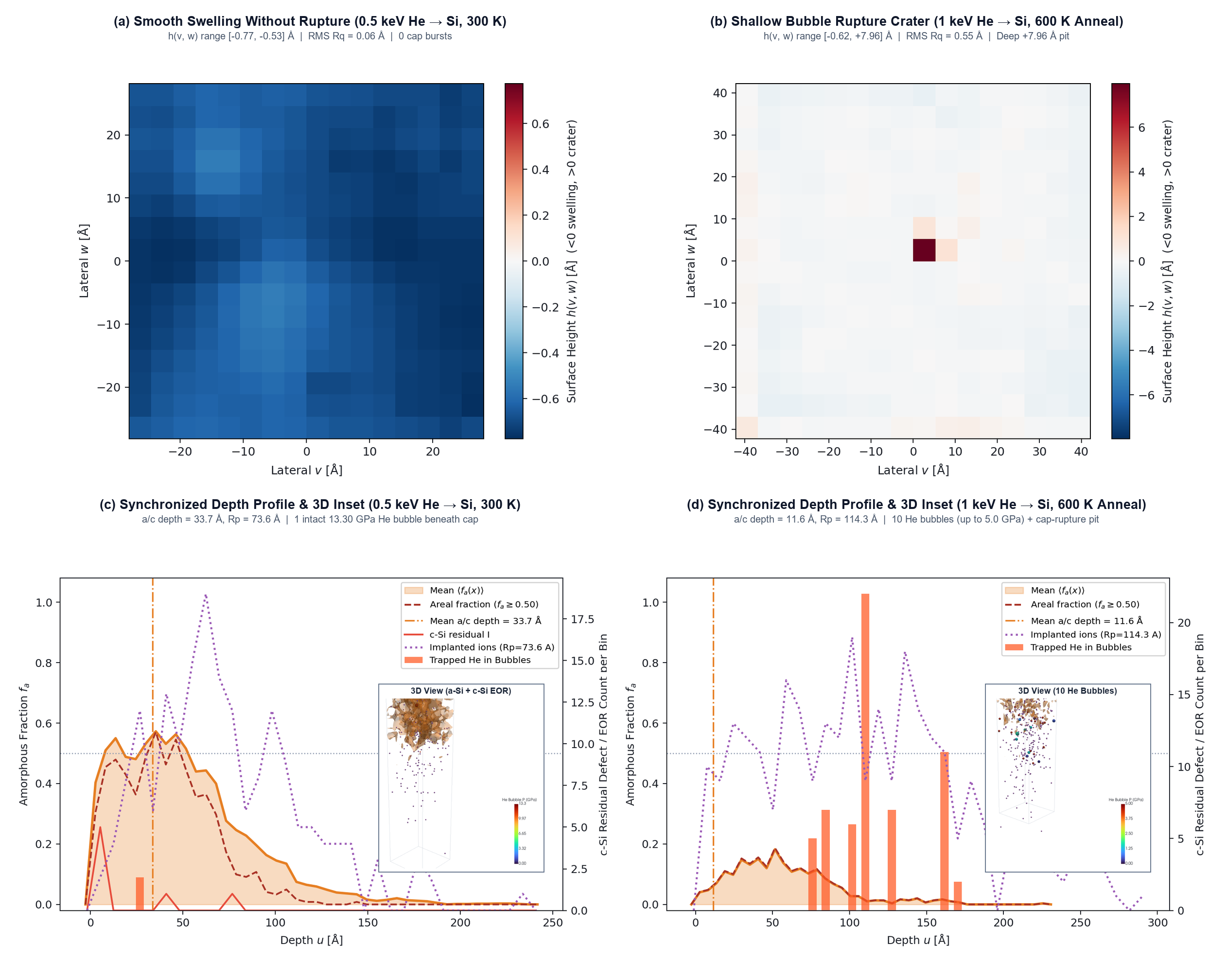}
\caption{Coupled 2D/1D/3D surface-to-subsurface characterization contrasting intact swelling against helium-bubble cap rupture in silicon (single deterministic runs; $< 0$ swelling blue, $> 0$ sputtered/ruptured crater red). \textbf{(a)} Orthographic top-down 2D free-surface relief $h(v,w)$ ($\text{\text{\AA}}$) across lateral coordinates $(v, w)$ ($\text{\text{\AA}}$) under $0.5\text{ keV}$ $\text{He} \to \text{Si}$ (300 K as-implanted: 0 cap bursts, $h \in [-0.77, -0.53]\text{ \text{\AA}}$, $R_q = 0.06\text{ \text{\AA}}$). \textbf{(b)} Orthographic top-down relief under $1\text{ keV}$ $\text{He} \to \text{Si}$ (600 K anneal: deep $+7.96\text{ \text{\AA}}$ cap-rupture pit amidst $-0.62\text{ \text{\AA}}$ swelling background, $R_q = 0.55\text{ \text{\AA}}$). \textbf{(c)} Synchronized 1D depth profile vs. depth $u$ ($\text{\text{\AA}}$) of mean $f_a(u)$ (left axis), areal $a/c$ depth ($33.7\text{ \text{\AA}}$), implanted He ($R_p = 73.6\text{ \text{\AA}}$), and residual c-Si EOR interstitials (right axis) for $0.5\text{ keV}$ $\text{He} \to \text{Si}$, with embedded \textbf{3D decoupled view inset} ($f_a = 0.50$ $a$-Si envelope, 1 13.30 GPa bubble, and residual point defects). \textbf{(d)} Synchronized 1D depth profile after partial thermal SPER ($\bar{d}_{a/c} = 11.6\text{ \text{\AA}}$, $R_p = 114.3\text{ \text{\AA}}$) and helium coalescence into 10 pressurized subsurface bubbles (75--175 \AA{}), with embedded \textbf{3D decoupled view inset} colored by Carnahan--Starling pressure (0--5.0 GPa).}
\label{fig:12}
\end{figure}

Incorporating insoluble, high-pressure helium nanobubbles into both covalent silicon and transition metals highlights four transferable design elements---progressing from equation-of-state regularization and operator-splitting order to sub-threshold nucleation and polycrystalline grain-boundary geometry \cite{Ref-86,Ref-87,Ref-88,Ref-89,Ref-90,Ref-91,Ref-92}:

\begin{enumerate}
\item \textbf{Decoupled effective hard-sphere Carnahan--Starling EoS pole guards.} Inside an embryonic bubble of $n$ host vacancies ($V_{\text{cav}} = n\Omega_a$, radius $R$) containing $m$ He atoms ($\rho_{\text{He}} = m/V_{\text{cav}}$, packing fraction $y = \frac{\pi}{6}\rho_{\text{He}} d_{\text{He}}^3(T)$), the hard-sphere Carnahan--Starling denominator $(1 - y)^{-3}$ \cite{Ref-88} diverges non-physically as $y \to 1$. Imposing \textbf{decoupled physical ceilings}---a pressure pole guard $y_P = \min(y, 0.62)$ and a hard-sphere freezing chemical-potential ceiling $y_\mu = \min(y, 0.50)$---regularizes internal pressure $P_{\text{He}}$ and excess chemical potential $\mu_{\text{ex}}^{\text{CS}}(y_\mu)$ continuously (Fig.~\ref{fig:11}(a)). These decoupled $(y_P, y_\mu)$ bounds enable detailed-balance-consistent thermal He detrapping within the regularized EoS ($K_{\text{emit}}^{\text{He}} \propto D_0 S_0\rho_{\text{He}}\exp[-(E_{\text{bind},0} + E_m^{\text{He}} - \mu_{\text{ex}}^{\text{CS}})/k_B T]$, calibrated to Van Wieringen--Warmoltz permeation \cite{Ref-86} and element-specific cavity curvature $\Delta E_{\text{curv}}$) alongside pressure-stabilized vacancy evaporation barriers ($E_b^V + P_{\text{He}}\Omega_a$).
\item \textbf{Strict non-commutative operator-splitting sequence (Step H-A \(\rightarrow\) H-B \(\rightarrow\) H-C, Paradigm II).} Three sub-steps couple bubble mechanics and transport: athermal mechanical relaxation (Step H-A: shallow cap rupture when ligament thickness $t_{\text{lig}} \le 0.5\,a_0$ or $P_{\text{He}} > \sigma_{\text{frac}}(t_{\text{lig}}/R)^2$ with cap fracture stress $\sigma_{\text{frac}}$, plus Greenwood--Foreman--Rimmer overpressure loop punching \cite{Ref-87} emitting $+\Delta n$ host SIAs onto shell $R + 2\,a_0$ with $\Delta(V - I) \equiv 0$), thermal permeation outgassing (Step H-B: trap-retarded helium permeation \cite{Ref-86,Ref-89,Ref-90} and 3D diffusion), and bubble coalescence with elastic half-space uplift (Step H-C). In this coupling, \textbf{operator order is non-commutative}. Running thermal outgassing \textit{before} mechanical relaxation prematurely depressurizes overpressurized bubbles and artificially suppresses surface blistering and loop punching. Fig.~\ref{fig:11}(b) illustrates this ordering in $10\text{ keV}$ $\text{He} \to \text{Si}$ linear-ramp thermal desorption spectroscopy (TDS; 2 K/s, 7/7 dual host/He audits pass, surface volume residual $\le 4.80 \times 10^{-10}\text{ \text{\AA}}^3$). The simulated spectrum exhibits a sharp peak desorption rate at $820\text{ K}$ ($547^\circ\text{C}$) coupled with 74 punched SIAs and full outgassing by $1100\text{ K}$ ($827^\circ\text{C}$), falling near the lower bound of experimental He--Si TDS compilations in which dominant cavity release spans $\approx 550\text{--}800^\circ\text{C}$ ($823\text{--}1073\text{ K}$) and leaves empty nanovoids above $700\text{--}800^\circ\text{C}$ \cite{Ref-89}. In addition, Fig.~\ref{fig:11}(d) illustrates crystallographic anisotropy in modeled metallic loop punching (0.8 keV He, Step H-A image-force softened): prismatic $\text{Ti}(10\bar{1}0)$ punches 10 SIAs directly to the free surface vs. 0 on basal $\text{Ti}(0001)$ (whose $\langle a\rangle$ glide vectors run parallel to the surface), and $\text{W}(111)$ escapes 12 SIAs vs. 0 on $\text{W}(100)$.
\item \textbf{Sub-threshold metallic self-trapping and trap mutation.} Below the ballistic Frenkel-pair threshold (e.g., $100\text{ eV}$ $\text{He} \to \text{W}$ with strictly zero ballistic vacancies, threshold $\approx 492\text{ eV}$), finite simulation box areas suffer severe shot-noise under-sampling of $\text{He}\text{--}\text{He}$ dimerization because sub-nanosecond escape times ($\tau_{\text{surf}} \sim R_p^2 / 2 D_{\text{He}}$) leave $<1$ mobile atom per box at any instant. Coupling an area-independent 1D Green's-function steady-state Poisson dimerization hazard $\Lambda_{\text{nuc}}(b) \mathrel{+}= 8\pi r_{\text{He-He}} D_{\text{He}}[C_1^{\text{ss}}(x_b)]^2(\Delta u / \dot{\Phi})$ per $5\text{ \text{\AA}}$ slab mitigates finite-box dimerization under-sampling, activates mobile $\text{He}_k$ clustering, and triggers \textbf{trap mutation} ($\text{He}_m \to \text{He}_m V_1 + I_1$ at $m \ge n_{\text{TM}}^{\text{bulk}}$, preserving $\Delta(V - I) \equiv 0$) \cite{Ref-91,Ref-92}. In $100\text{ eV}$ $\text{He} \to \text{W}$, disabling trap mutation results in complete room-temperature outgassing (538/538 He lost, 0 loop punches), whereas enabling trap mutation nucleates high-pressure bubbles, triggers 34 loop punches, and shifts helium retention distinctly into the high-temperature 1000--2200 K TDS window. This retention shift is qualitatively consistent with published single-crystal W experimental thermal desorption peaks spanning $800\text{--}1500\text{ K}$ ($\sim 2\text{--}4\text{ eV}$ $\text{He}_n V$ binding states) and extending to higher bubble-dissociation temperatures \cite{Ref-90,Ref-91,Ref-92}.
\item \textbf{Polycrystalline lenticular grain-boundary bubbles.} On analytical Laguerre--Voronoi facets, segregated helium scales with local boundary character ($E_{\text{seg}} \propto S_{\text{GB}}/S_{\text{HAGB}}$, collapsing on $\Sigma 3$ coherent twins) and undergoes two-tier lenticular nucleation, analytically solving spherical-cap curvature $R_c = [3 V_{\text{cav}} / (4\pi f_v(\psi))]^{1/3}$ and oblate aspect ratio $c/a = \tan(\psi/2) < 1$ from the dihedral angle $\cos\psi = \frac{1}{2}(\gamma_{\text{GB}}/\gamma_s)$ \cite{Ref-90}. As shown in Fig.~\ref{fig:11}(c) ($500\text{ eV}$ $\text{He} \to \text{Poly Fe}$), lenticular GB bubbles (10 GB bubbles alongside 34 bulk spherical bubbles, 13 trap mutations, 254 punched SIAs) systematically exhibit lower equilibrium Young--Laplace capillary pressure ($2\gamma_s/R_c$) and distinct $P(R)$ branches compared to spherical bulk cavities while preserving audited host, helium, and surface triple conservation across grain dissolution and post-anneal TDS ramps (Table~\ref{tab:3}).
\end{enumerate}
Direct top-down surface relief imaging paired with synchronized 1D depth profiles and matrix-free 3D visualizations further demonstrates the coupled multi-layer characterization of Step H-A shallow cap rupture versus intact swelling (Fig.~\ref{fig:12}). At $0.5\text{ keV}$ $\text{He} \to \text{Si}$ (300 K as-implanted), internal bubble pressure reaches $13.30\text{ GPa}$ while the overlying continuous amorphous pocket ($\bar{d}_{a/c} = 33.7\text{ \text{\AA}}$, $R_p = 73.6\text{ \text{\AA}}$) remains mechanically unbroken (0 bursts, RMS roughness $R_q = 0.06\text{ \text{\AA}}$, volume closure error $9.78 \times 10^{-11}\text{ \text{\AA}}^3$), yielding a gentle, spatially uniform negative swelling dome spanning $h \in [-0.77, -0.53]\text{ \text{\AA}}$ (Fig.~\ref{fig:12}(a,c)). By contrast, increasing implantation range and thermally mobilizing helium in $1\text{ keV}$ $\text{He} \to \text{Si}$ (600 K post-anneal, $R_p = 114.3\text{ \text{\AA}}$) partially recrystallizes the shallow $a$-Si band ($\bar{d}_{a/c} = 11.6\text{ \text{\AA}}$) while coarsening 10 pressurized He nanobubbles (75--175 \AA{} band, up to $5.0\text{ GPa}$) and driving overpressurized near-surface ligament rupture during Step H-A. This rupture excavates an abrupt localized surface crater reaching $+7.96\text{ \text{\AA}}$ ($h \in [-0.62, +7.96]\text{ \text{\AA}}$, $R_q = 0.55\text{ \text{\AA}}$, Fig.~\ref{fig:12}(b,d)) while conserving cavity-to-heightfield volume transfer within numerical tolerance via Eq.~(\ref{eq:7.3}).

Together, Layer 5 closes the bidirectional coupling between bulk defects, dynamic 2D surface relief, covalent phase transformations, and pressurized gas cavities using the same five design paradigms introduced for metals. The final section (Sec.~\ref{sec:7}) formalizes the runtime conservation invariants, automated MD calibration loop, computational footprint, and physical applicability boundaries that govern production deployment.

\section{Runtime Conservation Verification, Performance Profiling, and Next-Generation Multiscale Roadmap}\label{sec:7}
Constructing a self-consistent multiscale BCA engine---combining atomic scattering, thermal-spike quenching, dense-voxel-free polycrystal mechanics, defect-network reactions, spectral surface PDEs, covalent amorphization, and pressurized inert-gas thermodynamics---introduces dozens of coupled fluxes crossing sharp domain boundaries. Without \textbf{runtime conservation invariants} and \textbf{automated verification matrices}, subtle accounting drift across hundreds or thousands of sequential ions accumulates into unphysical swelling, missing interstitials, or unaccounted gas retention. Guided by \textbf{Paradigms IV and V}, this concluding section summarizes the runtime conservation audit contracts, hierarchical V\&V pyramid, potential-agnostic MD-to-BCA calibration workflow, computational performance footprint, decoupled 3D visualization principles, and quantitative physical boundaries that define the current operating envelope and next-generation roadmap.

\subsection{Five Orthogonal Conservation Invariants, V\&V Pyramid, and Automated MD-to-BCA Calibration}\label{sec:7.1}
Maintaining numerical integrity across the coupled modules of Secs.~\ref{sec:2}--6 calls for both continuous runtime conservation auditing and reproducible parameter calibration. We first codify the five runtime conservation invariants and four-tier V\&V pyramid (Sec.~\ref{sec:7.1.1}), and then outline the automated MD-to-BCA calibration pipeline (Sec.~\ref{sec:7.1.2}).

\subsubsection{Production-Grade Runtime Conservation Audits and Four-Tier V\&V Pyramid (Paradigms IV \& V)}\label{sec:7.1.1}
In many loosely coupled radiation-damage workflows, mass and defect balances are audited primarily post hoc on simplified single-crystal test cases \cite{Ref-10,Ref-93}. When Eulerian fields (2D surface height $h$, 3D amorphous fraction $f_a$, moving grain-boundary weights $w_g$) exchange matter bidirectionally with Lagrangian objects (monomers, dislocation loops, SFTs, bubbles), post-hoc spot checking alone can miss transient interface drift. Following established computational V\&V principles \cite{Ref-93}, we enforce conservation as \textbf{five orthogonal runtime hard invariants}, evaluated in $O(1)$ or $O(N_{\text{patch}})$ time after every cascade, kinetic evolution step, and polycrystal grain-boundary rebake. Any single-atom integer violation or continuum volume residual exceeding tolerance immediately aborts execution rather than propagating corrupted state downstream.

The five coupled conservation contracts audit five orthogonal physical state reservoirs---host crystal displacements, incident projectiles, surface height-field volume, inert gas, and polycrystalline grain volume---simultaneously:

\begin{enumerate}
\item \textbf{Host Crystal Displacement Integer Balance} (enforced at single-cascade, kinetic, SPER, and receding-surface sweep boundaries):
\end{enumerate}
\begin{equation}
\label{eq:7.1}
N_{\text{I}}^{\text{total}} - N_{\text{V}}^{\text{total}} + N_{\text{I}}^{\text{surf}} - N_{\text{V}}^{\text{surf}} + \Delta N_{\text{am,net}} + \Delta N_{\text{void,sput}} - N_{\text{rec}}^{\text{net}} = 0
\end{equation}
where $N_{\text{I}}^{\text{total}}$ and $N_{\text{V}}^{\text{total}}$ aggregate every bulk discrete defect across monomers, clusters, glissile/sessile dislocation loops, SFTs, and bubble-punched SIAs; $N_{\text{I,V}}^{\text{surf}}$ record surface-annihilated and GB/periodic flux counts; $\Delta N_{\text{am,net}}$ holds the exact integer reservoir engulfed during $f_a \ge 0.85$ amorphization and released upon $f_a < 0.30$ SPER crystallization (Sec.~\ref{sec:6.3.1}); $\Delta N_{\text{void,sput}}$ tracks ruptured/exposed sub-surface voids swept by surface recession; and $N_{\text{rec}}^{\text{net}}$ captures bulk-amorphous volume reconciliation. Across single-cascade thermal-spike and overlap benchmarks (\texttt{c1\_\allowbreak{}3\_\allowbreak{}overlap\_\allowbreak{}modes.csv}), the closed single-cascade bulk ledger satisfies zero audited integer drift ($\max\lvert V - I\rvert = 0$), while cumulative open-surface, moving-grain-boundary, and amorphization runs obey the generalized open-boundary balance Eq.~(\ref{eq:7.1}).

\begin{enumerate}\setcounter{enumi}{1}
\item \textbf{Incident Projectile Species Balance}:
\end{enumerate}
\begin{equation}
\label{eq:7.2}
N_{\text{beam}}^{\text{in}} = N_{\text{refl}} + N_{\text{sput,proj}} + N_{\text{impl}}^{\text{bulk}} + N_{\text{impl}}^{\text{am}} + N_{\text{impl}}^{\text{bub}} + N_{\text{outgas}}
\end{equation}
accounting for every primary ion across immediate ballistic backscattering, re-sputtering of shallow implanted projectiles, crystalline bulk retention, amorphous-zone retention, pressurized bubble inventory, and thermally effused outgassing.

\begin{enumerate}\setcounter{enumi}{2}
\item \textbf{Extended Eulerian Surface Volume Integral Closure} (coupling discrete atomic fluxes, amorphous swelling, and near-surface elastic bubble uplift to the 2D FFT height field $h(v,w)$):
\end{enumerate}
\begin{equation}
\label{eq:7.3}
\iint_{\mathcal{A}} h(v,w)\,\mathrm{d}v\,\mathrm{d}w = \bigl(N_{\text{V}}^{\text{surf}} - N_{\text{I}}^{\text{surf}}\bigr)\Omega_a - V_{\text{am,swell}} - V_{\text{bub,el}}
\end{equation}
where uniform Mullins, Bradley--Harper, and Orchard spectral updates preserve the $k=0$ Fourier mode ($\Delta \bar{h} = 0$) to floating-point precision. Across metallic cryogenic funneling (77 K Fe) and coupled $\text{Ar} \to \text{Si}$ / $\text{He} \to \text{Si}$ swelling benchmarks, Eq.~(\ref{eq:7.3}) closes to $5.12 \times 10^{-13}\text{ \text{\AA}}^3$ and $\le 4.80 \times 10^{-10}\text{ \text{\AA}}^3$, respectively.

\begin{enumerate}\setcounter{enumi}{3}
\item \textbf{Inert-Gas Full-State Integer Balance}:
\end{enumerate}
\begin{equation}
\label{eq:7.4}
N_{\text{gas}}^{\text{in}} = N_{\text{gas}}^{\text{refl}} + N_{\text{gas}}^{\text{sput}} + N_{\text{gas}}^{\text{inter}} + N_{\text{gas}}^{\text{trap}} + N_{\text{gas}}^{\text{bub,bulk}} + N_{\text{gas}}^{\text{bub,GB}} + N_{\text{gas}}^{\text{outgas}}
\end{equation}
verifying zero unaccounted helium-atom drift across the tracked state reservoirs through self-trapping dimerization, sub-threshold trap mutation, bubble coalescence, GB lenticular partitioning, cap rupture, and linear-ramp TDS effusion.

\begin{enumerate}\setcounter{enumi}{4}
\item \textbf{Polycrystal Grain-Migration Volume Closure}:
\end{enumerate}
\begin{equation}
\label{eq:7.5}
\sum_{g \in \mathcal{G}} \mathcal{V}_g(t) \equiv \mathcal{V}_{\text{domain}}
\end{equation}
enforced concurrently during hybrid-displacement Laguerre--Voronoi weight rebaking and sub-critical grain dissolution ($r_g \to 2\,a_0$, Sec.~\ref{sec:4.3}), ensuring that total partitioned domain volume remains conserved as boundaries migrate and grain-boundary bubbles or segregated atoms are transferred conservatively.

Surrounding these runtime invariants is a \textbf{four-tier V\&V pyramid} \cite{Ref-93} designed to detect regressions as new modules are added. Tier 1 tests analytical kernel unit gates (quadrature, periodic FFT Parseval invariance, Orchard limits, and Carnahan--Starling bounds). Tier 2 executes eight native coupled physics-gate suites covering ballistic cascades, dislocation loop clustering, high-temperature Stage V and equilibrium-climb annealing, spectral 2D topography, covalent silicon $T_d$/SPER, and helium bubble thermodynamics in Si and BCC/FCC/HCP metals, with \textbf{8/8 suites passing} (0.04--111.91 s per suite). Tiers 3 and 4 extend verification to automated cross-element, cross-temperature, and cross-flux benchmark matrices, alongside automated single-source-of-truth report and figure generation from raw audited CSV outputs. Table~\ref{tab:3} consolidates the five conservation laws alongside the observed quantitative residuals and verification scorecard across all coupled physical regimes.

\begin{landscape}
\begin{table}[p]
\centering
\footnotesize
\setlength{\tabcolsep}{6.0pt}
\renewcommand{\arraystretch}{1.20}
\caption{Five orthogonal runtime conservation invariants, measured residuals across six coupled test regimes, automated benchmark scorecards, and coupled physics-gate verification summary (Paradigms IV \& V).}
\label{tab:3}
\begin{tabularx}{\linewidth}{>{\raggedright\arraybackslash}p{4.8cm} >{\raggedright\arraybackslash}X >{\raggedright\arraybackslash}X c}
\toprule
Verification Domain / Audit Scope & Governing Equation / Matrix Condition & Measured Quantitative Closure / Benchmark Result & Status \\
\midrule
\textbf{Eq.~(\ref{eq:7.1}) Single-Cascade \& Overlap Balance} & Closed bulk $N_I - N_V = 0$ across all 4 overlap modes (150 keV Fe, 500 keV W) & Closed single-cascade bulk zero-drift ($\max\lvert V - I\rvert = 0$ atom drift across all cascades) & \textbf{PASS} \\
\addlinespace[4pt]
\textbf{Eq. (7.1, 7.5) High-Dose 5-Metal + Polycrystal} & 35/35 cells (Cu, Fe, Ni, Ti, W single + Fe, W poly; $300\text{ K}\text{--}0.70\,T_m$, 700/700 snapshots) & Zero host defect \& grain-volume drift (4--12 grain dissolutions tracked) & \textbf{PASS} \\
\addlinespace[4pt]
\textbf{Eq. (7.1, 7.3, 7.5) Low-Energy Dynamic Surface} & 12/12 cells (6 keV Fe, 13.5 keV W to $10^{15}\text{ cm}^{-2}$; single + poly, 240/240 frames); plus 77 K funneling & 12/12 dual volume PASS; 77 K funneling residual $= 5.12 \times 10^{-13}\text{ \text{\AA}}^3$ & \textbf{PASS} \\
\addlinespace[4pt]
\textbf{Eq. (7.1--7.3) Covalent Si $T_c(\dot{\Phi})$ \& Orchard Flow} & 18/18 $10\text{ keV}$ $\text{Si} \to \text{Si}$ phase diagram ($R^2 = 0.9996$) + 8/8 $2\text{ keV}$ $\text{Ar} \to \text{Si}$ (single/poly, Orchard ON/OFF) & 18/18 + 8/8 integer closure; extended surface volume error $\le 2.48 \times 10^{-10}\text{ \text{\AA}}^3$ & \textbf{PASS} \\
\addlinespace[4pt]
\textbf{Eq. (7.1--7.4) Helium Bubbles in Si \& Poly Metals} & 7/7 $\text{He} \to \text{Si}$ blister/TDS (2 K/s, 0.5--10 keV) + 4/4 $100\text{ eV}$ $\text{He} \to \text{W}$ \& $500\text{ eV}$ $\text{He} \to \text{Poly Fe}$ GB bubbles & Dual host + He integer closure (0 atom drift); extended volume error $\le 4.80 \times 10^{-10}\text{ \text{\AA}}^3$ & \textbf{PASS} \\
\addlinespace[4pt]
\textbf{Primary Damage \& Range Comparison Matrices} & 160-condition 1 keV--1 MeV FP matrix (8 metals vs. MD) + 60-cell 10--1000 keV depth matrix (5 metals $\times$ 6 energies $\times$ 2 modes vs. PRAL) & FP median abs. deviation \textbf{7.1\%} vs. reference MD (vs. 3.63\(\times\) NRT/MD); median deviation vs. PRAL 15.6\%; 0.1--40 keV $\text{He} \to \text{Si}$ deviation vs. SRIM-2013 1.9\%--10.8\% & \textbf{PASS} \\
\addlinespace[4pt]
\textbf{Native Coupled Physics-Gate Suites (8/8)} & Ballistic core (10.5 s), kinetics/loops (12.4 s), Stage V + climb (27.3 s), thermo bounds (0.04 s), surface PDE (20.8 s), covalent Si (45.7 s), He-Si (111.9 s), He-metals (24.0 s) & Zero runtime assertion, conservation, or physical monotonicity failures across all 8 test suites & \textbf{8/8 PASS} \\
\bottomrule
\end{tabularx}
\end{table}
\end{landscape}
\subsubsection{Potential-Agnostic Automated MD-to-BCA Calibration Pipeline (Paradigm V)}\label{sec:7.1.2}
\begin{figure}[!htbp]
\centering
\includegraphics[width=0.94\textwidth,height=0.74\textheight,keepaspectratio]{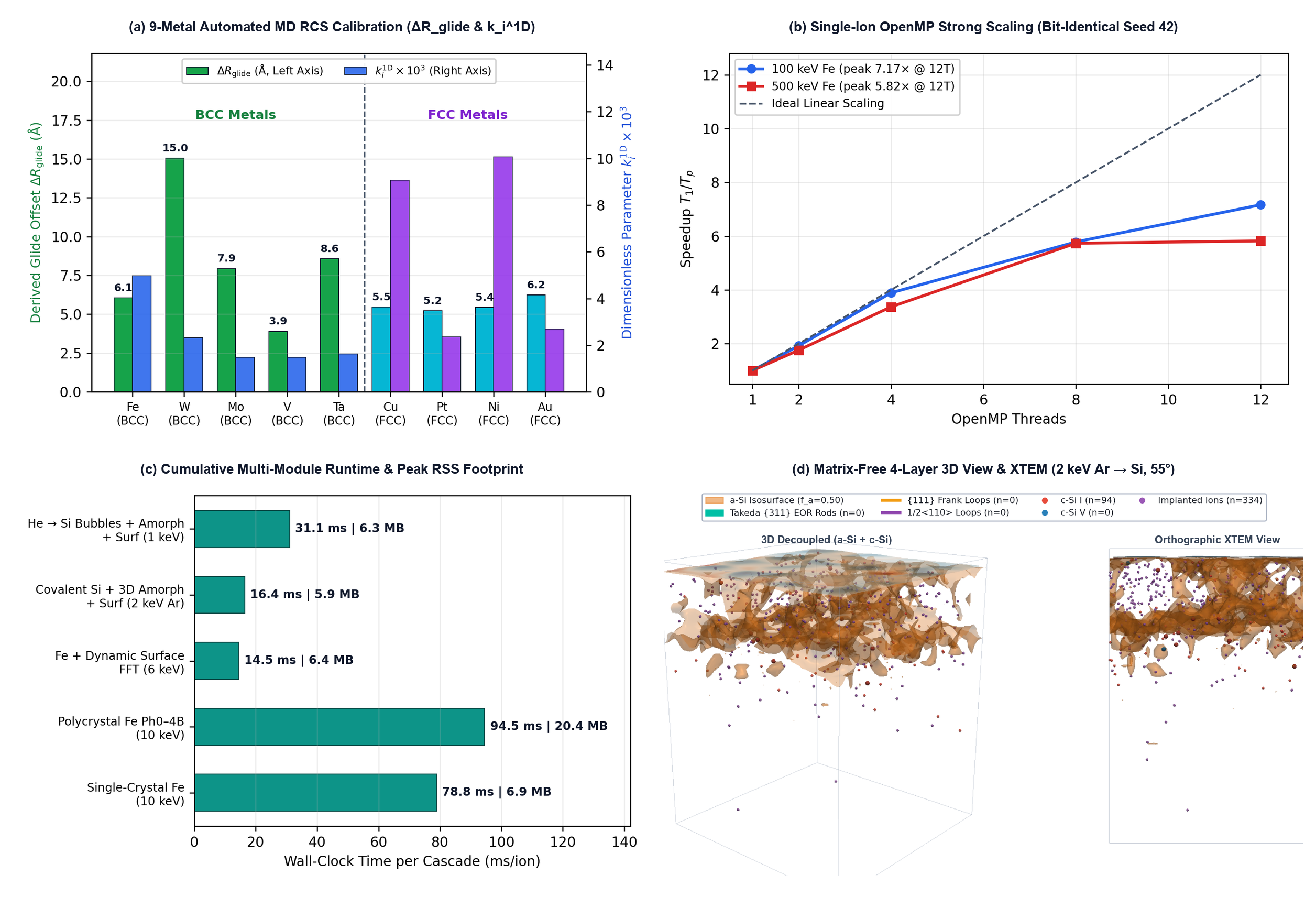}
\caption{Closed-loop MD calibration, computational scalability, profiling, and decoupled 3D characterization. \textbf{(a)} Nine-metal BCC/FCC summary of automated MD-calibrated interstitial glide offsets $\Delta R_{\text{glide}}$ ($\text{\text{\AA}}$, left axis) and dimensionless 1D glide parameters $k_i^{\text{1D}} \times 10^3$ (right axis) from \texttt{rcs\_\allowbreak{}ki\_\allowbreak{}master\_\allowbreak{}summary.csv} (single-element angular curves in Supplementary Fig. S1). \textbf{(b)} Single-ion OpenMP strong scaling (one timing pass per thread count: $N = 80$ cascades at $100\text{ keV}$ Fe, $N = 40$ at $500\text{ keV}$ Fe, 1--12 logical threads on a 6-core i5-10600K) with deterministic cumulative repeatability (seed = 42) verified under fixed build and thread settings. \textbf{(c)} Per-cascade wall-clock cost ($\text{ms/ion}$, $N = 100$ sequential ions per regime) and peak resident set size (MB) across five incrementally coupled sequential simulation regimes. \textbf{(d)} Matrix-free four-layer decoupled 3D perspective and orthographic cross-sectional transmission electron microscopy (XTEM) projection ($2\text{ keV}$ $\text{Ar} \to \text{Si}$, $55^\circ$ oblique incidence, single deterministic run), rendering the dynamic surface mesh, $f_a = 0.50$ a-Si isosurface ($\bar{d} = 35.9\text{ \text{\AA}}$), residual c-Si EOR interstitials (94), and implanted Ar ions (334) without exporting intact lattice atoms.}
\label{fig:13}
\end{figure}

A recurring limitation of classical BCA tools is that adding a new alloy element, replacing an interatomic potential, or updating directional threshold displacement energies forces error-prone manual curve fitting. To close the physics-anchored calibration loop of \textbf{Paradigm V}, primary damage parameters---specifically the core--shell glide offset $\Delta R_{\text{glide}}$ and the dimensionless 1D crowdion/RCS separation coefficient $k_i^{\text{1D}}$ entering Eq.~(\ref{eq:3.5})---can be generated directly from MD via an automated five-stage sequential pipeline (potential ingestion, slab setup, threshold scanning, Wigner--Seitz fitting, and database synchronization) \cite{Ref-11,Ref-31,Ref-94,Ref-95}:

\begin{enumerate}
\item \textbf{Tabulated Potential Ingestion \& Short-Range Hardening:} Common Embedded-Atom Method / Finnis--Sinclair / Tersoff (EAM/FS/Tersoff) tabulated formats are parsed automatically and splined onto the short-range ZBL screened Coulomb core \cite{Ref-11,Ref-12} so close nuclear encounters below $\sim 1\text{ \text{\AA}}$ remain physically repulsive without altering equilibrium elastic constants or vacancy/interstitial formation energies, provided the spline transition lies below the equilibrium nearest-neighbor spacing.
\item \textbf{Symmetry-Aware Periodic Slab Generation:} The workflow constructs equilibrated, thermalized periodic simulation boxes aligned to principal crystallographic orientations across BCC, FCC, and 3-facet HCP slabs (weighted 1:3:6 across basal $\{0001\}$, prismatic $\{10\bar{1}0\}$, and pyramidal $\{10\bar{1}1\}$ planes).
\item \textbf{Adaptive Threshold Recoil Scan \& Dynamic Thermostat:} Rather than guessing fixed primary knock-on atom (PKA) energies, an adaptive bracket search identifies isolated single-Frenkel-pair RCSs and expands an outer velocity-rescaling bath shell dynamically whenever a shockwave approaches box boundaries.
\item \textbf{Wigner--Seitz Directional Extraction \& Fitting:} Automated Wigner--Seitz cell occupancy analysis extracts the Wigner--Seitz Frenkel-pair separation profile $L_{\text{sep}}^{\text{WS}}(\theta)$ above the first-nearest-neighbor baseline $L_{\text{base}}$, resolving the peak 1D RCS/crowdion separation distance along $\langle 111\rangle$ ($\theta = 54.74^\circ$ in BCC) and $\langle 110\rangle$ ($\theta = 90.0^\circ$ in FCC), and fitting $(\Delta R_{\text{glide}}, k_i^{\text{1D}})$ along with directional displacement thresholds.
\item \textbf{Atomic Database Synchronization:} Fitted constants are atomically synchronized back into the unified material database so both single-cascade core--shell separation and continuous kinetics consume consistent parameter entries.
\end{enumerate}
Fig.~\ref{fig:13}(a) illustrates the crystal-physics regularities exposed when this automated MD pipeline is applied uniformly across nine BCC and FCC structural and plasma-facing metals (\texttt{rcs\_\allowbreak{}ki\_\allowbreak{}master\_\allowbreak{}summary.csv}):

\begin{itemize}
\item \textbf{BCC Crowdion Metals ($\text{Fe, W, Mo, V, Ta}$):} Ultra-low 1D $\langle 111\rangle$ crowdion Peierls barriers ($E_{m,1\text{D}} = 0.020\text{--}0.040\text{ eV}$) drive highly anisotropic, element-dependent core--shell offsets spanning $\Delta R_{\text{glide}} = 3.90\text{ \text{\AA}}$ in $\text{V}$ (peak $L_{\text{sep}}^{\text{WS}} = 19.85\text{ \text{\AA}}$), $6.05\text{ \text{\AA}}$ in $\text{Fe}$ ($31.83\text{ \text{\AA}}$), $7.94\text{ \text{\AA}}$ in $\text{Mo}$ ($27.17\text{ \text{\AA}}$), and $8.58\text{ \text{\AA}}$ in $\text{Ta}$ ($57.29\text{ \text{\AA}}$), up to $\Delta R_{\text{glide}} = 15.05\text{ \text{\AA}}$ in stiff $\text{W}$ (peak $L_{\text{sep}}^{\text{WS}} = 63.02\text{ \text{\AA}}$, $k_i^{\text{1D}} = 0.00232$). These element-dependent offsets are qualitatively consistent with the wider vacancy cores and enhanced crowdion survival reported in MD cascade databases \cite{Ref-31,Ref-95}.
\item \textbf{FCC $\langle 110\rangle$ RCS Metals ($\text{Cu, Pt, Ni, Au}$):} Because close-packed $\langle 110\rangle$ replacement collision sequences defocus more rapidly and the resulting $\langle 110\rangle$ interstitials face higher 1D migration barriers ($E_{m,\text{1D}} = 0.060\text{--}0.150\text{ eV}$), all four tested FCC metals cluster within a narrow band $\Delta R_{\text{glide}} = 5.23\text{--}6.25\text{ \text{\AA}}$ (Pt 5.23 \AA{}, Ni 5.44 \AA{}, Cu 5.46 \AA{}, Au 6.25 \AA{}), corresponding quantitatively to $1.5\text{--}2.0$ nearest-neighbor atomic replacement steps (peak $L_{\text{sep}}^{\text{WS}} = 14.20\text{--}20.27\text{ \text{\AA}}$).
\end{itemize}
\subsection{Performance Profiling, Matrix-Free Four-Layer 3D Visualization, and Reproducibility}\label{sec:7.2}
Beyond physical accuracy and conservation closure (Sec.~\ref{sec:7.1}), practical adoption of multiscale BCA workflows depends on parallel scalability, memory efficiency, occlusion-free 3D post-processing, and deterministic software repeatability. The subsection below summarizes these empirical profiling and architectural characteristics.

\subsubsection{Multi-Thread Scaling, Module Overhead, Decoupled 3D Characterization, and Single-Source-of-Truth Design}\label{sec:7.2.1}
We evaluate four practical deployment dimensions---parallel scaling, sequential module cost, matrix-free 3D visualization, and single-source-of-truth reproducibility \cite{Ref-09,Ref-10}---using empirical benchmarks (\texttt{c1\_\allowbreak{}1\_\allowbreak{}openmp\_\allowbreak{}scaling.csv}, \texttt{c1\_\allowbreak{}1\_\allowbreak{}module\_\allowbreak{}profiling.csv}, Fig.~\ref{fig:13}(b--d)) executed on an Intel Core i5-10600K workstation (4.10 GHz, 6 physical cores / 12 logical simultaneous multithreading (SMT) threads, Windows AMD64), compiled in C++20 Release mode using Visual Studio 2026 (MSVC \texttt{/O2 /Ob2 /DNDEBUG}, OpenMP enabled):

\begin{enumerate}
\item \textbf{Single-Ion OpenMP Strong Scaling \& Hotspot Identification:} Independent single-cascade ensembles were timed with thread-local deterministic PRNG streams (one pass per thread count across 80 cascades at 100 keV Fe and 40 at 500 keV Fe). At 100 keV Fe, runtime scales from 33.67 s (1 thread, 24.9 MB) to 4.70 s (12 threads, \textbf{7.17\(\times\) speedup}, 115.7 MB RSS); at 500 keV Fe, it scales from 64.47 s (48.0 MB) to 11.07 s (\textbf{5.82\(\times\) speedup}, 325.8 MB RSS). Determinism was separately verified across two independent repeated 25-ion cumulative runs (50 keV Fe, seed = 42), producing identical full evolution traces under identical compiler flags, floating-point contraction settings, thread count, and PRNG seed. Speedup flattens beyond 8 threads (5.78\(\times\) at 100 keV, 5.73\(\times\) at 500 keV), likely because threads 7--12 share the 6 physical cores via SMT while per-thread thermal-spike grids and BFS cluster sweeps compete for shared cache/memory bandwidth---pointing to 32-point Gauss--Mehler quadrature lookup tables and parallel cluster merging as primary targets for algorithmic acceleration (Sec.~\ref{sec:7.3.2}).
\item \textbf{Sequential Coupled-Module Overhead:} Under strictly sequential finite-flux cumulative evolution (100 ions per regime, Fig.~\ref{fig:13}(c)), enabling the full suite of Eulerian--Lagrangian couplings imposes minimal memory penalty and modest wall-clock cost:
\end{enumerate}
\begin{itemize}
\item Single-crystal 10 keV Fe: 78.8 ms/ion, 6.9 MB peak RSS;
\item Polycrystal 10 keV Fe (240 grains, live dynamic Laguerre GB migration and rebaking): 94.5 ms/ion (+19.9\% over single crystal), 20.4 MB peak RSS;
\item 6 keV Fe + 2D FFT/ETD1 dynamic surface PDE: 14.5 ms/ion, 6.4 MB peak RSS;
\item Covalent $2\text{ keV}$ $\text{Ar} \to \text{Si}$ + 3D amorphization + Orchard viscous flow + surface PDE: 16.4 ms/ion, 5.9 MB peak RSS;
\item $1\text{ keV}$ $\text{He} \to \text{Si}$ + pressurized Carnahan--Starling bubbles + amorphization + dynamic surface: 31.1 ms/ion, 6.3 MB peak RSS.
\end{itemize}
Across these five profiled 100-ion benchmark domains, measured peak memory remained at or below 20.4 MB (larger 413-grain polycrystals scale to 41.6--73.4 MB, Sec.~\ref{sec:4.1.1}) because \textbf{Paradigm III} avoids $O(L^3)$ crystalline voxel storage.

\begin{enumerate}\setcounter{enumi}{2}
\item \textbf{Matrix-Free Four-Layer Decoupled 3D Characterization:} Exporting every intact lattice or amorphous atom for visualization---even for a modest $20\times 20\times 40\text{ nm}^3$ cell containing $>10^6$ atoms---bloats trajectory archives to gigabytes and visually occludes subsurface dislocation networks and buried interfaces \cite{Ref-96}. Instead, post-processing follows a \textbf{matrix-free four-layer decoupled representation}, illustrated in Fig.~\ref{fig:13}(d) for $2\text{ keV}$ $\text{Ar} \to \text{Si}$ ($55^\circ$ oblique incidence):
\end{enumerate}
\begin{itemize}
\item \textit{Layer 1 (Dynamic Free Surface)}: Triangulated continuous relief mesh $u = h(v,w)$ extracted directly from the periodic 2D spectral grid.
\item \textit{Layer 2 (Amorphous Pocket Envelope)}: Periodic-halo-padded Marching Cubes extraction of the $f_a = 0.50$ a/c interface isosurface, regularized by two-pass non-shrinking Taubin $(\lambda, \mu)$ smoothing \cite{Ref-97} and geometric clamping above $h(v,w)$ to prevent depth-buffer Z-fighting ($\bar{d} = 35.9\text{ \text{\AA}}$ in Fig.~\ref{fig:13}(d)).
\item \textit{Layer 3 (Sparse Crystalline Defect Skeleton)}: Explicit rendering solely of surviving monomers, closed wireframe Burgers-vector dislocation loops, dual-track $\{311\}$ EOR rods, and implanted dopant markers (94 residual c-Si interstitials, 334 Ar ions).
\item \textit{Layer 4 (Pressurized Gas Cavities \& XTEM Projection)}: Pressure-colored 3D spheres for bulk cavities, analytically oriented oblate spheroids ($c/a = \tan(\psi/2)$) on grain boundaries, and a synchronized orthographic XTEM projection directly comparable against bright/dark-field electron micrographs. Decoupling intact matrix atoms shrinks 3D state storage by two to three orders of magnitude for representative nanoscale volumes ($\sim 10^5\text{--}10^6$ atoms) while exposing defect--interface geometry without occlusion.
\end{itemize}
\begin{enumerate}\setcounter{enumi}{3}
\item \textbf{Single-Source-of-Truth Reproducibility:} In exploratory scientific software, maintaining separate kinetic formulas or material tables inside graphical inspection frontends versus command-line interface (CLI) batch execution solvers is a common source of silent model divergence. Enforcing a \textbf{single compiled physics library} shared across interactive inspection, batch CLI sweeps, and automated V\&V benchmarks---coupled with lossless round-trip serialization of every physical threshold, flux, and PRNG seed---helps ensure that interactive exploratory visuals and archival publication benchmarks remain deterministically repeatable under a fixed toolchain, build configuration, thread count, and PRNG seed.
\end{enumerate}
\subsection{Physical Applicability Boundaries and Next-Generation Multiscale Roadmap}\label{sec:7.3}
Clarifying where the coupled BCA--thermal-spike approximation holds---and where it breaks down---defines both its safe engineering envelope and priorities for future development. We first delineate the energy and compositional boundaries of the present model (Sec.~\ref{sec:7.3.1}), before outlining a three-pillar roadmap toward accelerated, machine-learning interatomic potential (MLIP)-informed, component-scale digital twins (Sec.~\ref{sec:7.3.2}).

\subsubsection{Ultra-Low-Energy Many-Body Breakdown, Swift-Heavy-Ion TTM Frontier, and Alloy Extensions}\label{sec:7.3.1}
\begin{figure}[!htbp]
\centering
\includegraphics[width=0.94\textwidth,height=0.74\textheight,keepaspectratio]{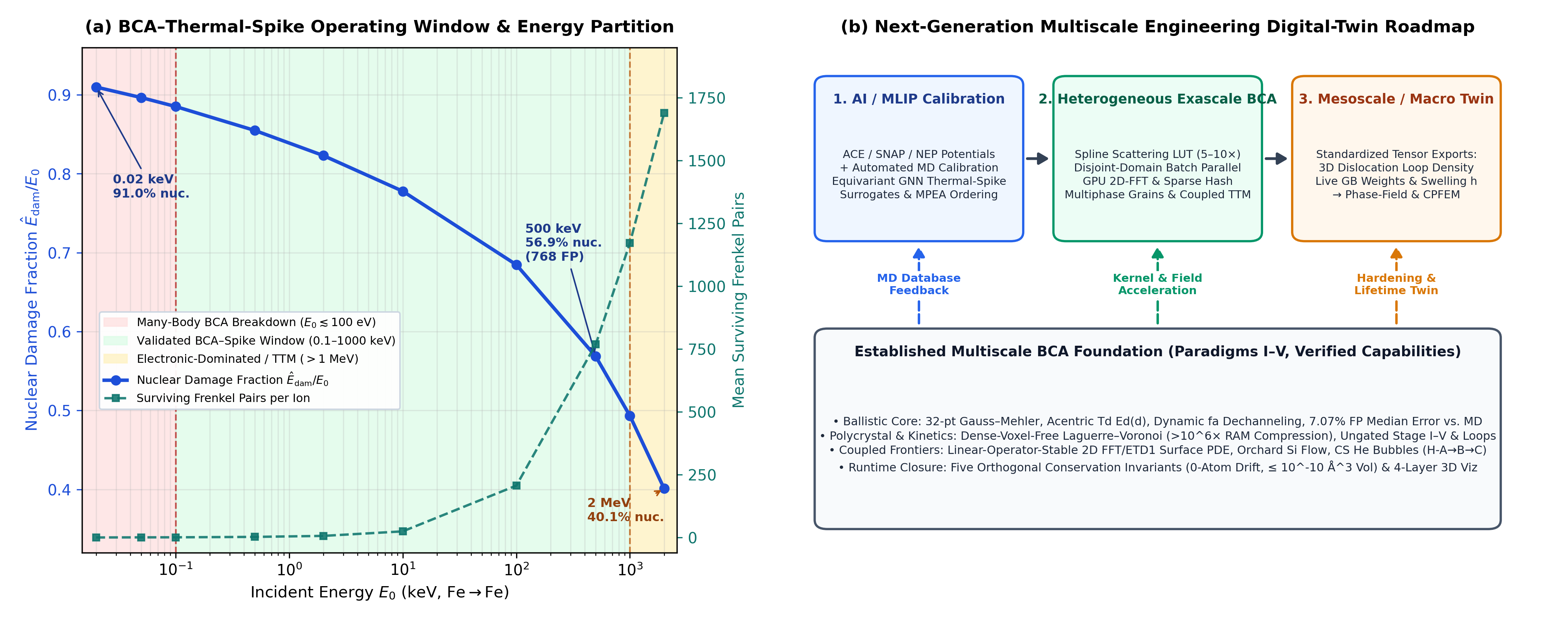}
\caption{Physical operating window and next-generation multiscale evolution roadmap. \textbf{(a)} Lindhard nuclear damage energy fraction $\hat{E}_{\text{dam}}/E_0$ (left axis) and ensemble-mean surviving Frenkel pairs per ion (right axis, $N = 80$ ions per energy, $300\text{ K}$) for $\text{Fe} \to \text{Fe}$ across 20 eV--2 MeV (\texttt{c2\_\allowbreak{}3\_\allowbreak{}energy\_\allowbreak{}boundary\_\allowbreak{}diagnostic.csv}), delineating the many-body BCA breakdown regime ($E_0 \lesssim 100\text{ eV}$), the tested BCA--thermal-spike operating window ($0.1\text{--}1000\text{ keV}$), and the electronic-dominated Two-Temperature Model (TTM) frontier ($> 1\text{ MeV}$). \textbf{(b)} Conceptual architectural roadmap schematic illustrating three pillars building upon the Paradigm I--V foundation: (1) MLIP and equivariant graph-neural-network (GNN) calibration surrogates, (2) heterogeneous spline/GPU-accelerated dense-voxel-free BCA kernels with TTM/multiphase support, and (3) standardized tensor exports feeding mesoscale Phase-Field and crystal-plasticity finite-element method (CPFEM) digital twins.}
\label{fig:14}
\end{figure}

Fig.~\ref{fig:14}(a) evaluates the Lindhard nuclear damage energy fraction $\hat{E}_{\text{dam}}/E_0$ and surviving Frenkel-pair yield in this framework across five orders of magnitude in self-ion $\text{Fe} \to \text{Fe}$ energy from $20\text{ eV}$ to $2\text{ MeV}$ (\texttt{c2\_\allowbreak{}3\_\allowbreak{}energy\_\allowbreak{}boundary\_\allowbreak{}diagnostic.csv}, $R_p = 1.5\text{ \text{\AA}}$ to 5,872.3 \AA{}). Together with established BCA applicability criteria \cite{Ref-05,Ref-06,Ref-11}, this scan delineates three energy-partitioning regimes (items 1--3) alongside a fourth compositional and multiphase structural boundary (item 4, summarized in Table~\ref{tab:4}).

These four operating regimes and extension boundaries are characterized below:

\begin{enumerate}
\item \textbf{Ultra-Low-Energy Many-Body Breakdown ($E_0 \lesssim 20\text{--}100\text{ eV}$, red zone in Fig.~\ref{fig:14}(a)):} Although nuclear stopping dominates ($\hat{E}_{\text{dam}}/E_0 = 91.0\%$ at 20 eV and 88.5\% at 100 eV, yielding 0.0--0.66 FP/ion), the projectile kinetic energy falls below or near multi-body cohesive wells ($E_{\text{coh}} \sim 4\text{--}9\text{ eV}$), and the classical distance of closest approach ($r_{\min}$) approaches or exceeds half the interatomic spacing. Sequential binary collision trajectories violate simultaneous multi-neighbor restoring forces, chemical bonding, and collective surface barriers \cite{Ref-05,Ref-06,Ref-11}. Quantitative prediction of chemical sputtering, molecule fragmentation, and reflection thresholds below $\sim 100\text{ eV}$ typically calls for coupling short-time multi-body MD impacts directly onto the evolving 2D BCA surface height field.
\item \textbf{Tested BCA--Thermal-Spike Operating Window ($0.1\text{ keV} \le E_0 \le 1\text{ MeV}$, green zone in Fig.~\ref{fig:14}(a)):} Across four decades in energy, mean projected range spans $3.2\text{ \text{\AA}}$ to $3,021.7\text{ \text{\AA}}$, $\hat{E}_{\text{dam}}/E_0$ decreases from 88.5\% to 49.3\%, and Frenkel-pair production grows from 0.66 to 1,171.6 FP/ion. Sequential binary scattering paired with calibrated electronic stopping, pseudo-MD thermal-spike quenching, and long-time kinetic/surface closure captures the evaluated MD primary-damage, stopping-range, and coupled verification benchmarks across the tested metals and silicon (Table~\ref{tab:3}).
\item \textbf{Electronic-Dominated / Swift-Heavy-Ion Frontier ($E_0 \gg 1\text{ MeV}$, amber zone in Fig.~\ref{fig:14}(a)):} Above $1\text{ MeV}$ ($\hat{E}_{\text{dam}}/E_0 = 40.1\%$, 1,689.9 FP/ion at $2\text{ MeV}$), over half of projectile energy deposits directly into the electronic subsystem ($59.9\%$ at $2\text{ MeV}$). Replacing the local single-cascade electron--phonon damping factor $\eta_{e\text{-ph}}$ with an explicit coupled \textbf{TTM} PDE ($C_e \partial_t T_e = \nabla\cdot(\kappa_e \nabla T_e) - g(T_e - T_\ell) + A_e$, where $A_e$ is the volumetric electronic energy-deposition rate \cite{Ref-30,Ref-98}) becomes necessary to capture cylindrical ion-track melting, electronic-excitation-driven defect recovery, and inelastic thermal spikes.
\item \textbf{Compositional Complexity \& Multiphase Heterostructures:} Present polycrystalline topologies assign grain-specific orientation and boundary misorientation while retaining a uniform host chemical matrix or effective $\gamma_{\text{SFE}}$. Extending to concentrated Multi-Principal-Element Alloys (MPEAs, where local chemical short-range order and fluctuating site $E_d / E_m$ alter subcascade survival and drive radiation-induced segregation \cite{Ref-55,Ref-99}) or 3D oxide-dispersion-strengthened (ODS) and multilayer heterostructures would involve attaching per-grain stoichiometry/potential descriptors and cross-phase interface barrier transmission contracts directly onto the analytical Laguerre--Voronoi grain records (Sec.~\ref{sec:4.1}).
\end{enumerate}
\begin{table}[htbp]
\centering
\footnotesize
\setlength{\tabcolsep}{4.5pt}
\renewcommand{\arraystretch}{1.12}
\caption{Physical applicability boundaries, quantitative breakdown criteria, and modular engineering upgrade paths for multiscale BCA simulators (Sec. 7.3).}
\label{tab:4}
\begin{tabularx}{\linewidth}{>{\raggedright\arraybackslash}p{3.2cm} >{\raggedright\arraybackslash}X >{\raggedright\arraybackslash}X >{\raggedright\arraybackslash}X}
\toprule
Regime / Material Domain & Physical Breakdown Criterion & Current Baseline Handling & Recommended Engineering Upgrade Path \\
\midrule
\textbf{Ultra-Low Energy ($E_0 \lesssim 20\text{--}100\text{ eV}$)} & Multi-body cohesive well \& simultaneous surface collisions break sequential binary scattering \cite{Ref-05,Ref-11} & Binary screened ZBL + planar/curved surface barrier $U_s$ & Hybrid short-time MD surface-impact handoff feeding eroded/deposited flux directly into the 2D FFT height field \\
\textbf{Swift Heavy Ions ($E_0 \gg 1\text{ MeV}$)} & $\hat{E}_{\text{dam}}/E_0 < 0.49$; electronic stopping $>50\text{--}99\%$ induces cylindrical track melting \cite{Ref-30,Ref-98} & Constant ballistic $e\text{-ph}$ damping factor $\eta_{e\text{-ph}}$ & Explicit cylindrical/3D Two-Temperature Model (TTM) electron--phonon PDE coupled to thermal-spike grid \\
\textbf{Concentrated MPEAs \& Chemical SRO} & Site-to-site mass/bond disorder modifies RCS focusing and triggers differential radiation-induced segregation (RIS) fluxes \cite{Ref-55,Ref-99} & Mean-species BCA parameters \& effective $\gamma_{\text{SFE}}$ & Stochastic local-composition / chemical short-range order (SRO) sampling + coupled Onsager/inverse-Kirkendall species transport in Eq.~(\ref{eq:5.1}) \\
\textbf{3D Multiphase / ODS / Multilayer Targets} & Sharp phase-boundary density, stopping, and sink-strength jumps across non-planar interfaces & Single-phase polycrystal grains + planar interface depth modes & Per-grain material ID pointers inside the analytical Laguerre--Voronoi topology + heterogeneous ray--phase crossing \\
\bottomrule
\end{tabularx}
\end{table}
\subsubsection{Heterogeneous Acceleration, MLIP Thermal-Spike Surrogates, and Macroscopic Mechanical Twins (Fig.~\ref{fig:14}(b))}\label{sec:7.3.2}
Three complementary engineering pillars---spanning algorithmic acceleration, machine-learned atomistic surrogates, and continuum mechanical coupling---extend the Paradigms I--V foundation toward component-scale irradiation--mechanics digital twins (Fig.~\ref{fig:14}(b)):

\begin{enumerate}
\item \textbf{Algorithmic \& Heterogeneous Exascale Acceleration:} Replacing runtime 32-point Gauss--Mehler evaluation of $(\theta_{\text{CM}}, \tau)$ with adaptive Chebyshev/cubic-spline lookup tables preserves sub-percent scattering accuracy with potential to accelerate ballistic transport by an estimated $5\text{--}10\times$ based on lookup-table BCA codes \cite{Ref-09,Ref-11}. Simultaneously, spatially disjoint subcascade domain decomposition permits asynchronous batch-parallel cascade execution at finite dose rate, while migrating the radix-2 2D FFT surface solver and sparse spatial defect hash onto GPUs can mitigate remaining high-fluence throughput bottlenecks.
\item \textbf{MLIP-Driven Primary Damage \& Equivariant GNN Surrogates:} Combining the automated MD-to-BCA calibration pipeline (Sec.~\ref{sec:7.1.2}) with DFT-trained MLIPs (such as Atomic Cluster Expansion, ACE; Spectral Neighbor Analysis Potential, SNAP; or Neuroevolution Potential, NEP \cite{Ref-100}) enables rapid, reproducible generation of stressed, alloyed, and high-temperature cascade libraries at orders-of-magnitude lower cost than \textit{ab initio} MD. These verified libraries provide a structured training corpus for equivariant GNN thermal-spike surrogates capable of predicting spatially resolved primary defect survival and intra-cascade clustering under arbitrary local strain and alloy chemistry.
\item \textbf{Standardized Mesoscale Phase-Field \& CPFEM Coupling:} Structural integrity and semiconductor device yield depend on macroscopic hardening, irradiation creep, void swelling, and surface cracking. Rather than forcing atomistic engines to integrate continuum elasticity directly, the matrix-free four-layer representation exports self-consistent boundary and volume fields---spatially resolved 3D dislocation-loop density tensors $\rho_d(\mathbf{x})$, dynamic Laguerre--Voronoi grain weights, void/bubble porosity fractions, and dynamic surface relief $h(v,w)$---as standardized inputs into mesoscale Phase-Field and CPFEM solvers \cite{Ref-101}, bridging the predictive workflow from femtosecond atomic collisions toward component-scale engineering lifetime modeling.
\end{enumerate}
\subsection*{Code and Data Availability}
The complete reference implementation of the multiscale binary collision approximation (BCA) simulator, automated molecular-dynamics calibration workflows, native coupled physics-gate verification suites, and figure-reproduction scripts is openly maintained on GitHub at \url{https://github.com/Babooninboots/MultiscaleBCA}. The persistent archival release containing the frozen source snapshot, benchmark summary matrices, raw audited CSV traces, and curated supplementary datasets summarized in \href{Benchmark/EVIDENCE_CATALOG.md}{EVIDENCE\_CATALOG.md} is deposited in Zenodo under \href{https://doi.org/10.5281/zenodo.25303712}{doi: 10.5281/zenodo.25303712}.

\end{document}